\documentclass[a4paper,fleqn]{cas-sc}

\usepackage{textcomp}
\usepackage[numbers,sort&compress]{natbib}
\usepackage{amsmath,amssymb}
\usepackage[section]{placeins}  

\usepackage[linesnumbered,ruled,vlined]{algorithm2e}
\usepackage{comment}

\usepackage{enumitem}
\usepackage{graphicx}
\usepackage{rotating}
\usepackage{color}
\usepackage{multirow}
\usepackage{multicol}
\usepackage{balance}
\usepackage{subfigure}
\usepackage{array}
\usepackage{moreenum}
\usepackage{colortbl}
\usepackage{xcolor}
\usepackage{algorithmic}
\usepackage{float}
\usepackage{listings}

\definecolor{codegreen}{rgb}{0,0.6,0}
\definecolor{codegray}{rgb}{0.5,0.5,0.5}
\definecolor{codepurple}{rgb}{0.58,0,0.82}
\definecolor{backcolour}{rgb}{0.95,0.95,0.92}

\lstdefinestyle{mystyle}{
    backgroundcolor=\color{backcolour},   
    commentstyle=\color{codegreen},
    keywordstyle=\color{magenta},
    numberstyle=\tiny\color{codegray},
    stringstyle=\color{codepurple},
    basicstyle=\ttfamily\footnotesize,
    breakatwhitespace=false,         
    breaklines=true,                 
    captionpos=b,                    
    keepspaces=true,                 
    numbers=left,                    
    numbersep=5pt,                  
    showspaces=false,                
    showstringspaces=false,
    showtabs=false,                  
    tabsize=2
}

\def\procDiff{\mbox{\emph{procDiff}}}
\def\uintMax{\mbox{{\tt UINT\_MAX}}}
\def\numRep{\mbox{{\tt NUM\_REPETITIONS}}}

\def\getProcDiff{\mbox{\emph{getProcDiff}}}
\def\bfps{\mbox{\emph{beforeImage}}}
\def\afps{\mbox{\emph{afterImage}}}
\def\gpi{\mbox{\emph{getProcInfo}}}
\def\stm{\mbox{\emph{startTime}}}
\def\gtm{\mbox{\emph{getTime}}}
\def\prog{\mbox{\textsf{INC}}}
\def\eput{\mbox{\emph{executeProgram}}}
\def\etm{\mbox{\emph{endTime}}}

\def\et{\mbox{\emph{elapsedTime}}}

\newif\ifdraftnotes
\draftnotesfalse

\newcommand{\hilitey}[1]{\colorbox{yellow}{#1}}
\long\def\shorten#1{}
\ifdraftnotes
  \long\def\todo#1{\hilitey{{\bf TODO:} {\em #1}}}
  \newcommand{\fix}[1]{{\textcolor{red}{#1}}}

\else
  \long\def\todo#1{\ignorespaces}
  \newcommand{\fix}[1]{{\textcolor{black}{#1}}}

\fi

\newcommand{\squishlist}{
   \begin{list}{$\bullet$}
    { \setlength{\itemsep}{0pt}      \setlength{\parsep}{0pt}
      \setlength{\topsep}{2pt}       \setlength{\partopsep}{0pt}
      \setlength{\listparindent}{-2pt}
      \setlength{\itemindent}{-5pt}
      \setlength{\leftmargin}{1em} \setlength{\labelwidth}{0em}
      \setlength{\labelsep}{0.5em} } }

\newcommand{\squishend}{
    \end{list}  }

\begin{document}
\let\WriteBookmarks\relax
\def\floatpagepagefraction{1}
\def\textpagefraction{.001}

\shorttitle{A high-precision parametric runtime distribution}
\shortauthors{Y.-K. Suh, R.S. Maier, R.T. Snodgrass}

\title [mode = title]{A high-precision parametric runtime distribution obtained by a collection and analysis protocol}

\author[1]{Young-Kyoon Suh}[orcid=0000-0003-3124-2566]
\cormark[1]
\ead{yksuh@knu.ac.kr}
\credit{Conceptualization, Methodology, Software, Investigation, Data curation, Visualization, Writing -- original draft}

\affiliation[1]{organization={School of Computer Science and Engineering, Kyungpook National University},
    addressline={80 Daehak-ro, Buk-gu},
    city={Daegu},
    postcode={41566},
    country={Republic of Korea}}

\author[2]{Robert S. Maier}[orcid=0000-0002-1259-1341]
\ead{rsm@math.arizona.edu}
\credit{Conceptualization, Statistical analysis, Data curation, Methodology, Writing -- review \& editing}

\author[3]{Richard T. Snodgrass}[orcid=0000-0003-4703-7460]
\ead{rts@arizona.edu}
\credit{Conceptualization, Methodology, Supervision, Writing -- review \& editing}

\affiliation[2]{organization={Department of Mathematics, University of Arizona},
    city={Tucson},
    state={AZ},
    postcode={85721},
    country={USA}}

\affiliation[3]{organization={Department of Computer Science, University of Arizona},
    city={Tucson},
    state={AZ},
    postcode={85721},
    country={USA}}

\cortext[1]{Corresponding author}

\begin{abstract}
Even the simplest compute-bound program can exhibit runtime behavior that is \fix{significantly non-deterministic}. We propose a \emph{Collection and Analysis Protocol} (CAP) for measuring and characterizing the runtime of a program as a function of a parameter such as task length. CAP comprises a data collection component and a data analysis component. We focus on the latter, which (i)~determines the runtime distribution at a single parameter value, distinguishing unimodal from bimodal distributions through an exhaustive five-dimensional search over the parameters of a binormal fit; (ii)~decides which parameter values to run within an interval, and when a sufficient number of values has been examined; and (iii)~characterizes how the distribution behaves across the interval. We validate CAP in a case study of the simplest possible program under test, \textsf{INC}: a single nested for-loop whose parameter is the number of iterations and whose runtime is expected to grow linearly. We measure \textsf{INC} over task lengths from one second to about 4.5~hours, in two series of experiments conducted \fix{\shorten{}on five similar processors.} Even for this \fix{trivial} program, we observe complex and unexpected yet highly repeatable behavior: binormal distributions whose peaks ``bounce,'' ``move through each other,'' or ``merge into a normal and later divide,'' and normal components that change in strength. That such smooth, repeatable, yet intricate behavior arises from so simple a program suggests that an important mechanism is at work that deserves further study. We hypothesize possible causes of this behavior.
\end{abstract}



\maketitle

\section{Introduction\label{sec:intro}} 
In the field of performance analysis, understanding and predicting runtime behavior is critical, particularly in largely compute-bound programs where runtime variability is generally expected to be minimal. However, recent observations challenge this assumption, revealing unexpected non-deterministic runtime even for simple computational tasks, performed in standard computing environments.

\begin{figure}
\centering
    \includegraphics[scale=0.33]{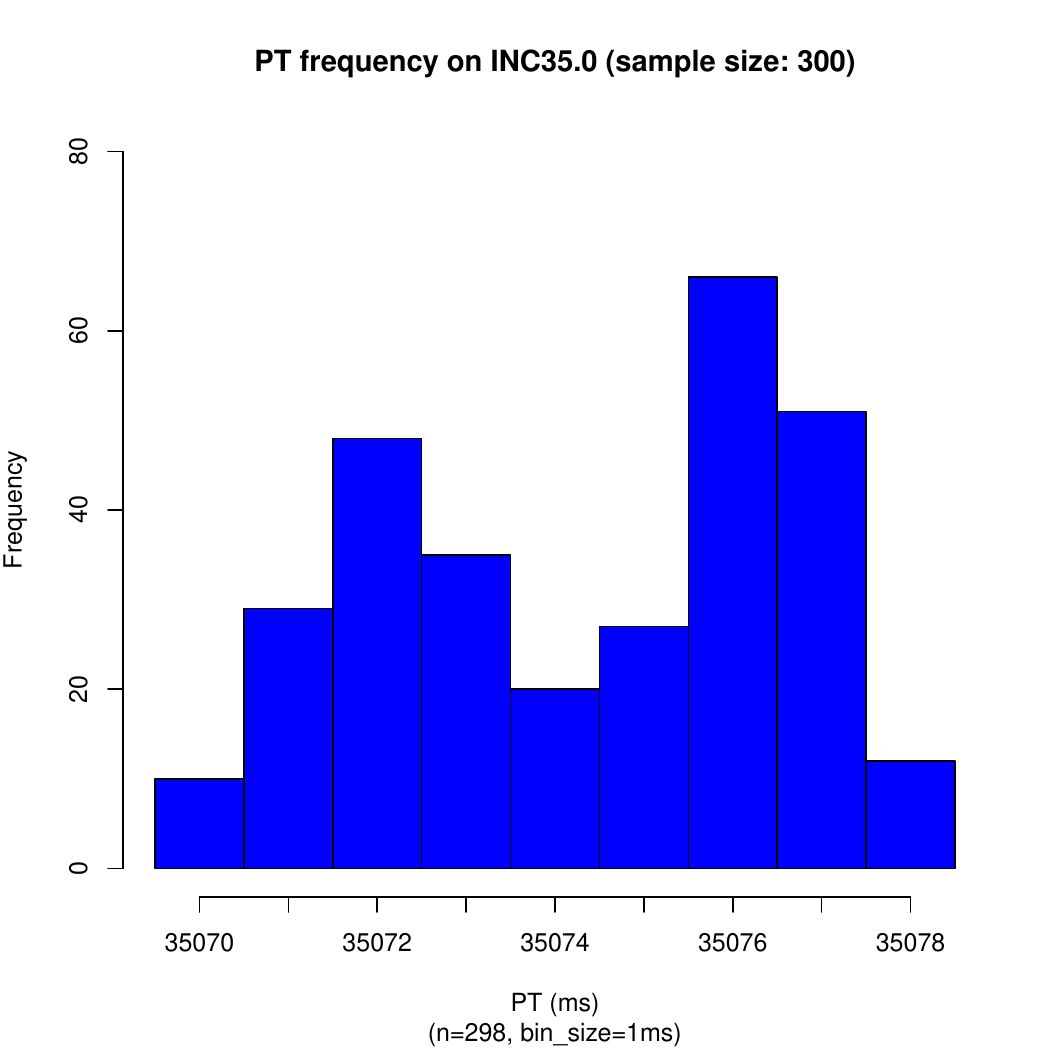}
	\caption{Histogram of runtimes of a simple nested-for-loop program~\label{fig:inc35_sec_pt_hist}}
\end{figure}

Figure~\ref{fig:inc35_sec_pt_hist} displays the runtime distribution of a simple no-I/O, pure-computation plain-C program, running in an environment that minimizes external interference. \fix{As exhibited in Appendices~\ref{sec:c_code} and~\ref{app:assembly_code}}, this program merely increments an \fix{\texttt{unsigned long long} variable} in a nested for-loop, running for a specified task length nominally expressed in terms of seconds. (Throughout this paper, the same short program will be used, except that the specified task length may vary, requiring recompilation.)  We ran this program 300 times, employing a novel but straightforward execution time measurement protocol~\cite{suh2017emp}.  After removing outliers, we observed two peaks in the measured distribution, at 35,072~msecs and 35,076~msecs, respectively. \fix{(See Figure~\ref{fig:inc35_sec_pt_hist}.)}

Specifically, the \fix{observed} runtime distribution \fix{for this task length of 35 seconds} displayed significant bimodality (or, to put it loosely, binormality). We had expected the runtime not to vary by much but to be almost deterministic: repeatable within a narrow range, as there was little or no external influence on or interference with the program. However, the stated unusual distribution of runtimes was observed.  We have tried to understand why bimodality occurs, but have not found a definitive answer.

Existing research has extensively covered non-deterministic behaviors in complex and
multithreaded systems, with and without I/O, and has attributed any observed runtime variability to well-understood factors such as CPU scheduling, memory contention, and environmental noise. However, the literature lacks a focused investigation into whether structured non-determinism may occur unexpectedly even in simple, compute-bound programs executing in seemingly well-understood environments.

It is critical to understand under what circumstances compute-bound programs, which theoretically should exhibit stable (deterministic) performance, can display non-deterministic and even bimodal or multimodal measured runtime distributions. Such behaviors are of concern, as they suggest that even the most basic computational tasks on present-day hardware, supported by mainstream operating systems such as Linux, may have unpredictable measured performance, of undetermined origin and perhaps affecting the performance of higher-level applications. 

An interesting supplemental finding is that the runtime distributions that we observed are {\em parametric}, that is, their shape (e.g., the extent of their bimodality if present, and the separation between the two peaks) depends on the task length parameter, changing quite smoothly across increasing task length.  Overall, our findings suggest the presence of one or more underlying factors, such as execution states or modes, which may induce a varying amount of variability of a two-valued kind; but at present, the exact causes remain elusive.  Further investigation of the microarchitectural and environmental factors at play seems called for, to improve the performance reliability of compute-bound applications and of higher-level applications also.

The contributions of this study are as follows.

\begin{itemize} 
\item We review how variations in the number of iterations of a very simple for-loop program can contribute to variability of the runtime of that program, considering possible factors such as cache utilization and branch prediction success rates.
\item We develop an experimental protocol that can reveal the conditions under which combinations of unimodal and bimodal runtime distributions might occur in compute-bound programs, guiding further research and practical applications.
\item We run a \fix{very simple} possible compute-bound program, using our data collection and analysis protocol(s), and discover several interesting phenomena mentioned above.
\item We demonstrate that, as regards program runtimes and their distributions, there are complex and interesting behaviors that we do not yet fully understand.
\end{itemize}

Section~\ref{sec:related_work} reviews the previous literature on \hbox{non-deterministic} runtimes that may be relevant to understanding the variability mentioned above.
Section~\ref{sec:prelim} 
presents our research problem. In Section~\ref{sec:protocol}, we carefully explain our experimental protocol.
Section~\ref{sec:evaluation} enumerates six research questions about our proposed protocol, briefly discusses our specific experimental platform, and examines several very interesting phenomena that emerged from our measurements. 
In Section~\ref{sec:discussion}, we explore in some detail potential sources of the non-determinism we encountered in the observed runtimes. 
We end with some further questions raised by the interesting behavior we observed in the running time over varying task length of a program that is very simple, though executing on a highly complex hardware/software system.

\section{Related work\label{sec:related_work}} 
This section reviews a rich body of literature on investigations into non-deterministic measured runtimes and \fix{some} possible origins.  Of the following categories, all but the last may be relevant to our results on parametric and \hbox{non-unimodal} runtime distributions displayed by compute-bound simple loops. After the experimental results are reviewed in Sections~\ref{sec:protocol} and~\ref{sec:evaluation}, we will discuss in Section~\ref{sec:discussion} \fix{some} possible origins of the non-deterministic execution times that we observed.

\paragraph{\textbf{Hardware and OS variability}}  Becker et al.~\cite{becker2018measuringsoftwareperformancelinux} review hardware and low-level OS features that may have a significant impact on timing or measurement and should potentially be controlled, though some are specific to multi-core processors and multi-threaded applications.  Of particular interest is the non-determinism of on-chip hardware performance counters.  Weaver et al.~\cite{weaver2013non} found that real-world performance monitoring units (PMUs) in x86-64 chips display run-to-run variability and overcounting, perhaps due to speculative execution and microarchitectural quirks.  In large real-time applications, hardware and low-level system software stochasticity are present but are accompanied by higher-level sources of execution-time non-determinisms, such as data-flow related variability~\cite{alcon2020timing,alcon2023main}.

Our work examines execution-time distributions in a simple nested-loop-based computation (ten lines of C code; see Appendices~\ref{sec:c_code} and \ref{app:assembly_code}) to avoid the effects of well-known, higher-level sources of non-determinism and timing irregularities. However, run-to-run variability of PMUs, if present, is more difficult to avoid or rule~out.

\paragraph{\textbf{OS noise and its sources}} This is a large subject, as `noise' or `jitter' in the OS-mediated execution of an application without I/O, meaning that its execution time is non-deterministic, can arise in many ways.  Even without hardware interrupts, 
OS noise can originate from context switching in a multi-tasking system between executables, including d{\ae}mon processes, if any, and also kernel threads (background processes running in the kernel).  
See, especially for Linux, Morari et al.~\cite{morari2011quantitative} and De Oliveira et al.~\cite{de2022operating}.

A significant source of non-determinism on a single-core system may be periodic timer ticks used by the OS\null. In Linux, execution is interrupted up to a thousand times per second, even if there is only a single user-level application running on a CPU, and context is switched to the kernel. Kernel data structures are touched and brought into the cache, possibly evicting application data and potentially slowing down the application.  The issue of timing ticks is discussed by Lameter~\cite{lameter2009shoot} and Akkan et al.~\cite{akkan2013understanding}, and the latter suggested the need for a tickless kernel, originally because of its relevance to HPC~\cite{akkan2012stepping}.  
The motivation is generally to reduce OS interference on HPC applications~\cite{karnerunderstanding,beckman2008benchmarking}.

Our work examines execution-time distributions in a minimalistic compute-bound program (again, see Appendix~\ref{sec:c_code}) in an OS (Linux) environment with periodic timing ticks but no significant d{\ae}mon processes and, for some loop lengths, finds exit time distributions with an unusual feature: bimodality, i.e., the presence of two peaks, for example, such as those occurring in \textsf{INC4}, \textsf{INC8}, \textsf{INC32}, \textsf{INC64}, and \textsf{INC16384} in Figure~\ref{fig:runtime_dynamics} in Section~\ref{sec:runtime_dynamics}.

\paragraph{\textbf{OS Noise --- empirical investigations}} Empirical investigations of OS noise and its effects have included the building of software tools.  Mimura Gonzalez et al.~\cite{gonzalez2017jitter} developed Jitter-Trace, a tool that exploits the standard Linux \texttt{perf} infrastructure to trace the jitter caused by each \hbox{task-level} kernel activity (the goal being the implementation of strategies for OS noise mitigation).  Westberg~\cite{Westberg1795445} developed another tool for examining OS background noise.  De Oliveira et al.~\cite{de2022operating} have developed and used an in-kernel tool called \textsf{osnoise}, a tracer of noise experienced by an application.  (See also Akeesh Bharadwaj~\cite{aheesh22}.)  Liao and Lin~\cite{liao2024tacvar} recently developed TacVar, a tool for examining timing measurement variability on x86 systems, revealing inconsistencies caused by OS noise, cache effects, and instruction order fluctuations.

Sultan et al.~\cite{sultan2019survey} ran the benchmark program \texttt{bzip2} from the SPEC benchmark suite multiple times on an Intel I7 desktop, investigating not so much execution time but CPU temperature and power consumption, and found large variations in the latter.  However, they did not attribute them to specific microarchitectural behaviors.  Other empirical work related to OS noise includes investigations of the sensitivity of large-scale applications to kernel-level noise injection~\cite{ferreira2008characterizing}, the effects of platform-dependent OS noise on the portability of a compute-bound but parallel application~\cite{poenaru2021performance}, and the effects in a particular Linux application of reducing context switches by replacing system calls (i.e., kernel calls) by \textsf{vDSO} (\textbf{v}irtual \textbf{D}ynamic \textbf{S}hared \textbf{O}bject) calls~\cite{dantas2018evaluation}.

In the empirical work reported here, a bimodal runtime distribution for a simple compute-bound loop was found, and the shape of the distribution (e.g., the relative locations and magnitudes of the two peaks) depended on a parameter: the number of iterations of the loop. 

Our parametric studies of the variability of measured runtimes of short compute-bound pieces of code, such as loops, suggest further investigation of whether the variability is attributable to specific low-level OS features or microarchitectural behaviors.

\paragraph{\textbf{Cache-related non-determinism}} Interactions between caches and periodic timer ticks have already been mentioned.  In fact, caches, multi-level or otherwise, are well-known sources of execution-time non-determinism on the application level that are difficult to characterize, even if the cache details are non-proprietary and documented.  Dalsgaard et al.~\cite{dalsgaard2010metamoc} discuss how hardware modeling, including that of cache-enabled systems, can provide safe upper bounds on execution times for hard real-time systems.  Garetto et al.~\cite{garetto2016unified} give a unified treatment of the performance analysis of interactive caches.
That said, our simple compute-bound loop has but four variables, each an \texttt{unsigned long long}, comprising \emph{in toto}, all of 16 bytes. Thus, cache effects should be minimal.

\paragraph{\textbf{Network-related non-determinism}} Execution times in networked and cloud computing can be stochastic (non-deterministic) due to runtime fluctuations in network latencies and bandwidths~\cite{de2022noise}.  This is of particular importance in the mitigation of data movement overheads across varying HPC workloads~\cite{giannoula2023daemon}.
Note, though, that our loop does not touch the network.

\section{Problem statement\label{sec:prelim}}
While our research has exhibited consistent bimodal distributions in the runtimes of \hbox{compute-bound} programs across varying task lengths, the \emph{underlying causes} of the non-determinism, its bimodality, and the way in which it is affected by the task length remain unclear.  We therefore focus in the heart of this paper on more basic matters: data generation and analysis.

We first design a reliable data collection protocol (CP) for obtaining parametric runtime distributions.  In an ancillary investigation, we examine the extent to which runtime outliers can be attributed to d\ae{mons} and other extraneous, regularly scheduled processes.  The data produced by CP are ``cleaned'' by removing such outliers.  We also design a data analysis protocol (AP) for fitting, or more precisely, statistically modeling, the resulting runtime distributions and identifying patterns in their shape and dependence on task length. 

Together, CP and AP make up our collection and analysis protocol, referred to as {\em CAP}.

\section{Detailed methodology\label{sec:protocol}} 
To identify and characterize runtimes in a given program, we employ a systematic approach to measuring and analyzing the runtime data, focusing on varying task lengths and controlled environmental conditions. 
Initially, we examine the consequences of allowing the task length to grow geometrically.
In Section~\ref{sec:data_collection_protocol}, we include a full description of our data collection protocol.  
The protocol forms a histogram of the execution times measured at each task length. In Section~\ref{sec:application}, we explain how we apply this protocol to the simplest possible C program, comprising a single for-loop. 

In Section~\ref{sec:data_analysis_protocol}, we subject the resulting data to our analysis protocol.  Due to the observed bimodality in the data, we model each histogram by a fitted binormal distribution, specifically a weighted mixture of two normal distributions.  (This is a specific Gaussian mixture model.)  Across successively larger task lengths, this model reveals a \emph{series of transitions} between \emph{differently shaped} fitted runtime distributions, as seen for instance in Figure~\ref{fig:runtime_dynamics}, in Section~\ref{sec:evaluation}.

The output of this statistical analysis is an evolving binormal distribution, as we will discuss in detail 
(Section~\ref{sec:evaluation}). Specifically, as the task length changes, we observe that the dynamics of the binormal distributions of execution time involve two normal distributions either (i)~\emph{moving} toward each other, (ii)~\emph{being merged} into a single normal distribution, or (iii)~\emph{separating} from a single normal distribution into two distinct distributions.

\FloatBarrier
\subsection{Data collection protocol\label{sec:data_collection_protocol}}
Our initial protocol, termed the ``Collection Protocol,'' or \emph{CP}, collects data on the execution time of a program. This protocol consists of four steps: (1)~form batches, (2)~measure execution times, (3)~remove outliers, and (4)~form histograms, which we will shortly explain in detail.

\begin{algorithm}[!htbp]
\caption{\textsf{INC}, the program under test, with task length parameter $tl$ being the number of seconds specified~\label{alg:INC}}
\newcommand\mycommfont[1]{\textit{\textcolor{black}{#1}}}
\SetCommentSty{mycommfont}
\SetAlgoLined
\SetKwInOut{KwInput}{Input}
\SetKwInOut{KwOutput}{Output}
\DontPrintSemicolon
\KwInput{$tl$}
\KwOutput{None} 
\tcp{$k$ $=$ $tl$ $\times$ $COEF$ (refer to Listing~1 in Appendix~\ref{sec:c_code} and Section~\ref{sec:application}.)} 
$k$ $\leftarrow$ Translate $tl$ to a length of (incrementing) work to run. \\
\For{$i$ = 1 \KwTo $k$}{
     \For{$j$ = 0 \KwTo $\uintMax-1$ by 1}{
        $v$++;  \ \ \ \ \ \ \ \ \ \ \ \  \ \ \ \ \ \ \ \ \ \ \ \  \ \ \ \ \ \ \ \ \ \tcp{$v$: a dummy variable} 
     }
}
\end{algorithm}

We refer to the program being studied by this collection protocol as the "incremental program under test," which we abbreviate as \textsf{INC}. The simplest case is shown in Algorithm~\ref{alg:INC}. This \textsf{INC} takes an input and performs a simple for-loop, for which we measure the running time, termed the \emph{program time} (PT).

The \emph{task length} ($tl$ in Algorithm~\ref{alg:INC}), or ``\textsf{INC} number,'' a single positive integer, determines the program time, and the program is expected to take longer to process at larger task lengths. 
Another example of a program parametrized by task length would be a program that sorts an input list of elements (considered briefly in Section~\ref{sec:repeatable_pts}). In this case, the task length may be the number of elements in the input, or for a fixed number of elements, the task length might indicate the degree to which the sequence is out of order. Hence, there may be different definitions of ``task length,'' each with its own characterized dynamic behavior.

CP, our collection protocol, requires that the task length be a single integer. At a given task length, we execute the \textsf{INC} and measure its \emph{execution time}, which includes the program time as well as the time taken by any other processes that ran during the execution of that \textsf{INC}. (That said, we have tried to minimize these other processes. In particular, we do not have \textit{any} other \underline{user-level} processes running. Also, we have minimized, to the greatest extent possible, \underline{d{\ae}mon} processes during the execution of that \textsf{INC}, as will be discussed in Section~\ref{sec:evaluation}.) Such an execution is called a {\em run}. 

Importantly, if we execute the program multiple times on exactly the same \textsf{INC} number, the corresponding execution times make up a distribution due to \hbox{non-determinism}, the analysis of which is the focus of this paper. Thus, we perform a fixed number of runs at each task length, with the set of runs for a given task length termed a {\em batch}.

At a high level, our data collection protocol performs the following steps. 
First, it creates a batch of executions for each \textsf{INC} number, runs the batch, measures the execution time of each run within that batch, and drops extreme outliers from the batch.
Then, for each batch, the protocol forms a histogram of the execution times measured at that task length. 
After data collection, each histogram will be modeled by a fitted binormal distribution or a weighted mixture of two normal distributions, as will be discussed in Section~\ref{sec:data_analysis_protocol}. 

The collection protocol itself consists of the aforementioned four steps, numbered, named, and described more precisely in the list below.  They are parameterized by the following five settings:
\begin{itemize}
\item $M$, the initial task length (\textsf{INC} number);
\item $G$, the geometric growth factor on task lengths (where $G$ = 2 \fix{corresponds to doubling});
\item $L$, the largest exponent considered in the geometric growth on task lengths (the maximum task length);
\item $R$, the resolution of timing measurements; and 
\item $B$, the minimum batch size, though for almost all \textsf{INC} numbers we used a much larger batch size.
\end{itemize}

\noindent (1) (\textbf{Form batches}) Determine the task lengths that increase geometrically as $M {\times} G^{i}$ for $i = 0, \dots, L$, that will be considered, and their corresponding batch sizes.  (As we will see in a subsequent step, the sequence may be refined later to determine the fine-grained structure of the evolution of the runtime data over increasing \textsf{INC} number; the geometric progression simply provides the gross structure of the evolution.)

\begin{figure}
\begin{center}
\includegraphics[scale=0.5]{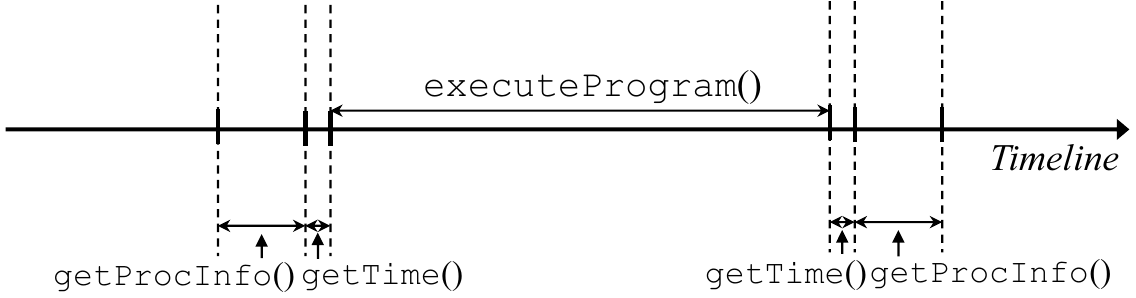}
\caption{Our measurement approach~\label{fig:meas_ptcl}}
\end{center}
\end{figure}

\noindent (2) (\textbf{Measure execution times}) 
For each batch and each run in the batch, we turn off (many) noncritical d{\ae}mon processes and then apply the EMPv4 timing protocol~\cite{suh2017emp}, in which `EMP' refers to ``execution timing protocol'' and `v4' to version 4 of that protocol, to obtain a clean measurement of the actual execution time of the \textsf{INC} to whatever minimum resolution $R$ is available, thus, in milliseconds~\cite{suh2017emp}. Figure~\ref{fig:meas_ptcl} displays the overall measurement procedure. 

Algorithm~\ref{alg:meas_proc}, which is the heart of Step 2 of the collection protocol, measures the cumulative execution time of a specified number of iterations of the designated program (a batch). For the purpose of this paper, the designated program is the \textsf{INC}, displayed in Algorithm~\ref{alg:INC}. 
We use interprocess communication to have the collection protocol instruct the \textsf{INC} program to start and for the \textsf{INC} program to notify Algorithm~\ref{alg:meas_proc} that it is finished, as shown in line~4.

This algorithm and the methods it calls are implemented in Java; the program under test is implemented in C. The operating system (Linux) is primarily implemented in C, with some components written in C++. 

\begin{algorithm}[t]
\caption{Measuring the execution time of a given program (in this case, \textsf{INC}) for a specified number of repetitions (a batch)~\label{alg:meas_proc}}
\newcommand\mycommfont[1]{\textit{\textcolor{black}{#1}}}
\newcommand{\Kw}[1]{\textbf{{#1}}} 
\SetCommentSty{mycommfont}
\SetAlgoLined 
\SetKwInOut{KwInput}{Input}
\SetKwInOut{KwOutput}{Output}
\DontPrintSemicolon
\KwInput{$\prog$ (a program under test), \\ $\numRep$ (how many times to execute)}
\KwOutput{A list ($resList$) of total execution results (\Kw{class} \texttt{ExecRes} objects)}
$resList$ $\leftarrow$ initialize a list \\
\For{$k = 1$ \KwTo $\numRep$}{
       $\bfps$ = $\gpi$(); \ \ \ \ \ \ \ \ \ \ \ \ \tcp{return a Java \texttt{HashMap} object}
       $\stm$ = $\gtm$(); \ \ \ \ \ \ \ \ \ \ \ \ \ \ \ \ \ \ \ \ \ \tcp{get system clock time}
       $\eput$($\prog$); \\
       $\etm$ = $\gtm$(); \\
       $\afps$ = $\gpi$(); \ \ \ \ \ \ \ \ \ \ \ \ \ \ \tcp{return a Java \texttt{HashMap} object}
       $\et$ = $\etm$ - $\stm$; \\
       $\procDiff$ = $\getProcDiff$($\bfps$, $\afps$); \\
       $resList.add$($k$, \Kw{new} \texttt{ExecRes} ($\et$, $\procDiff$)); \tcp{store $k$-th execution results}
}
\Kw{return} $resList$;
\end{algorithm}

Algorithm~\ref{alg:meas_proc} invokes \textsf{INC} program for the stated number of repetitions, timing each of these invocations. Determining execution time is an intricate matter, as we now explain.

Line~1 initializes the $resList$ object, which will contain all the execution results extracted by \textsf{INC}\null.
Lines~3 and~7 record per-process measures for all processes into the corresponding data structures (the $\bfps$ and $\afps$ \texttt{HashMap} objects), capturing system snapshots before and after the execution of \textsf{INC}, at Line 5 by accessing the Linux \texttt{proc} file system~\cite{linux_proc}, respectively. The results of lines~3 and~7 are Java data structures, each having 17 fields, four of which are particularly germane to our investigation: (i)~number of user ticks, (ii)~number of system ticks, (iii)~number of minor page faults, and (iv)~number of major page faults. If the number of minor page faults or major page faults is at all significant (that is, if the PT of a particular execution is more than two standard deviations from the mean PT at that \textsf{INC} number), we drop only that specific run from our study. The number of user ticks and the number of system ticks for the accepted executions are utilized to compute the program time of \textsf{INC} for the specified number of repetitions.

Line~8 computes the elapsed execution time of \textsf{INC} as the difference between $\etm$ and $\stm$. Line~9 computes the \emph{procDiff}, which contains the \textit{changes} to these measures, that occurred during \textsf{INC} program execution to the particular measures of interest, in particular, the number of user ticks (of this and all other processes running during this execution) and the number of system ticks (again, during execution of this process, including system activity initiated by other processes running during this execution), using the $\getProcDiff$ function.  
Finally, line~10 adds to $resList$ the elapsed time and per-process measure differences for each repetition, and line~12 returns the total execution results.

After completing a batch of runs, the per-iteration program time (PT) of \textsf{INC} is calculated by summing the user and system ticks of \textsf{INC} for each iteration.

\noindent (3) (\textbf{Remove outliers}) At each task length (\emph{tl} in Algorithm~\ref{alg:INC}) indicated by \textsf{INC} number, drop the extreme outliers from the batch: those runs whose measured time is more than two standard deviations from the batch mean. The presence of these outliers, and the reason for dropping them, are discussed at length in Section~\ref{sec:phenomenon} below.

\noindent (4) (\textbf{Form histograms}) At each task length, for each batch (of size \texttt{NUM\_REPETITIONS}) resulting from the previous step (removing outliers), first form \textit{histogram bins} and distribute the remaining execution times for the batch into those bins. Then choose the \textit{bin width} as an integral number of $R$ units to ensure that the number of bins ($BN$) falls within a specified interval. If this is not possible due to there being too few distinct measured execution times in the batch (on account of the minimum resolution $R$), then reject this batch.

\FloatBarrier
\subsection{Application\label{sec:application}} 
We apply the aforementioned data collection protocol (CP) to a very simple C program (Algorithm~\ref{alg:INC}),  consisting of a single nested for-loop that increments an integer counter for a given number of iterations. Our approach is aligned with an earlier paper, which mentions that studying the running time of a small loop is a common practice related to the detection and evaluation of performance variability~\cite{liao2024tacvar}.

As stated before, we refer to this particular program (\emph{incr\_work}) as \textsf{INC}. In Algorithm~\ref{alg:INC}, we take the ``task length'' ($tl$) for \textsf{INC} to be a specified number of seconds, which we then translate to the number of iterations $k$ of the (inner) for-loop, such that the execution time of \textsf{INC} on a given computer is as close as possible to the specified number of seconds, $tl$. (So the version we call \textsf{INC1} runs for about 1 second, and so forth.) We study batches of \textsf{INC1} through \textsf{INC16384} ($2^{14}$ corresponding to about 4.5 hours per run). For our experimental machine and operating system (see Section~5.2), the size of the inner loop is based on the maximum unsigned integer value (\texttt{UINT\_MAX} = $2^{32}-1$). We then set the size of the outer loop, $k \approx 1,460,000,000$, for our particular machine, in Algorithm~\ref{alg:INC}. This ensures that \textsf{INC1} ($\emph{tl}=1$) runs for a single second, \textsf{INC2} runs for two seconds, and so on.

We assign the following values to the parameters of our experiment. For (i)~the \emph{initial task length}, we take $M = 1$. For (ii)~the \emph{geometric growth factor on task lengths}, we take $G = 2$. (Thus, successive task lengths initially double in our study.) For (iii)~the \emph{maximum exponent}, we take $L = 14$. Thus, we have 15 distributions in total. For (iv)~the \emph{minimum time resolution}, we take $R = 1$ millisecond: the reason is that we invoke the low-level Java method \texttt{System.currentTimeMillis()}, which returns the number of milliseconds since the hardware was last rebooted. Lastly, for (v)~the \emph{minimum batch size}, we take $B = 1000$ for almost all \textsf{INC} numbers, though we take $B = 300$ from \textsf{INC128} to \textsf{INC8192}, and 130 for the final \textsf{INC} number, which is \textsf{INC16384}, in which it took over four hours per run.

Figure~\ref{fig:runtime_dynamics}, in Section~\ref{sec:phenomenon} below, contains histograms obtained from our data, for particular \textsf{INC} numbers. We fixed the \textit{bin size} for each histogram such that the resulting plot shows neither excessive nor insufficient fluctuation in bin occupancy. We indicate the chosen bin size from 1 to 10 msecs and the number of samples ($n$) from 126 to 1000, for each \textsf{INC} number. In all cases, the number of bins ranged from~6 to~27. We do so to obtain a histogram that is sufficiently detailed to reveal the presence of bimodality and is not so fine-grained as to not yield bins with excessive fluctuations in bin occupancy. Hence, Figure~\ref{fig:runtime_dynamics} shows that, for some \textsf{INC} numbers, there is obvious bimodality (e.g., \textsf{INC8}), and there is alternation between unimodality and bimodality (e.g., between \textsf{INC2} and \textsf{INC4} and between \textsf{INC128} and \textsf{INC256}), as the \textsf{INC} number increases geometrically. Additionally, we observed that between \textsf{INC8} and \textsf{INC16}, the distribution morphed so that the higher peak shifted from being the left one to the higher peak being the right one.  A similar shift occurred between \textsf{INC2048} and  \textsf{INC4096}. 

These phenomena require further investigation, with more closely-spaced \textsf{INC} numbers to understand the details of these dynamic characteristics, as we will discuss in the next subsection.

\FloatBarrier
\subsection{Overview of data analysis protocol\label{sec:data_analysis_protocol}}
Our analysis protocol (AP) takes as input the timing data produced by the aforementioned collection protocol (CP). 
This execution time is a function of a single parameter (i.e., task length), where the measured execution times are sampled at varying task lengths. A bimodal distribution (in particular, a mixture of two normal distributions) is then fitted to this data for each task length.
AP then yields a series of fitted \fix{bimodal} distributions across the varying task lengths, which alternatively can be viewed as a single \fix{{\em evolving bimodal distribution}}. The dynamics of this evolution, as the task length changes, can exhibit several possible behaviors. We highlight two general kinds of behaviors based on the dynamics of the means of the two normal distributions and their relative weighting in the mixture.

\begin{enumerate}[label={\Roman*}.] 
    \item The {\em means} of the two normal distributions in the mixture can evolve in one of the following three ways as the task length increases.
        \begin{enumerate}[label=(\alph*)] 
            \item The two normal distributions remain {\em stable} (i.e., the distance between their means is relatively unchanged).
            \item The two normal distributions move {\em away} from each other (i.e., the
    distance between the means increases) as the task length increases. 
            \item The two normal distributions move {\em toward} each other.
        \end{enumerate}
    \item The {\em relative weighting} between the two normals can also evolve in one of the following four ways. 
        \begin{enumerate}[label=(\alph*)] 
            \item The weighting can remain {\em stable}.
            \item The weight of one distribution can {\em increase} and the other decrease.
            \item The weight of one distribution can decrease to zero, {\em collapsing} a
binormal distribution into a normal distribution.
            \item A normal distribution can {\em split} into a binormal one, each with non-zero weights.
        \end{enumerate}
\end{enumerate}

We note that the dynamics can involve \emph{both kinds of behavior, types I and II}, simultaneously. For example, consider a binormal distribution where the left normal, whose mean is less than that of the other distribution, moves towards the right normal while decreasing in weight, eventually collapsing into a normal distribution. (We will see exactly this behavior between \textsf{INC32} and \textsf{INC256}; see Figure~\ref{fig:runtime_dynamics}, below.)

The {\em dynamics of the evolution} of the distributions, for increasing task length, may thus be described by a sequence of triples, designated by [$\alpha$/$\beta$/$\gamma$], formed by the following.
\begin{enumerate}[label=(\greek*)]
            \item A specific range of \emph{task lengths}.
            \item A choice of Ia, Ib, or Ic, describing how the \emph{means} changed (or not).
            \item A choice of IIa, IIb, IIc, or IId, describing how the \emph{relative weighting} changed (or not).
\end{enumerate}

\noindent We term this sequence an ``{\em evolving binormal distribution}'', or, more generally, an ``{\em evolving bimodal distribution}''. The example in the previous paragraph exhibits the following dynamics.

\begin{itemize}
\item For task lengths 1--128, the two normals move towards each other, with the
  weight moving from one to the other, designated as [1--128/Ic/IIb] in terms of ($\alpha$), ($\beta$), and ($\gamma$).
\item At which point they merge, designated similarly as [128--512/Ic/IIc].
\end{itemize}

We note that such summaries of the evolution of the distributions are qualitative and relatively coarse. A more quantitative and finer-grained representation of the dynamics of the evolution of an execution-time \emph{normal} distribution, with no bimodality, augments this behavioral information with \emph{two} independent parameters (\emph{Mean} and \emph{StdDev}), at each task length. 

For a \emph{binormal} distribution, that is, a \emph{mixture} of two normal distributions, \underline{five} independent parameters (\emph{Mean1}, \emph{Mean2}, \emph{StdDev1}, \emph{StdDev2}, and \emph{Scale1}) are needed. 
Here, \emph{Scale1} is the weight of the first normal distribution in the binormal mixture.
Note that a sixth parameter, \emph{Scale2}, representing the weight of the second normal distribution in the binormal distribution, is not actually a separate parameter, because it will always be equal to $1 -$\emph{Scale1}.

These representations, either \underline{two} parameters ($Mean$, $StdDev$) in total for the normal distribution or \underline{five} parameters ($Mean1$, $Mean2$, $StdDev1$, $StdDev2$, and $Scale1$) in total for the binormal distribution, are associated with \underline{each task length} (rather than a contiguous range of task lengths). 

The analysis protocol (AP) following the collection protocol (CP) thus consists of the following steps.

\noindent (5) (\textbf{Fit normal/binormal distributions}) At each task length, for each batch resulting from Step 4, fit the measurements of the batch by a normal distribution, with two parameters, with either two parameters, \emph{Mean} and \emph{StdDev}, as well as a binormal distribution, that is one with five parameters, \emph{Mean1}, \emph{Mean2}, \emph{StdDev1}, \emph{StdDev2}, and \emph{Scale1}. In each fitting, distribution parameters are computed by maximizing the \emph{goodness of fit}, defined as the (negated) sum of squared differences between empirical bin occupancies and theoretical values.

\noindent (6)  (\shorten{}\textbf{Choose between two distributions}) This step determines whether a normal distribution is preferred over a binormal distribution. The rationale is that including a small mixture of a second, subdominant mode may not be appropriate: it may be due to sampling error.

If \emph{Scale1} (or 1-\emph{Scale1}) is quite small, i.e., less than 0.05, that justifies dropping the corresponding mode and regarding the execution-time distribution as unimodal (by default, normal) rather than bimodal (in particular, binormal). Here, 0.05 is a parameter of the analysis protocol.

If either of the two modes' centers (i.e., \emph{Mean1}, \emph{Mean2}) is located very close to the left edge (0) or the right edge ($BN$-1) of the range of bins, that also suggests rejecting the binormal fit, on the ground that the binormality is likely to be an artifact. Here, `very close' is taken to mean a distance less than 10\% of the total range of values.  This choice (10\%) is the only other parameter of the analysis protocol.  

As we will see in Sections~\ref{sec:phenomenon}--\ref{sec:runtime_dist_modeling}, a binormal distribution provides a better fit to the data in the vast majority of cases (except for five of the 175 \textsf{INC} numbers in our measurements, as shown by the fitted parameters of the normal/binormal distributions in Tables~\ref{tab:fitting1}--\ref{tab:fitting3}). A binormal fit is better in the sense that the aforementioned goodness of fit is increased. For many \textsf{INC} numbers, the bimodality is visually obvious, but even for most of the distributions that visually appear to be quite unimodal, the runtime data turn out to be fit better by a binormal distribution, except for the five cases just mentioned.

\noindent (7) (\textbf{Characterize the dynamics}) Once the above goodness-of-fit criterion for accepting bimodality (versus unimodality) is applied, one can determine whether each batch represents either a continuation of the dynamics of the previous batch (i.e., that at the next lower task length) or represents different dynamics. Such a determination determines whether two modes are actually crossing by examining the dynamics of \emph{Mean1} and \emph{Mean2} as the task length increases.  However, it should be noted that the fitting program always
yields \emph{Mean1} < \emph{Mean2}, by definition,  which means that distinguishing `crossing' modes from `bouncing' ones may be difficult.  If there are two nearby modes and their locations (when plotted) appear to cross as the task length increases, they
could be disambiguated by examining \emph{StdDev1}, \emph{StdDev2}, \emph{Scale1}, and \emph{Scale2}. This is perhaps more readily performed by a human being than by a (heuristic) algorithm. 

That being said, even at the \textsf{INC} number ranges of Tables~\ref{tab:fitting1}--\ref{tab:fitting3} in which some \textsf{INC} numbers are very close to each other, separated by only 0.125, such a separation is still not sufficient to be able to resolve whether \emph{peaks} are \emph{moving through} each other or \emph{relative positions of peaks} are \emph{changing} or \emph{relative sizes of peaks} are changing. As an example, we are not entirely sure what is happening between \textsf{INC20} and \textsf{INC20.125}. In contrast, it is pretty clear what is happening between \textsf{INC22} and \textsf{INC25} (which is separated by 3, which is 24 times larger than the separation just discussed). Between \textsf{INC22} and \textsf{INC25}, there are two peaks, with the left peak being much larger than the right peak (\emph{Scale1} > \emph{Scale2}), and their relative magnitudes (\emph{Scale1}, \emph{Scale2}) are fairly stable, and the separation between the two peaks, (\emph{Mean2}$-$\emph{Mean1}), does not change much.

In this way, such phenomena involving the aforementioned relative positions or sizes can be identified.  There are other phenomena, dealing not with \emph{Mean1}, \emph{Mean2}, but with the other binormal parameters, that can also be investigated.  For instance, by examining whether \emph{Scale1} and \emph{Scale2} cross each other, i.e., oscillate, one can decide whether the modes are interchanging their strengths one or more times, as the task length increases.

\noindent (8) (\textbf{Refine the granularity of the measurements}) %
Characterizing how the execution-time distribution changes as the task length increases may require data at a \emph{finer granularity} than was produced by successively doubling the nominal execution time.  This is the case in the task length regions where it appears that some kind of transformation of a binormal distribution is taking place, such as types I(b, c), II(c, d) above. We mention that the measurements in Tables~\ref{tab:fitting1}--\ref{tab:fitting3} include the doubling as well as numerous intermediate granularities that were later added.

If such a transformation appears to take place between two task lengths, the region \emph{between} them was investigated more intensively, by manually adding more \textsf{INC} 
numbers.  For example, we explored the transition between \textsf{INC64} and \textsf{INC128}. To understand this transition better, we produced histograms for \textsf{INC80}, \textsf{INC96}, and \textsf{INC112}.  This refinement step was repeated if further interesting transitions appeared.  By default, refinement consists of an investigation of the interval between two previously-examined task lengths.  
Hence, when preparing a more \hbox{finely-grained} plot of such quantities as the \emph{Means}, \emph{StdDevs}, and \emph{Scales}, as functions of the task length, we refined the intervals on either side in the same way. 

The extent to which refinement takes place (e.g., adding three intermediate \textsf{INC} numbers in the preceding example) was investigated experimentally by the authors.  
In this way, we were able to determine how such phenomena as `crossing,' `bouncing,' and `oscillating' of the modes in a bimodal or binormal execution-time distribution took place over small ranges of \textsf{INC} number.

This kind of `horizontal refinement' of plots could be coupled with `vertical refinement,' i.e., improvements to their vertical accuracy.  The latter could be obtained by increasing the sample size at any of the task lengths, decorating the plots by plotting empirical error bars, etc.  However, at this point, increasing the sample size may be impractical compared to the benefits of performing horizontal refinement by increasing the \textsf{INC} density. Hence, we did not utilize vertical refinement.

\section{Evaluation\label{sec:evaluation}}
In this evaluation, we attempt to answer the following research questions stemming from our experiments and proposed collection and analysis protocols (CP and AP).  The first questions deal with data collection (e.g., whether the periodic execution of OS daemons is properly taken into account).  The final questions deal with data fitting and the unexpected phenomenon of a nondeterministic execution time.

\FloatBarrier
\subsection{Research questions\label{sec:rqs}}
In our evaluation, we aim to answer the following research questions about our proposed collection and analysis protocols:%
\\

\begin{itemize}
    \item \textbf{RQ1}: How {\em reliable} is the \textit{CP protocol} in providing repeatable runtimes across compute-bound program(s)? (See \hbox{Figures~\ref{fig:et_plot}--\ref{fig:real_programs} in Section~\ref{sec:phenomenon}}.)
    \item \textbf{RQ2}: How {\em scalable} is the \textit{CP protocol} in Section~\ref{sec:data_collection_protocol} for collecting runtime data over increasing program task lengths? (See Figure~\ref{fig:runtime_dynamics} in  Section~\ref{sec:runtime_dynamics}.)
    \item \textbf{RQ3}: How {\em precise} is the \textit{CP protocol} for gathering the runtime data of the program with \hbox{fine-grained} task lengths? (See Figure~\ref{fig:inc_fg_collection} in Section~\ref{sec:fine_grained_measurement}.)
    \item \textbf{RQ4}: How {\em effective} is the \textit{AP protocol} in characterizing the runtimes of a (simple) compute-bound program? (See Figures~\ref{fig:et_plot}--\ref{fig:peak_pt} in Section~\ref{sec:phenomenon}.)
    \item \textbf{RQ5}: How {\em sufficient} is the \textit{AP protocol} to capture the non-deterministic runtime distribution of a simple compute-bound program? (See Figure~\ref{fig:pt_hist} in Section~\ref{sec:sev_pt} and Figure~\ref{fig:runtime_dynamics}--\ref{fig:hist3d_inc20_60} in Section~\ref{sec:runtime_dynamics}.)
    \item \textbf{RQ6}: How {\em well} does the \textit{AP protocol} fit the data on runtimes by a binormal distribution? (See Tables~\ref{tab:fitting1}--\ref{tab:fitting3} in Section~\ref{sec:runtime_dynamics}.)
    \item \textbf{RQ7}: How {\em widespread} across programs is the phenomenon of non-deterministic, bimodally distributed execution times? This phenomenon suggests deeper questions concerning the source of such complex behavior, which we observed even when repeatedly executing the simplest possible program. (See Section~\ref{sec:conclusion}.)
\end{itemize}

\FloatBarrier
\subsection{Experiment infrastructure}
Our experiments were conducted on an experimental platform, termed AZDBLab~\cite{Suh14}, which has been applied to multiple database management systems (DBMSes), with many millions of lines of code. This platform has an overarching goal: to determine fundamental limits concerning DBMS query execution. This infrastructure was quite helpful in examining a single, extremely simple program, given in Listing~\ref{sec:c_code} in the Appendix, comprising all of ten lines of code, the execution time of which is the focus of this paper.

Our experimental machines were configured with an \hbox{Intel} Core i7-870 Lynnfield 2.93GHz 
\hbox{quad-core} processor on an LGA 1156 95W motherboard with 8GB of DDR3 1333 dual-channel memory and a Western Digital Caviar Black 1TB 7200rpm SATA hard drive. (Each experiment was conducted on a single experimental machine.) 
We installed Red Hat Enterprise Linux (RHEL)~\cite{RedHat2} 6.4 with the 2.6.32 kernel.
We redesigned the platform's data collection schema to store the data (runtimes and
process snapshot images) collected from the run of a given program (termed \textsf{INC}). 
We ran a centralized database server, separate from the experimental machines, for data collection.

A \hbox{process-monitoring} program (called {\tt ProcMonitor}~\cite{suh2017emp}) ran on each experimental machine, communicating with the kernel to extract performance data. Using this program, we executed \texttt{measureExecutionTime}, as shown in Figure~\ref{alg:meas_proc}. For each execution, we recorded this execution data in the database and later extracted the runtimes (specifically, elapsed times and program times) for \textsf{INC} from the data.

We ran each \textsf{INC} program 1,000 times. For example, \textsf{INC100} had a total running time of over 27 hours. For tasks longer than 128 seconds, we reduced the number of runs to 300. For example, \textsf{INC256} had a total runtime of more than 71 hours, which is about 3 days. 
In the single case of the longest task (16,384 seconds, about 4.5 hours), we limited the number of runs to 130 due to the significantly long per-run execution time, which exceeded three weeks. The total amount of time was approximately 191 days (over six months), spread across four experimental machines.

\FloatBarrier
\subsection{Phenomena observed\label{sec:phenomenon}} 
In response to \textbf{RQ1}, we first discuss (in Sections~\ref{sec:bands}--\ref{sec:repeatable_pts}) the reliability of our collection protocol (CP) in measuring the execution times of compute-bound programs, including but not limited to this study's very simple C program with a parametrized outer loop that utilizes the \textsf{INC} number and contains a static inner loop.  We then focus (in Sections~\ref{sec:sev_pt}--\ref{sec:3d_hist}) on the phenomenon of nondeterministic execution times for compute-bound loops, even when outliers are removed.  Note that we use two types of program execution times: elapsed time (ET) and program time (PT). 
ET is computed as the difference between the wall-clock times measured before and after the execution of a given program. PT is calculated as the sum of the \emph{user time} and \emph{system time} of the program under test. In this paper, we distinguish ET from PT. In particular, since ETs are more likely to be tainted by d{\ae}mon processes~\cite{suh2017emp}, we generally focus on characterizing PT.

\begin{figure}
	\centering
	\subfigure[Per-execution ET on \textsf{INC16}]{
		\includegraphics[scale=0.35]{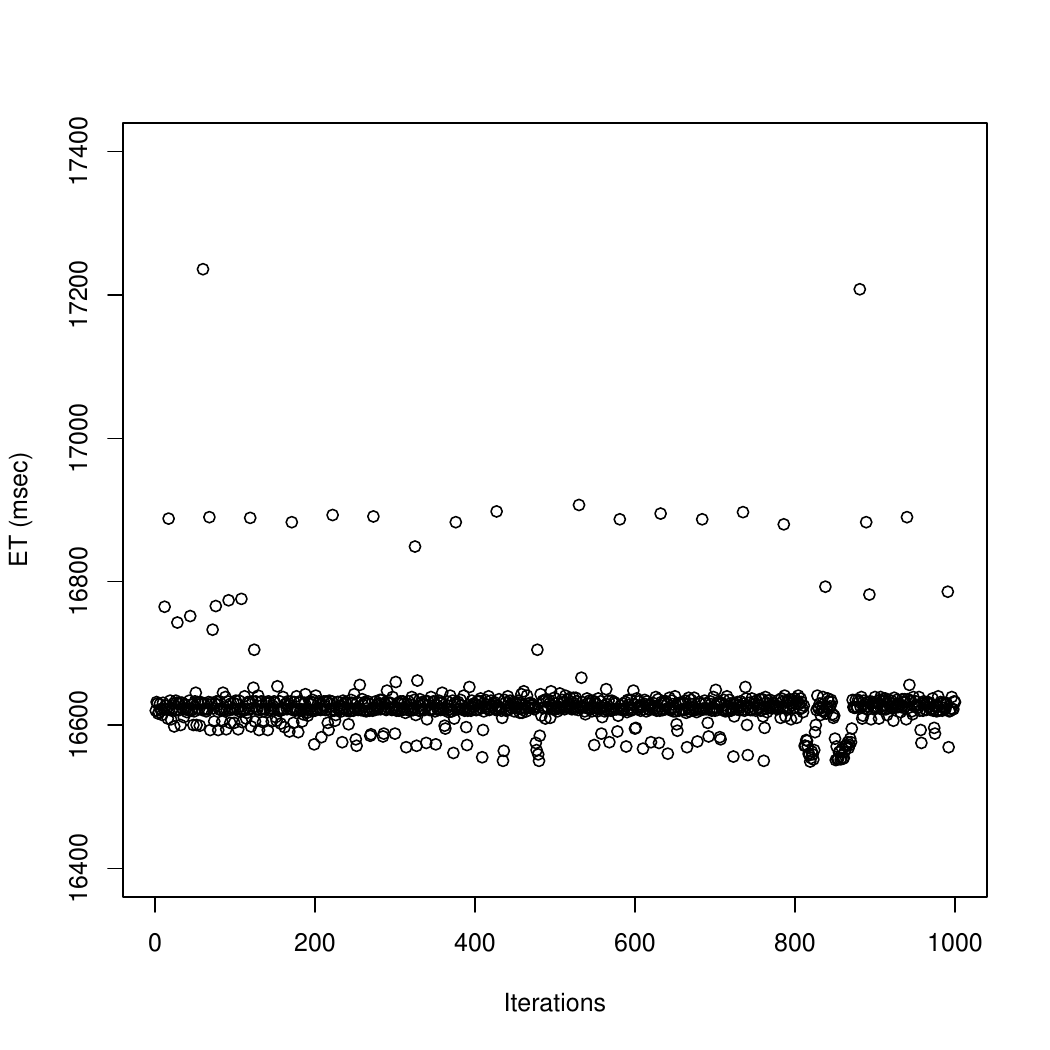}
		\label{fig:16_sec_ect}
	}
	\subfigure[Per-execution ET on \textsf{INC32}]{
		\includegraphics[scale=0.35]{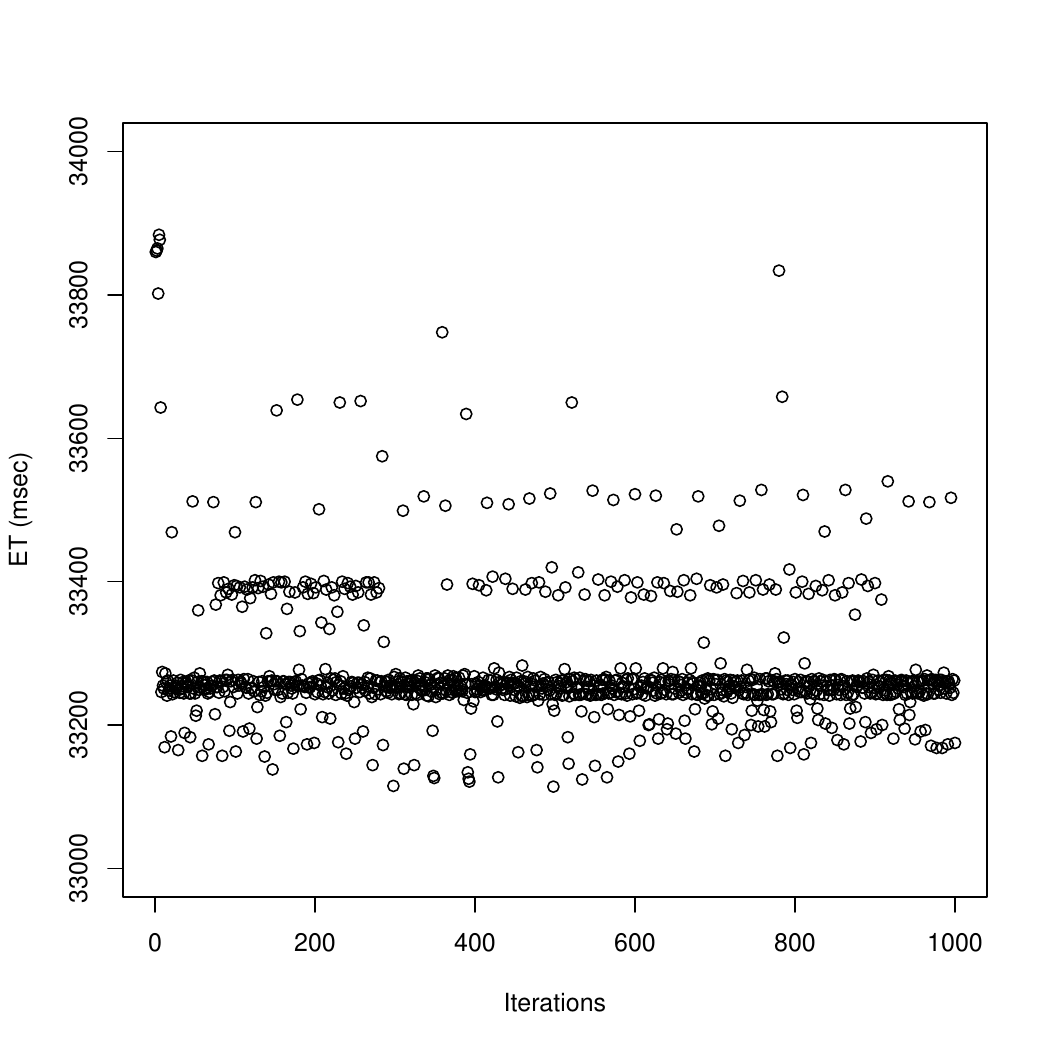}
		\label{fig:32_sec_ect}
	}
	\caption{Per-execution ET on \textsf{INC16} and \textsf{INC32}~\label{fig:et_plot}}
\end{figure}

\subsubsection{Different bands in elapsed time\label{sec:bands}} 
The first phenomenon we comment on, regarding the execution of our \textsf{INC} program, is that data on runtime are concentrated within a certain interval.
We initially presumed there would be little structure in ETs of a given \textsf{INC} program. But the presumption turned out to be wrong. As an example, Figure~\ref{fig:16_sec_ect} and Figure~\ref{fig:32_sec_ect} show the distributions of ET on \textsf{INC16} and \textsf{INC32} that were run 1000 times, respectively. (Note that we denote by \textsf{INC}$x$ the \textsf{INC} with $x$-second task length and that we obtained the ET data for these figures from EMPv2, version 2 of the execution time measurement protocol~\cite{suh2017emp}.)

As shown in the figures, we observed from these data that some ET records were concentrated within a certain interval, which we call a \emph{band}. Specifically, Figure~\ref{fig:16_sec_ect} exhibits 
a \emph{compact} band formed around 16,650 msec on the $y$-axis corresponding to most of the \textsf{INC} executions. 
A second, \emph{weak} band around 16,900 msec was formed as well.

Likewise, Figure~\ref{fig:32_sec_ect} illustrates a similar occurrence observed in \textsf{INC32}. 
Most of the $y$-axis values were clustered around 33,250 msec. 
There were also other higher weak bands around 33,400, 33,500, and 33,600 msec. Thus, in each experiment, we see a heavily clustered band formed by the median ET measurements, as well as one or a few weak bands above and/or below the main band.

Our hypothesis behind this somewhat complex phenomenon is that a higher band (slightly longer ET) is formed due to d{\ae}mon processes that periodically appear, thus affecting ET at certain executions. To test this hypothesis, we ran \textsf{INC32} many more times. We saw that several (raw) ET values ({\it e.g.,} 33,500 msec) at the 547th, 573rd, 600th, and 626th points exceeded the median ET value. The same tendency was captured at the 731st, 758th, 916th, 942nd, 968th, and 995th points, respectively.
It appeared that for every 26 or 27 executions, ET was higher than the median.
In particular, for \textsf{INC16}, the measured high ET value was observed every 51 executions. 
Based on these investigations, we concluded that other processes, except \textsf{INC}, were more often executed at the high ET measurements than usual. Since there were no other user processes besides \textsf{INC}, we infer that some d{\ae}mon processes may have contributed to forming some of the additional bands.

\FloatBarrier
\subsubsection{Periodic dips in program time\label{sec:pd_pt}}
We now turn our discussion to several phenomena regarding program time (PT), which concern a simple program under test.

One phenomenon we observed was \emph{periodic dips} in measured PT. Our presumption was that PT should be totally flat, as there exists no other element in PT except user time and system time of \textsf{INC}. Thus, PT would not include any external noise beyond the actual execution time of \textsf{INC}. But we found periodic dips in the \textsf{INC} executions.

\begin{figure}
	\centering
	\subfigure[Per-execution PT on \textsf{INC1}]{
		\includegraphics[scale=0.238]{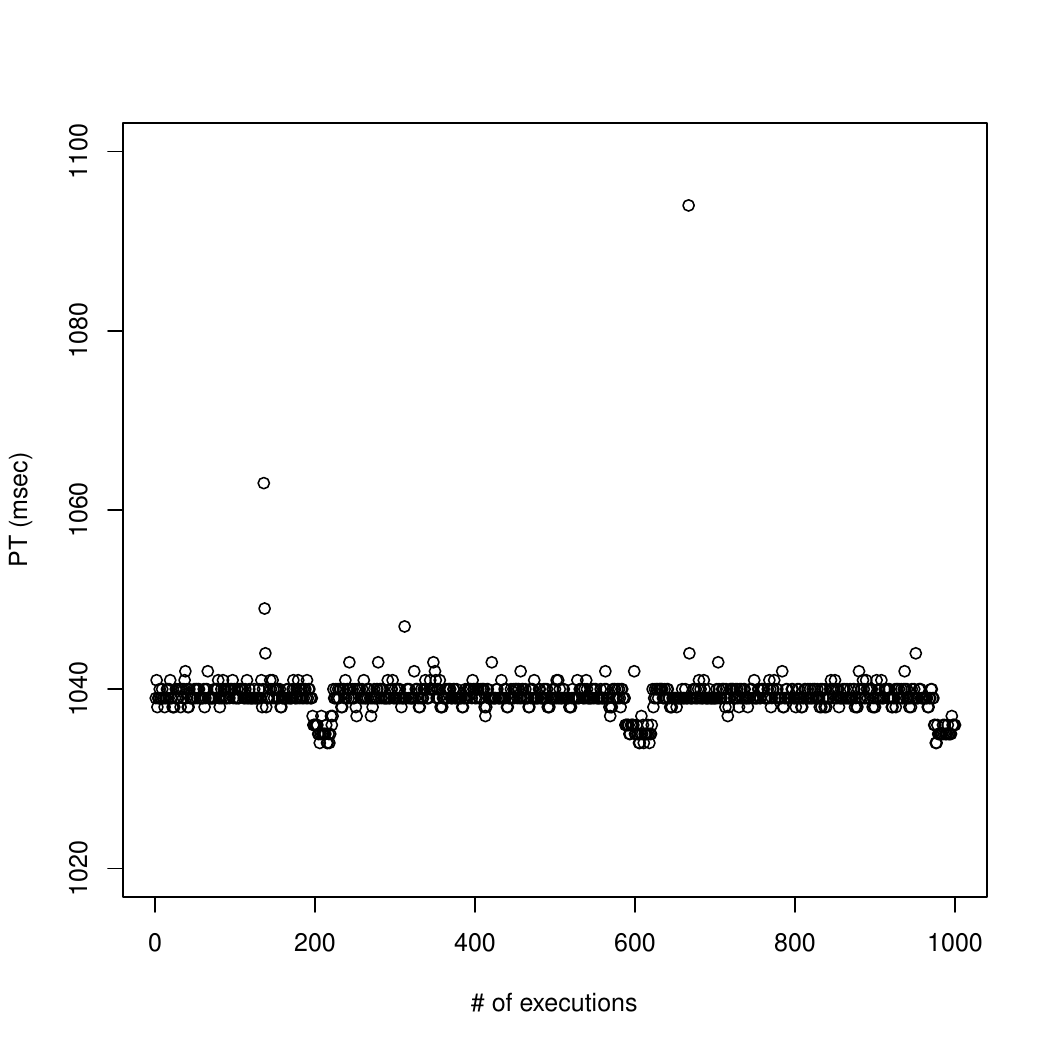}
		\label{fig:1_sec_pt_all}
	}
	\subfigure[Per-execution PT on \textsf{INC2}]{
		\includegraphics[scale=0.238]{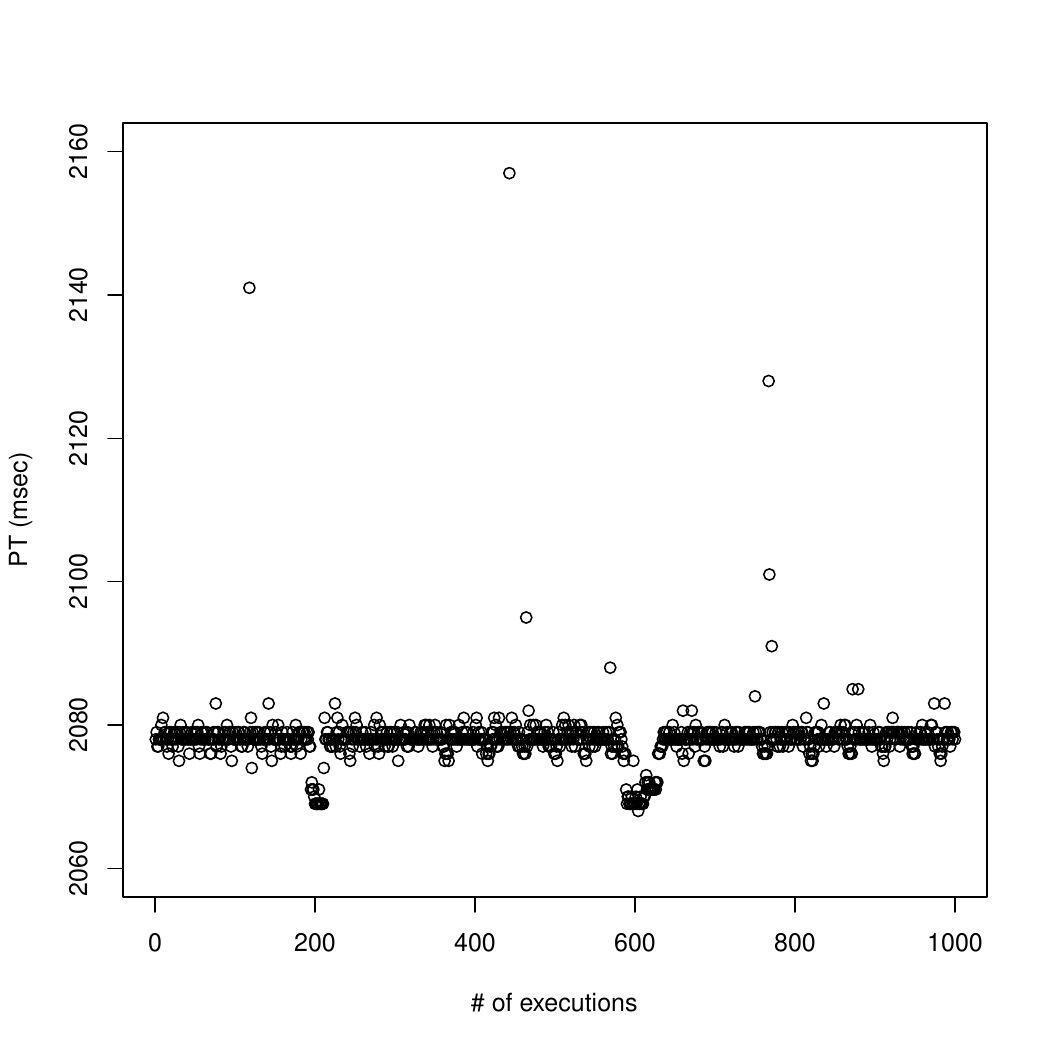}
		\label{fig:2_sec_pt_all}
	}
	\subfigure[Per-execution PT on \textsf{INC4}]{
		\includegraphics[scale=0.238]{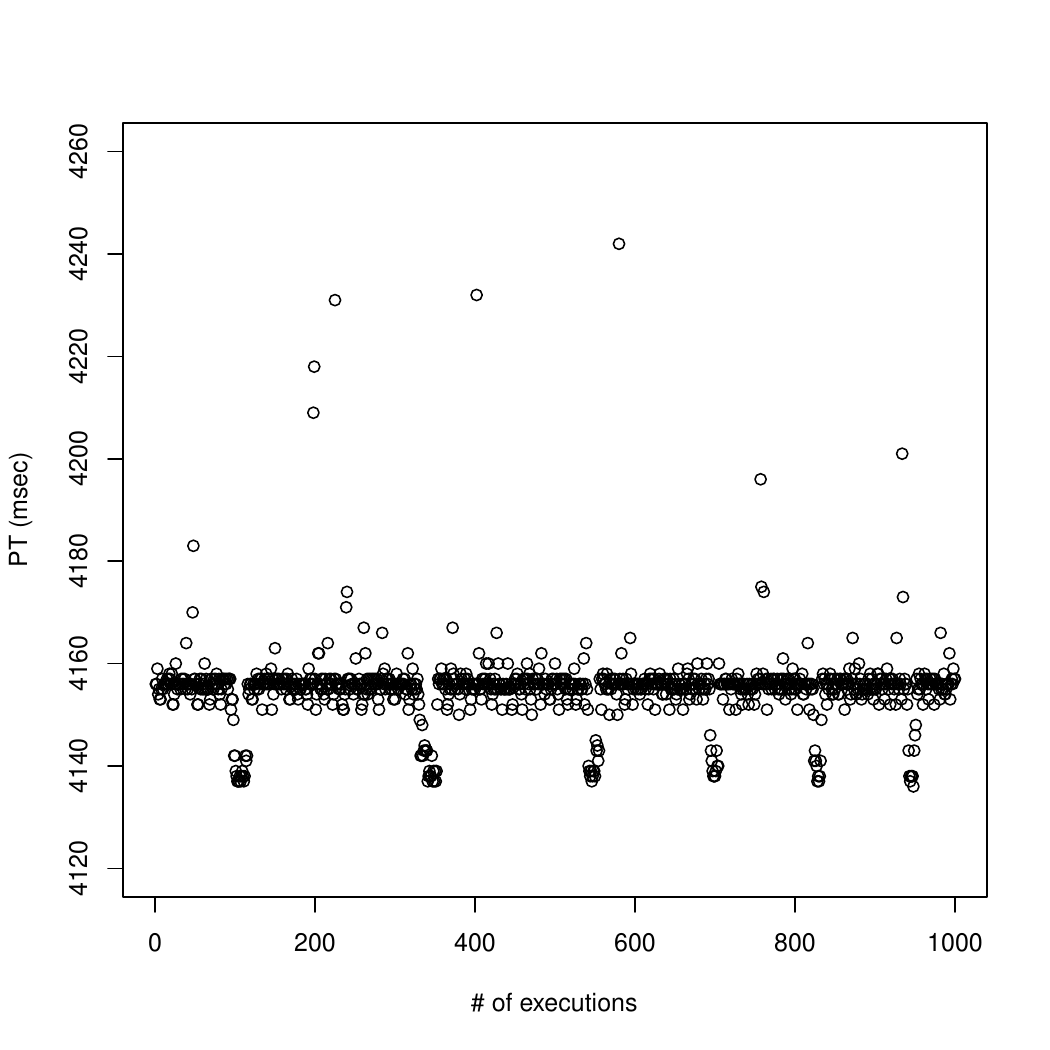}
		\label{fig:4_sec_pt_all}
	}
	\caption{Per-execution PT on \textsf{INC1}, \textsf{INC2}, and \textsf{INC4}~\label{fig:pt_all}}
\end{figure}

Figure~\ref{fig:pt_all} exhibits the distribution of PT in the experiments 
where the assigned task lengths were one, two, and four seconds. These data were collected by Version 2 of our protocol~\cite{suh2017emp}.

The PT values cluster around the median. However, the PT values dropped to a minimum at some point, and then the values bounced back up to the median. 
This pattern of dips repeats after a certain number of iterations; namely, this dip seems to occur periodically. Specifically, the dip first appeared after the 200th execution and reappeared approximately every 400 iterations, as shown in Figure~\ref{fig:1_sec_pt_all}. In \textsf{INC2}, these dips first emerged around the 200th execution, and they recurred after around 800 iterations, as illustrated in Figure~\ref{fig:2_sec_pt_all}. In Figure~\ref{fig:4_sec_pt_all},  the first dip was observed at around the 100th execution and repeated after approximately 800 iterations. Note that the $x$-axis values represent the execution number rather than the actual time. The same execution number across different tasks does not mean the respective actual times are the same. For instance, the 200th execution in \textsf{INC2} and \textsf{INC4} would occur around 400 and 800 iterations, respectively.

Our first hypothesis regarding the dips is that these dips are caused by adjustments by NTP (Network Time Protocol)~\cite{mills1991internet} used to synchronize its local system time to a server in the network. This hypothesis is based on the assumption that PT will be slightly shorter whenever the system time is corrected by the NTP d{\ae}mon (\texttt{ntpd}) process.

\begin{figure}
	\centering
	\subfigure[Per-execution PT on \textsf{INC1}]{
		\includegraphics[scale=0.238]{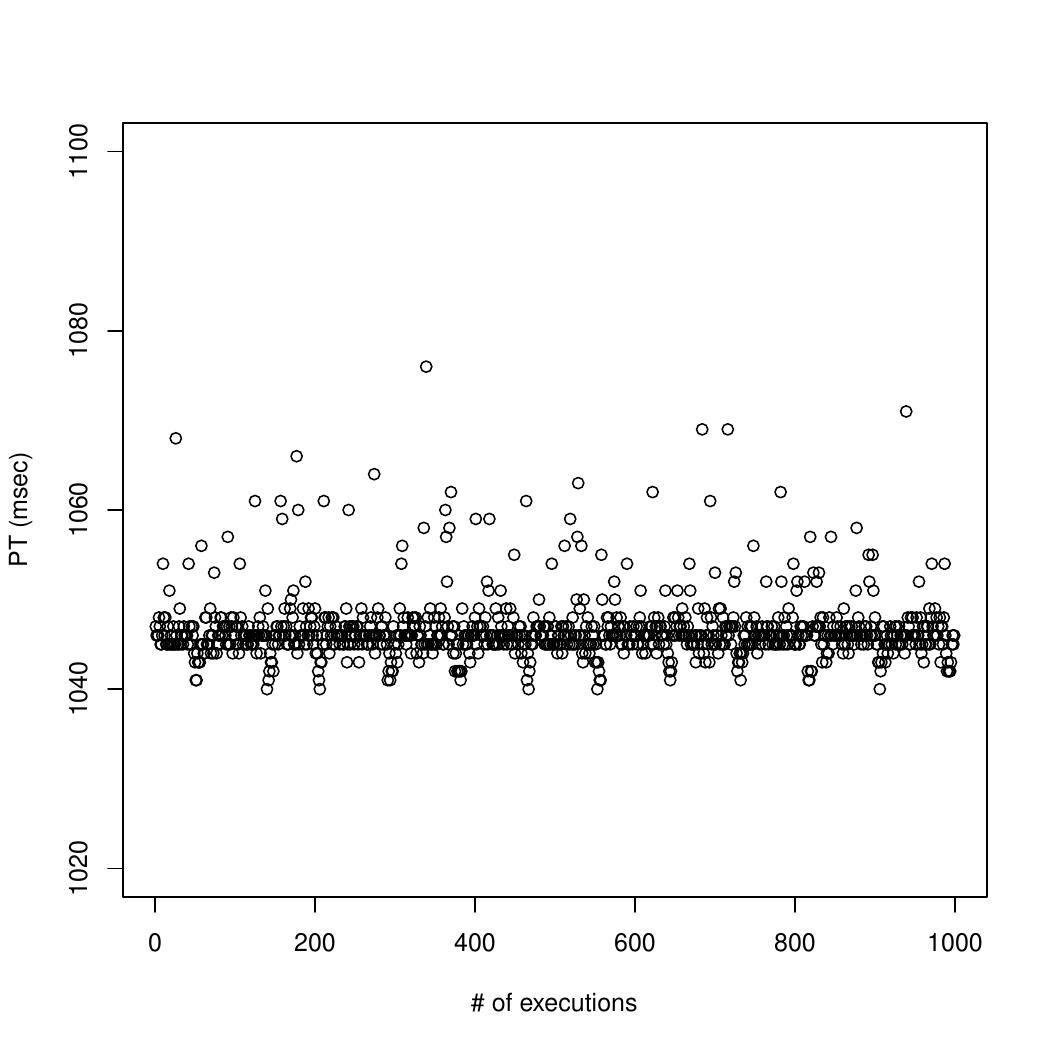}
		\label{fig:ntp_off_1_sec_pt_all}
	}
	\subfigure[Per-execution PT on \textsf{INC2}]{
		\includegraphics[scale=0.238]{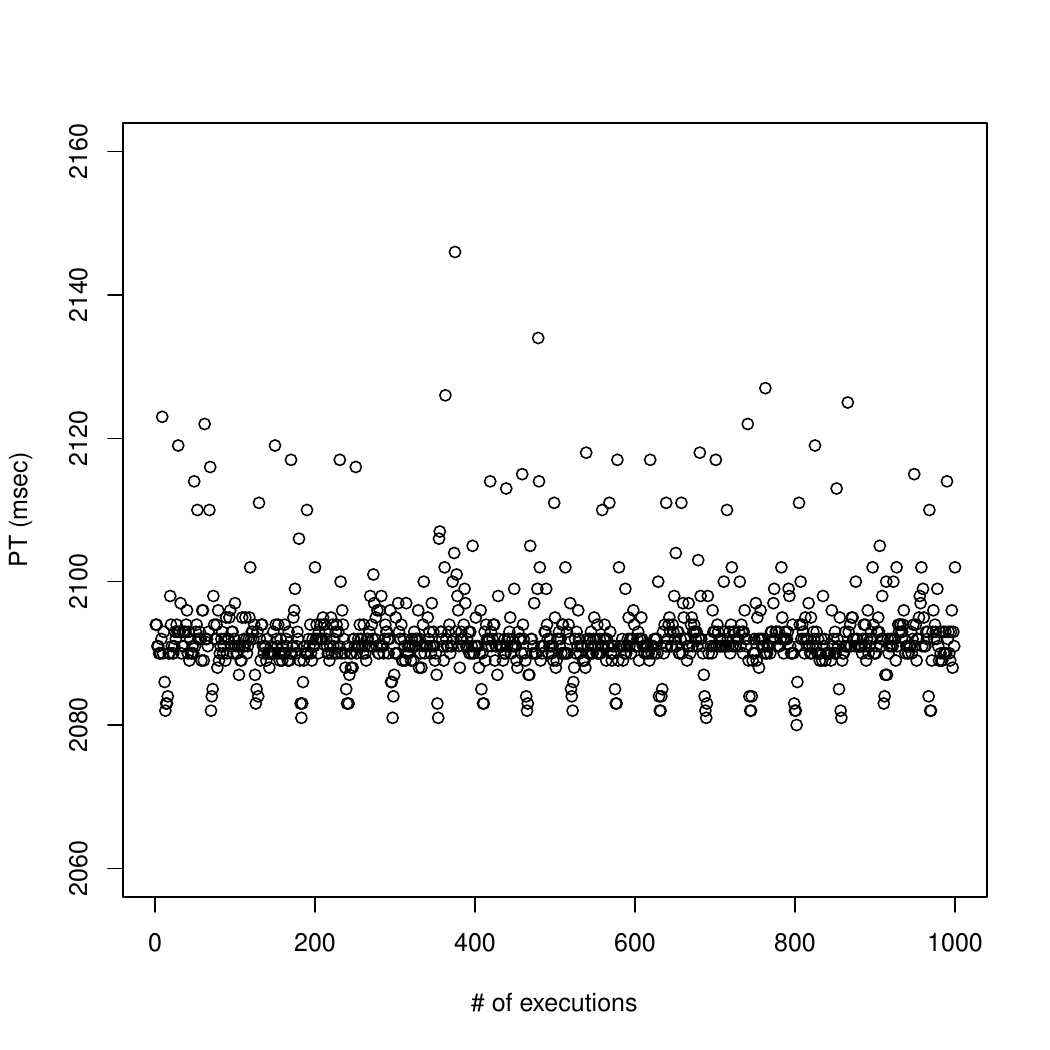}
		\label{fig:ntp_off_2_sec_pt_all}
	}
	\subfigure[Per-execution PT on \textsf{INC4}]{
		\includegraphics[scale=0.238]{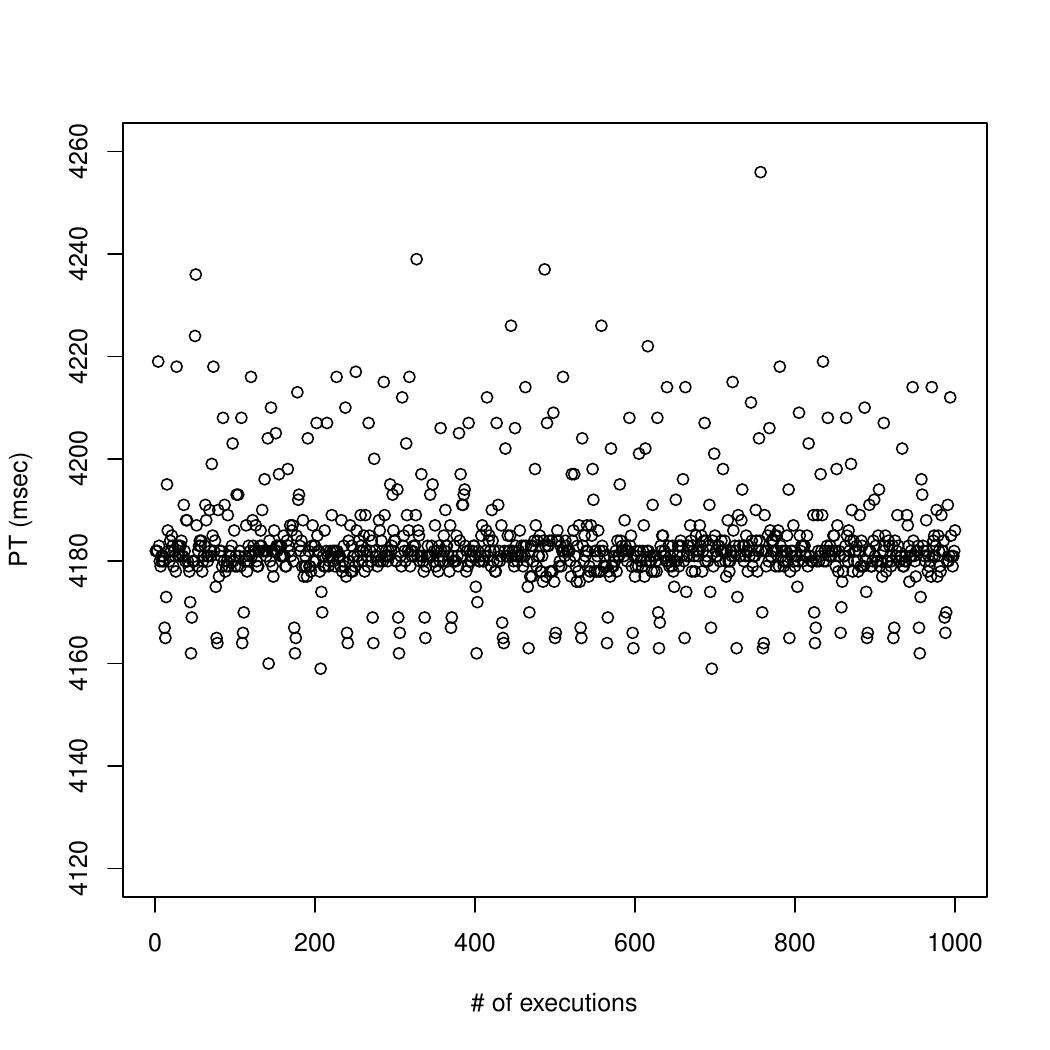}
		\label{fig:ntp_off_4_sec_pt_all}
	}
	\caption{Per-execution PT on \textsf{INC1}, \textsf{INC2}, and \textsf{INC4} when \texttt{ntpd} was turned \emph{off}~\label{fig:ntpd_off_pt}}
\end{figure}

To examine this hypothesis, we ran additional experiments in which \texttt{ntpd} was disabled. Version~1 of the measurement protocol~\cite{suh2017emp} was used in these experiments. The experimental results are shown in Figure~\ref{fig:ntpd_off_pt}. 
Surprisingly, the dips did not go away. Conversely, the trend was that the dips became thinner and appeared more frequently as the \textsf{INC} number went up. For instance, the dips shown in Figure~\ref{fig:ntp_off_1_sec_pt_all} were weaker and more frequent than those in Figure~\ref{fig:1_sec_pt_all}. The same trend was seen in Figures~\ref{fig:ntp_off_2_sec_pt_all} and~\ref{fig:ntp_off_4_sec_pt_all}, although less strong and somewhat more random. In addition, the overall distribution of PT seemed more dispersed, weakening the compactness of the bands. Hence, turning off \texttt{ntpd} did not help us determine the dips' cause. Our hypothesis was not supported.

To further investigate this behavior, we considered whether disabling the \emph{turbo mode}, which was enabled in the experiments just discussed, would make the dips disappear. This second hypothesis thus considers the impact of the frequency scaling features available to some processors, e.g., Intel Core {\it i}7 CPU 870 @ 2.93GHz, used in our experiments. 
(Turbo mode dynamically increases the processor's frequency as needed by using thermal and power headroom.)
Thus, the objective of turbo mode is to find the so-called sweet spot between temperature and performance at a given clock speed. The processor can switch on by default the turbo mode through the feature named `\fix{Intel\textregistered} Turbo Boost Technology.' In addition, the turbo mode can be influenced by another feature of the processor, called ``Enhanced Intel \fix{SpeedStep\textregistered} Technology,'' which can reduce power usage/heat, based on the processor's load.

\begin{figure}
	\centering
	\subfigure[Per-execution PT on \textsf{INC1}]{
		\includegraphics[scale=0.238]{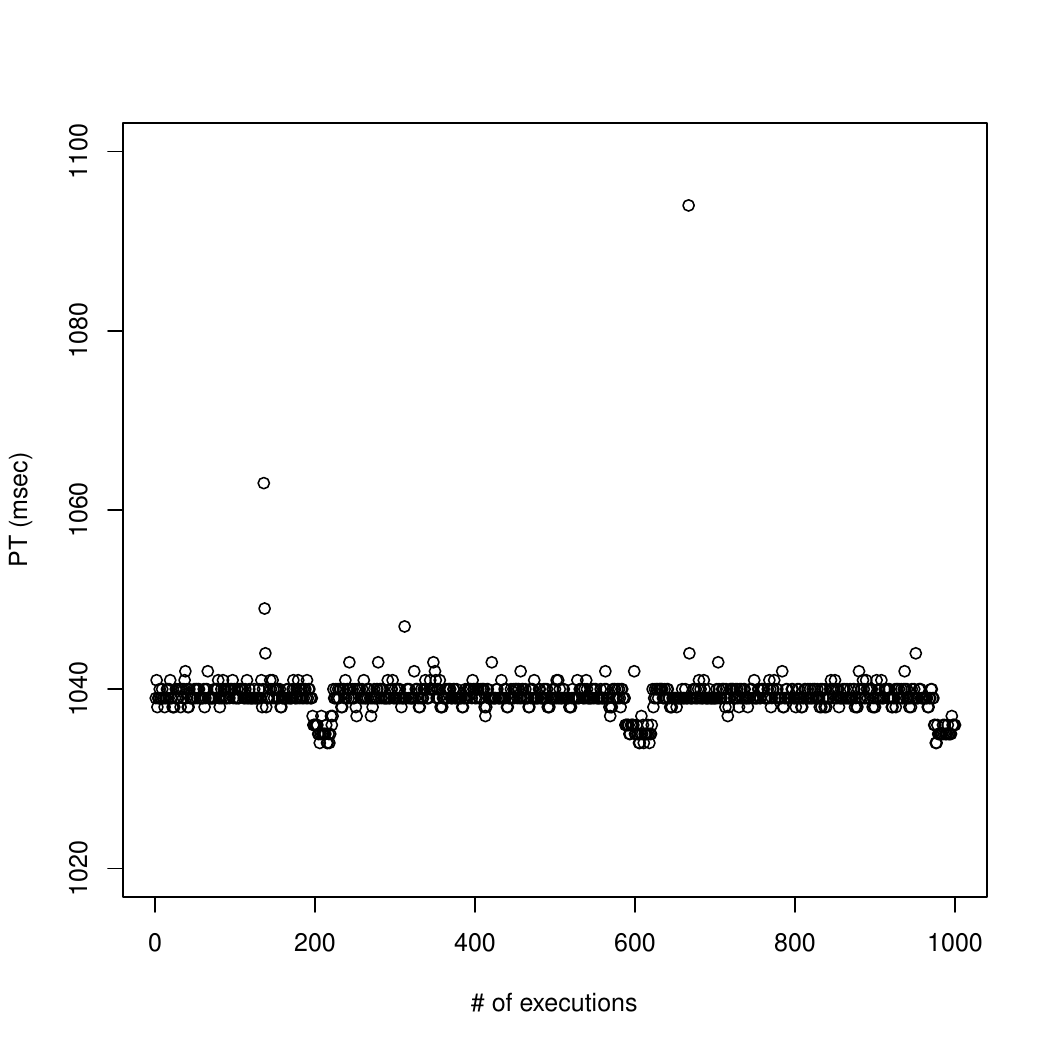}
		\label{fig:tm_1_sec_pt_all}
	}
	\subfigure[Per-execution PT on \textsf{INC2}]{
		\includegraphics[scale=0.238]{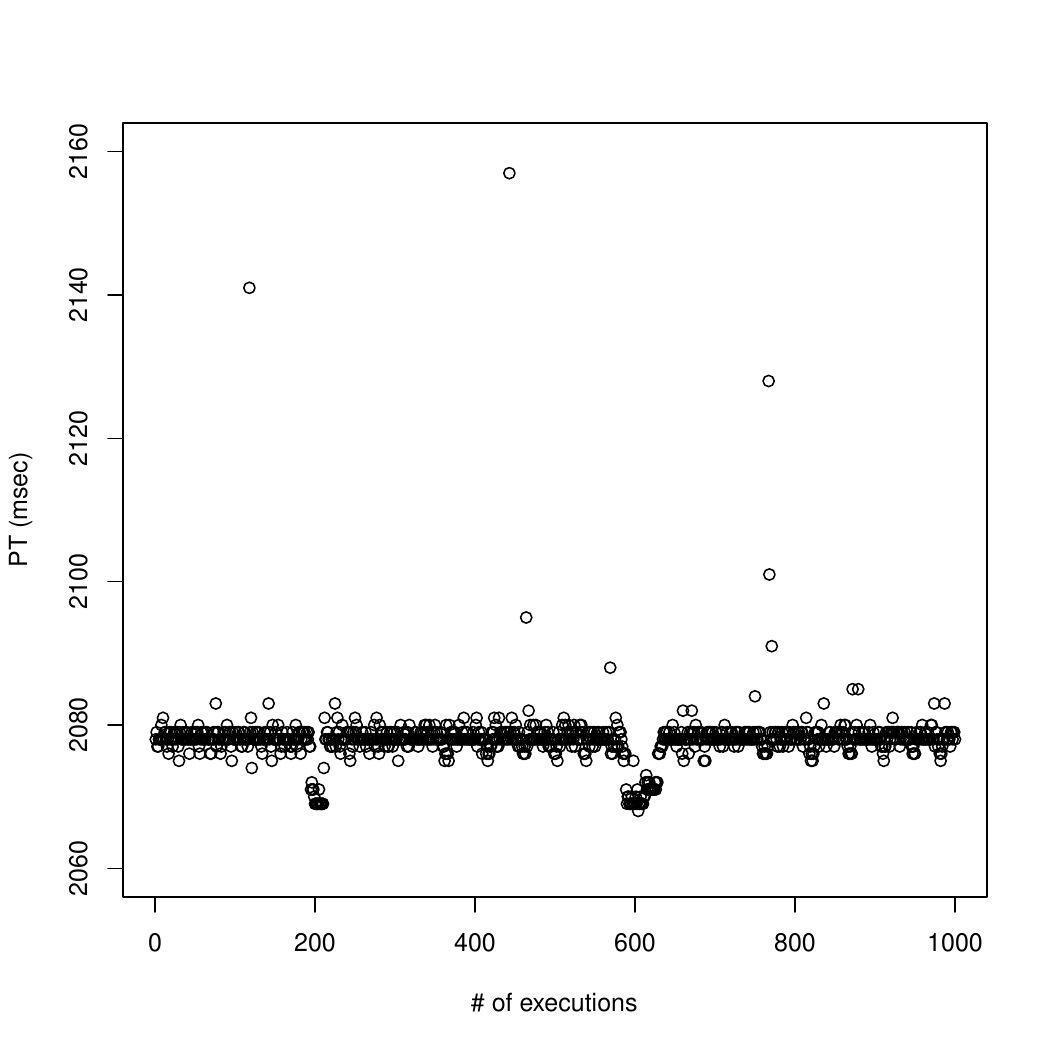}
		\label{fig:tm_2_sec_pt_all}
	}
	\subfigure[Per-execution PT on \textsf{INC4}]{
		\includegraphics[scale=0.238]{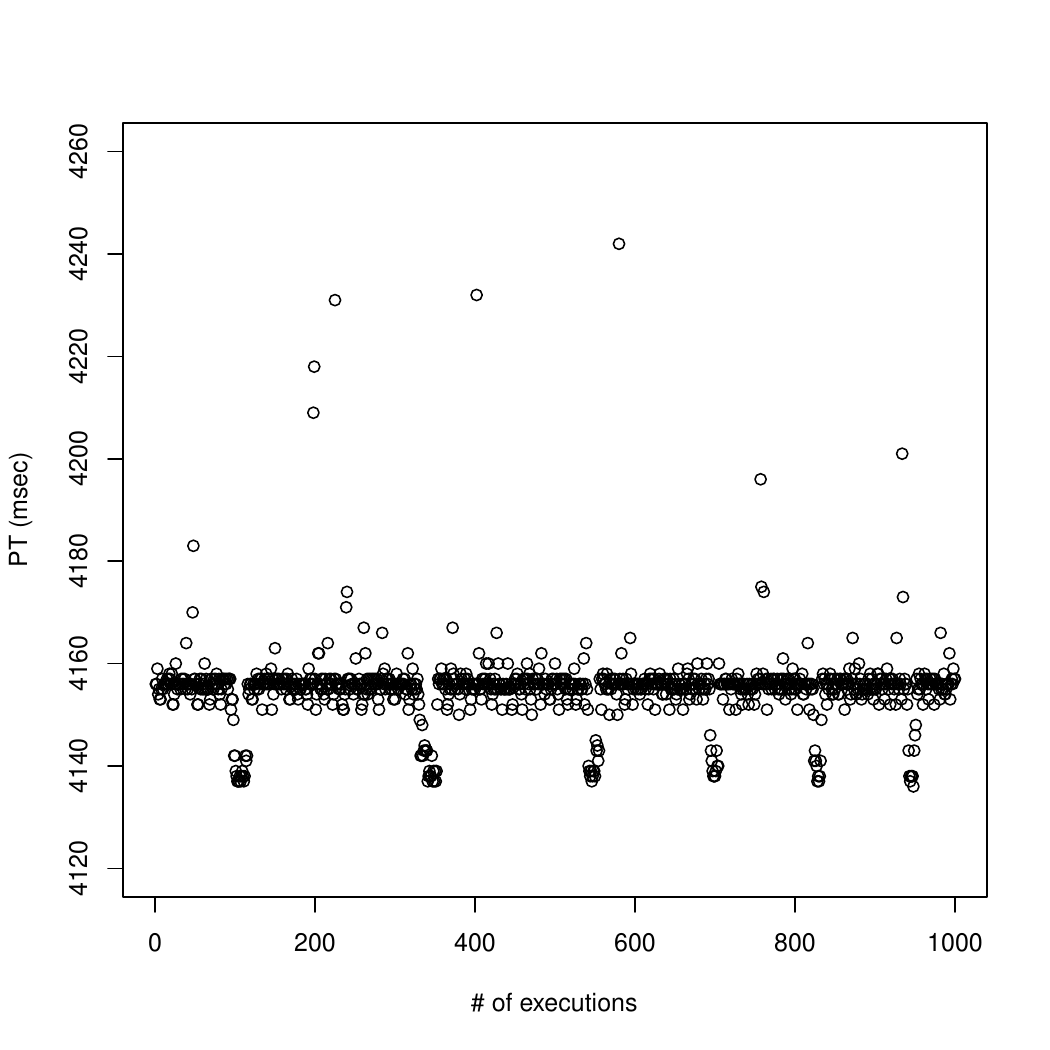}
		\label{fig:tm_4_sec_pt_all}
	}
	\caption{Per-execution PT on \textsf{INC1}, \textsf{INC2}, \textsf{INC4}, and \textsf{INC8} when turbo mode was turned \emph{off}~\label{fig:turbo_off_pt}}
\end{figure}

To test this second hypothesis, we disabled these two features (turbo mode and speedstep) on our processor, to deactivate frequency scaling. Then we ran our measurement protocol~\cite{suh2017emp}. Figure~\ref{fig:turbo_off_pt} shows the distributions of PT on \textsf{INC1}, \textsf{INC2}, and \textsf{INC4} in the data. Compared with Figure~\ref{fig:pt_all}, overall, the dips became much more discrete and weaker. In addition, the standard deviations of PT (in msec) on the \textsf{INC} tasks were reduced to 1.65/2.78/5.75 from 2.39/4.33/7.52, respectively. 
This implies that turning off the turbo mode helped us reduce the variation of PT\null. Consequently, most executions yielded flat PT measurements. Nevertheless, dips still emerged. Thus, we do not fully understand why the dips happen periodically. Further examination of the cause of the dips is needed.

In subsequent sections, we largely show the experimental results obtained after the turbo mode was turned \emph{off}, to minimize any disturbance to our investigation.

\subsubsection{Similar elapsed time and program time\label{sec:et_pt_sync}} 
\begin{figure}
	\centering
	\subfigure[Per-execution \underline{ET} on \textsf{INC2}]{
		\includegraphics[scale=0.18]{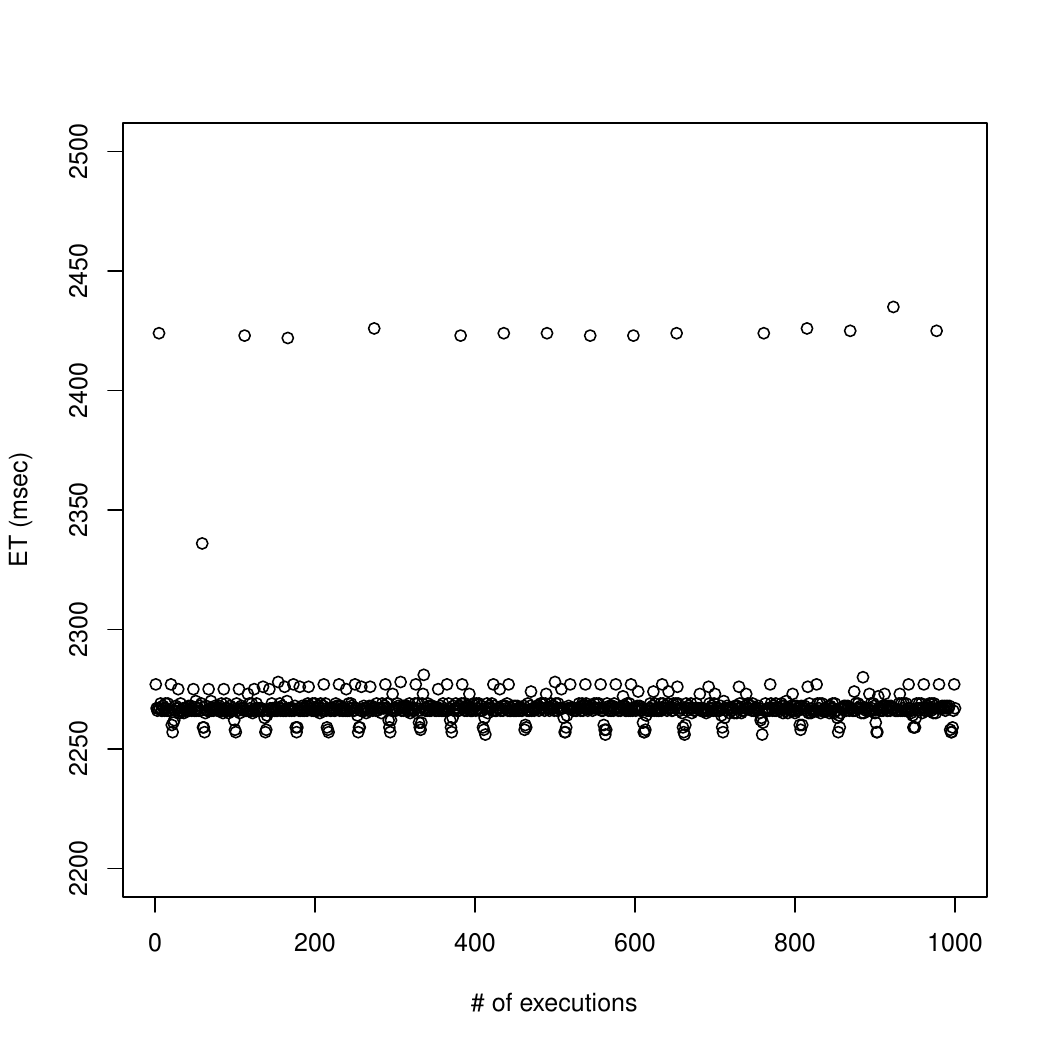}
		\label{fig:2_sec_ect}
	}
	\subfigure[Per-execution \underline{PT} on \textsf{INC2}]{
		\includegraphics[scale=0.18]{figures/sodb8-ntp-on-turbo-off/2_sec_pt_all.pdf}
		\label{fig:2_sec_pt_all2}
	}
	\subfigure[Per-execution \underline{ET} on \textsf{INC4}]{
		\includegraphics[scale=0.18]{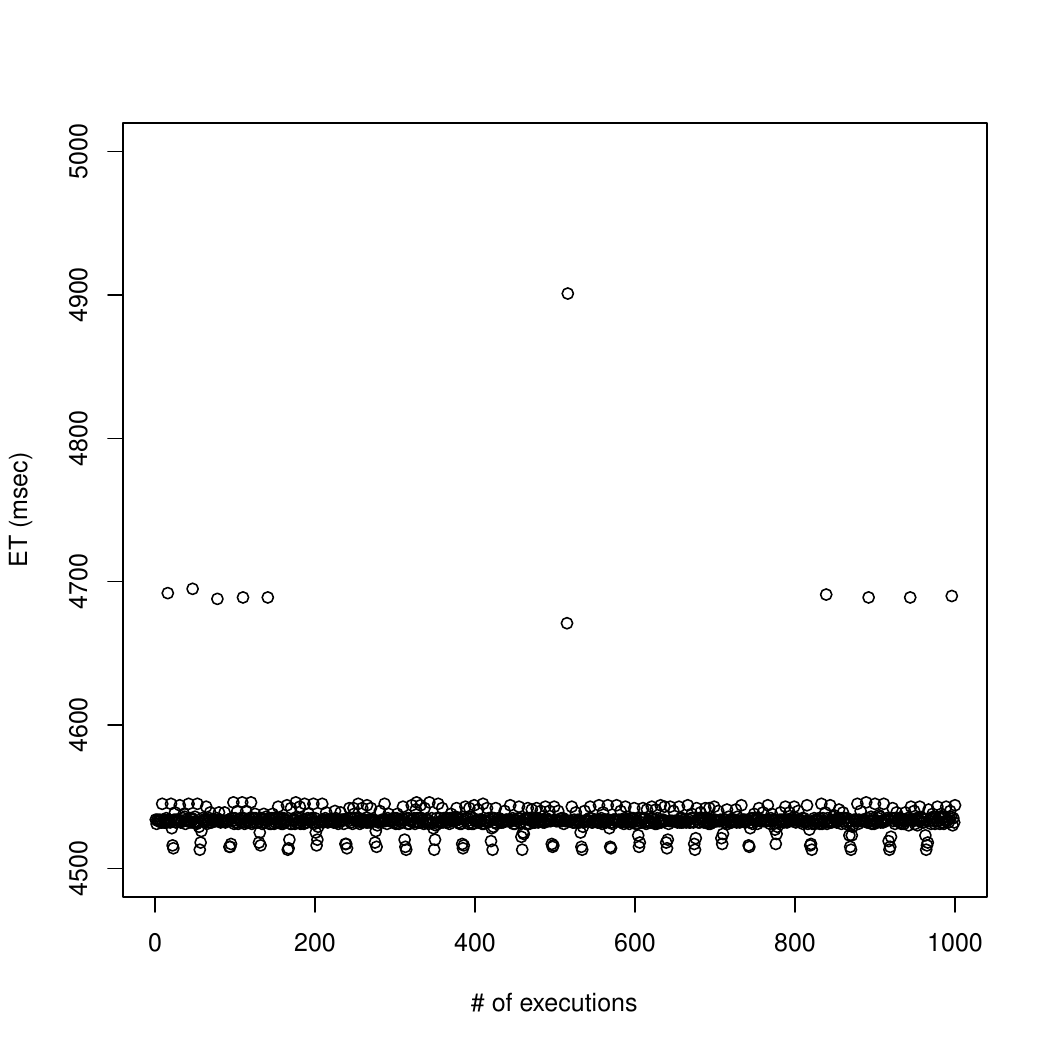}
		\label{fig:4_sec_ect}
	}
	\subfigure[Per-execution \underline{PT} on \textsf{INC4}]{
		\includegraphics[scale=0.18]{figures/sodb8-ntp-on-turbo-off/4_sec_pt_all.pdf}
		\label{fig:4_sec_pt_all2}
	}
	\caption{Per-execution ET and PT on \textsf{INC2} and \textsf{INC4}, again with turbo mode \emph{off}~\label{fig:sync_time}}
\end{figure}

The next noteworthy phenomenon we observed is that generally, the elapsed times and the program times tend to be similar, in both their values and fluctuations. The phenomenon was observed in data obtained from Version~3 of the measurement protocol~\cite{suh2017emp}. Figure~\ref{fig:sync_time} illustrates this phenomenon, specifically the ET and PT measurements on \textsf{INC2} and \textsf{INC4}. The plots of the measured ET and PT values for \textsf{INC2} are generally similar; see Figures~\ref{fig:2_sec_ect} and \ref{fig:2_sec_pt_all2}, respectively. This trend also appears in the case of \textsf{INC4}; see Figures~\ref{fig:4_sec_ect} and \ref{fig:4_sec_pt_all2}.

\begin{figure}
	\centering
	\subfigure[Low \# d{\ae}mon processes]{
		\includegraphics[scale=0.18]{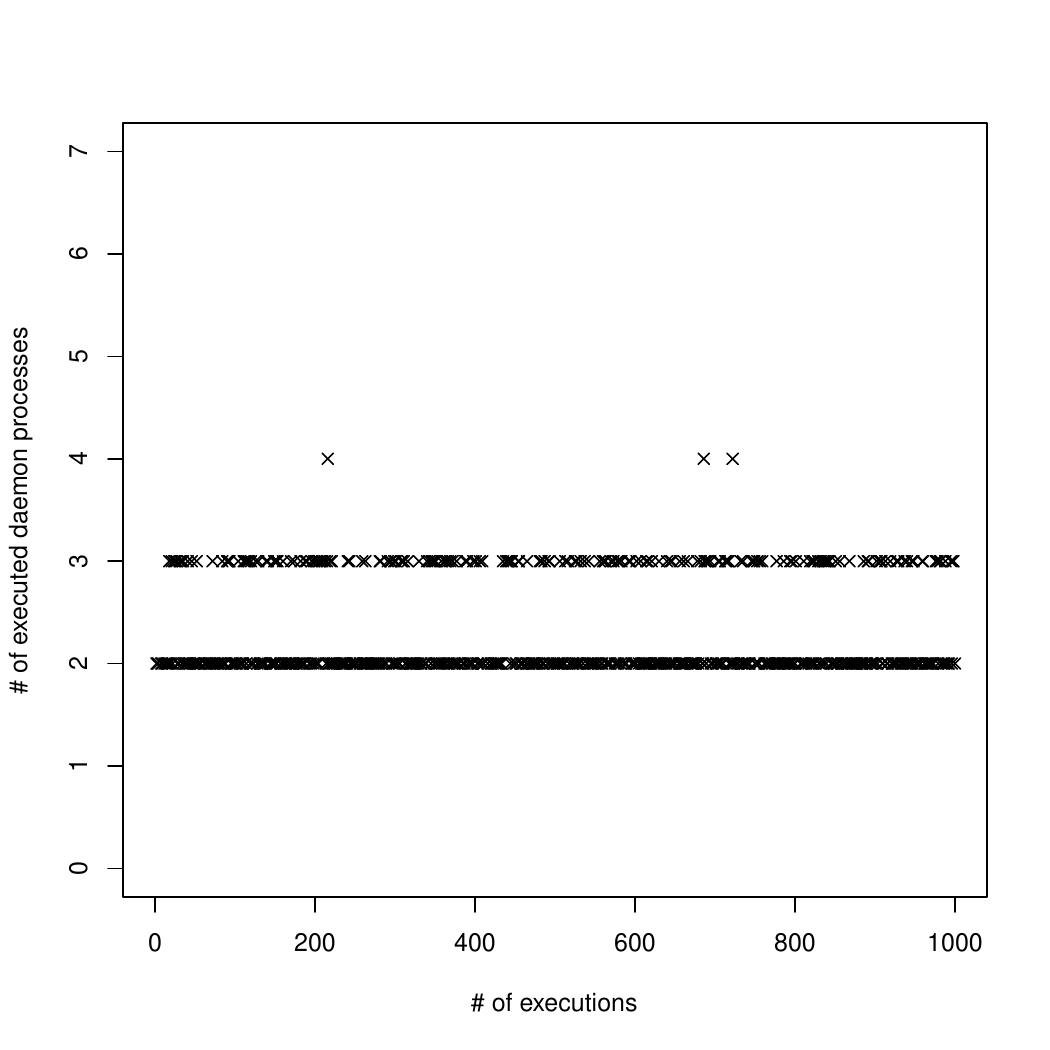}
		\label{fig:2_sec_low_daemon}
	}
	\subfigure[High \# d{\ae}mon processes]{
		\includegraphics[scale=0.18]{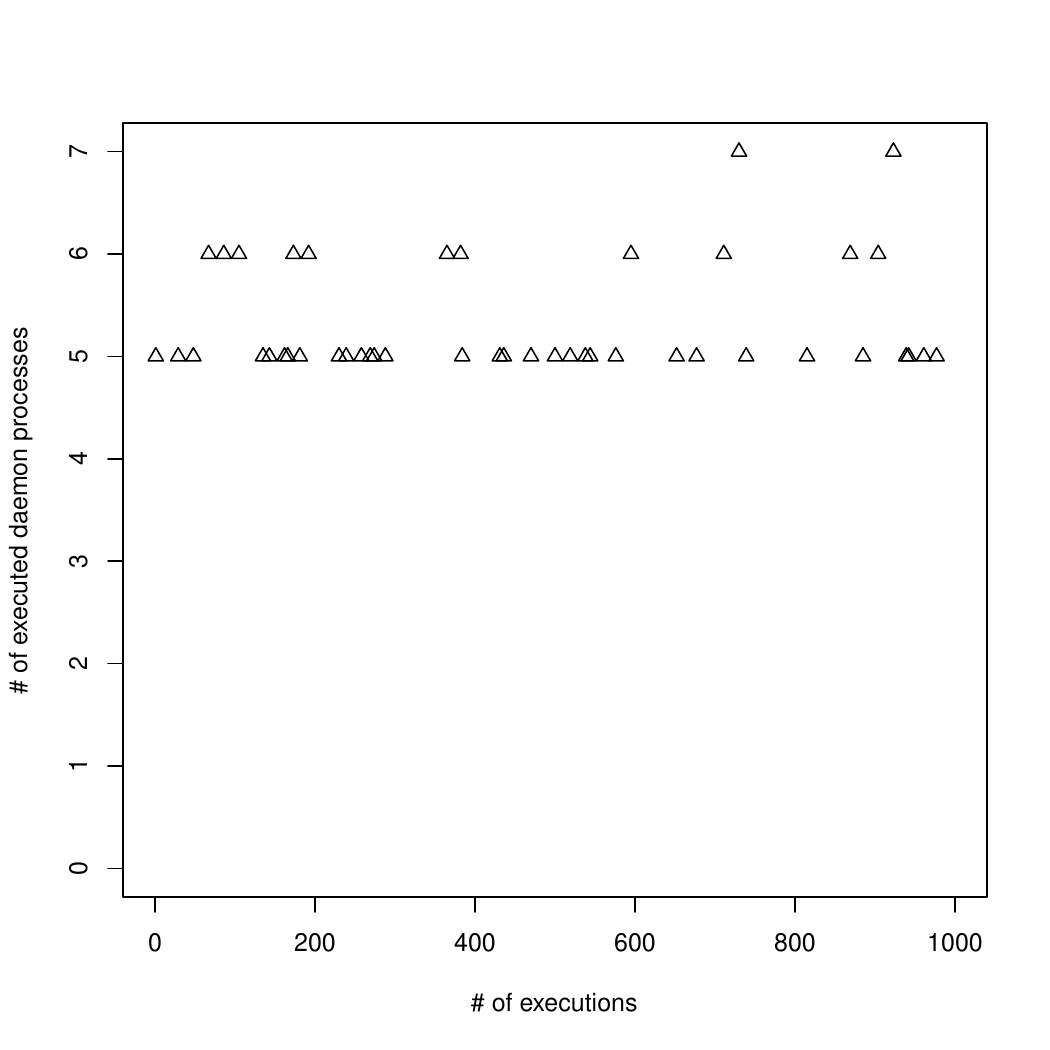}
		\label{fig:2_sec_high_daemon}
	}
	\subfigure[Low \# d{\ae}mon processes]{
		\includegraphics[scale=0.18]{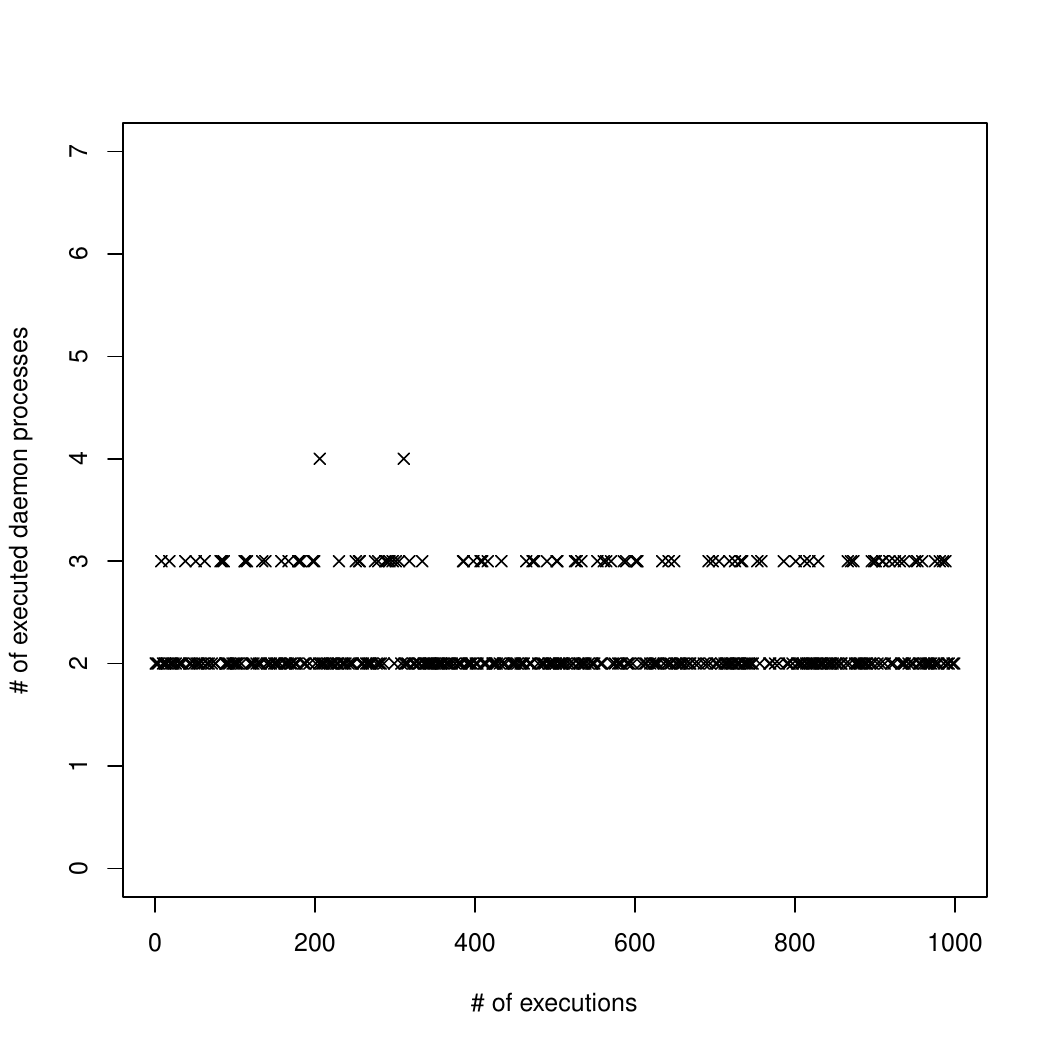}
		\label{fig:4_sec_low_daemon}
	}
	\subfigure[High \# d{\ae}mon processes]{
		\includegraphics[scale=0.18]{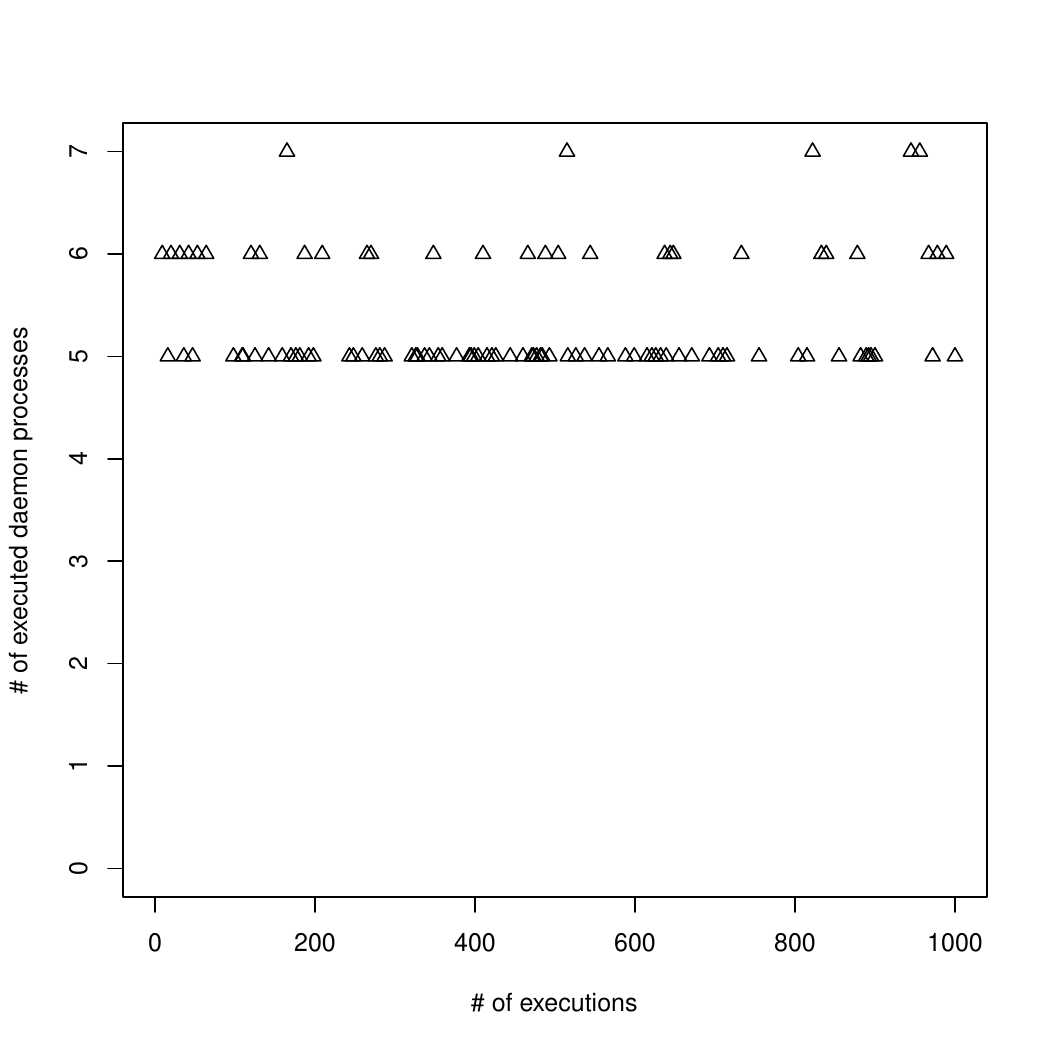}
		\label{fig:4_sec_high_daemon}
	}
    \caption{Number of d{\ae}mon processes per execution\label{fig:daemon}}
\end{figure}

On one hand, there are some places where this observed similarity did not occur, as we will show shortly. Our speculation is that some d{\ae}mon processes had indeed executed during the \textsf{INC} process at those executions. Thus, our hypothesis is that when the number of d{\ae}mon processes is very low, ET and PT will be similar. To validate this hypothesis, we examined the number of d{\ae}mon processes that appeared when running \textsf{INC2} and \textsf{INC4} (see Figure~\ref{fig:daemon}.) As demonstrated in Figures~\ref{fig:2_sec_low_daemon} and \ref{fig:4_sec_low_daemon}, we found that when fewer than three d{\ae}mon processes were present, 
the normalized locations of the ET and PT points were exactly the same. On the other hand, in the case of more than three d{\ae}mon processes, the two were not similar, as implied in Figures~\ref{fig:2_sec_high_daemon} and \ref{fig:4_sec_high_daemon}, respectively. In other words, the measured ET values were higher than the measured PT values, which implies that the ET included the execution time of the d{\ae}mon processes that co-occurred during the \textsf{INC} execution. We thus judge that this hypothesis is supported.

\subsubsection{Peculiarities in program time\label{sec:pec_pt}} 

\begin{figure}
\centering
	\subfigure[Per-execution PT on \textsf{INC16}]{
		\includegraphics[scale=0.238]{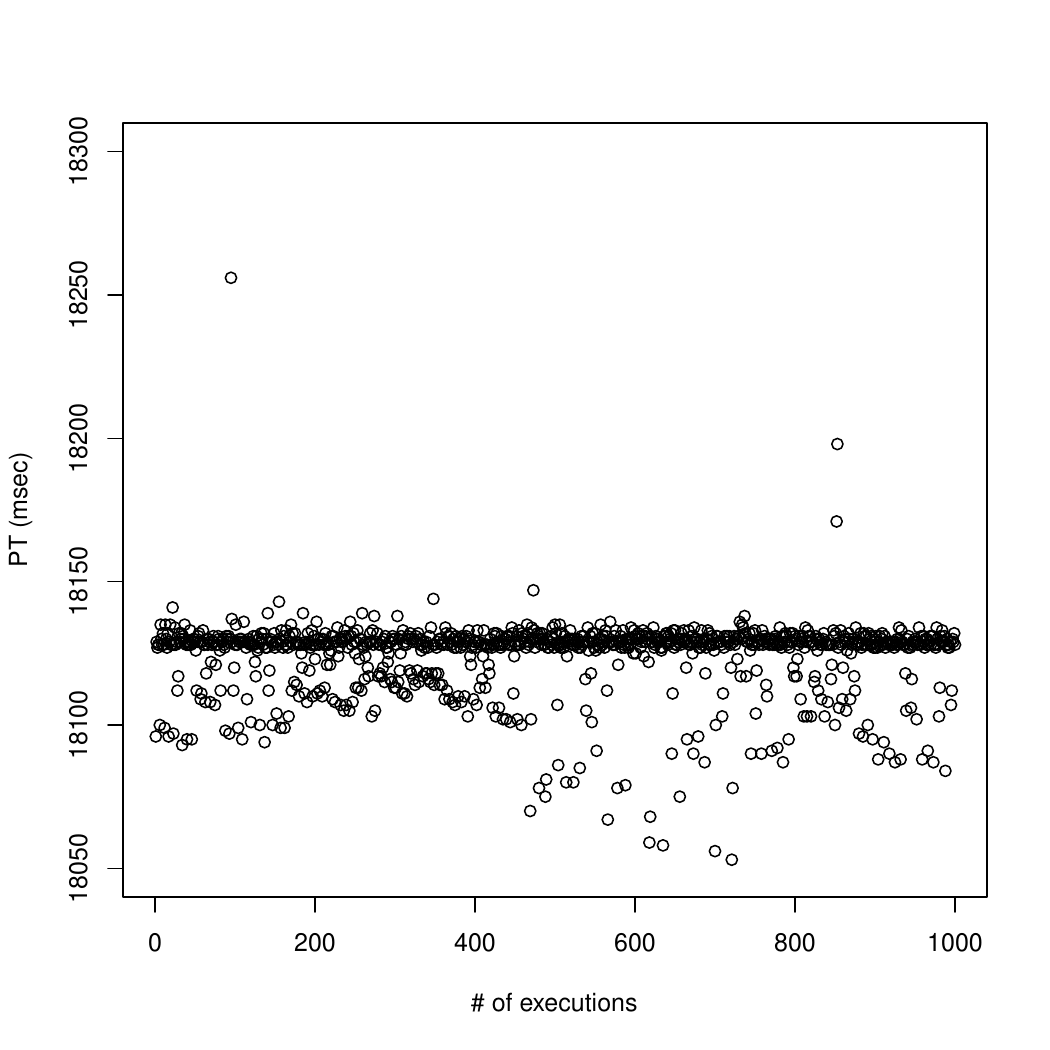}
		\label{fig:16_sec_pt_all}
	}
	\subfigure[Per-execution PT on \textsf{INC32}]{
		\includegraphics[scale=0.238]{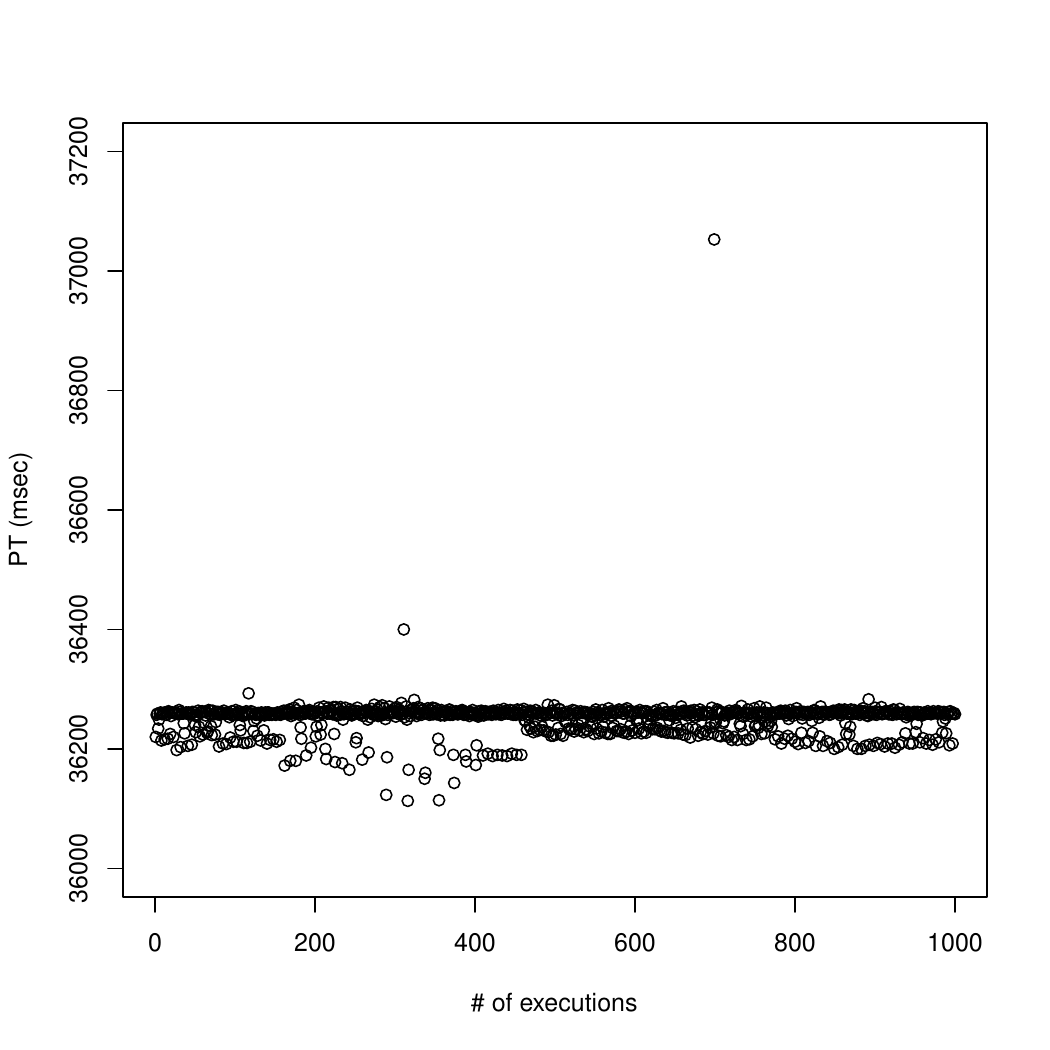}
		\label{fig:32_sec_pt_all}
	}
	\subfigure[Per-execution PT on \textsf{INC64}]{
		\includegraphics[scale=0.238]{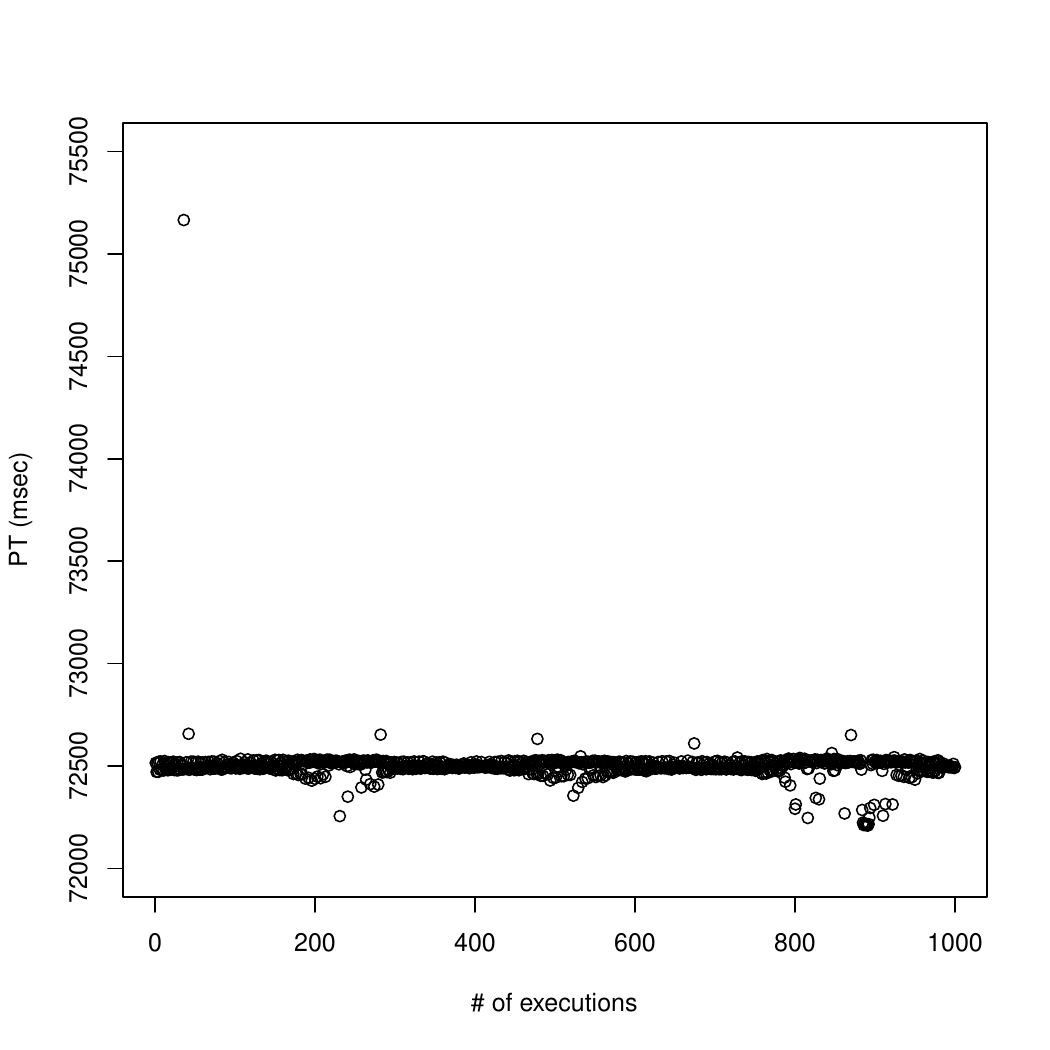}
		\label{fig:64_sec_pt_all}
	}
	\caption{Per-execution PT on \textsf{INC16}, \textsf{INC32}, and \textsf{INC64}~\label{fig:peak_pt}}
\end{figure}

Note that there are \textsf{INC} numbers where the isolated execution time measurements appear below the vast majority of the measurements, as exhibited in Figure~\ref{fig:peak_pt}. (There are also a very few measurements that appear above the majority.)
In Figures~\ref{fig:16_sec_pt_all} and ~\ref{fig:32_sec_pt_all}, we observe a wide range of measured PTs below the dominant runtimes, without any periodicity. We do not have a good understanding of the source of these micro-behaviors.

This scattering phenomenon indicates that both high and low PT measurements are observed, and there is a noticeable tendency for low PT measurements to be temporally clustered (see \fix{Figures~\ref{fig:turbo_off_pt} and \ref{fig:sync_time},} but not for all three \textsf{INC} numbers in Figure~\ref{fig:peak_pt}). Our presumption was that, since there are generally few factors affecting PT, the PTs will be concentrated within a very narrow zone rather than dispersed. 

To illustrate this scattering phenomenon, consider Figure~\ref{fig:peak_pt}. The plots exhibit the PT measurements on \textsf{INC16}, \textsf{INC32}, and \textsf{INC64}. (The data used in these plots were obtained by Version~3 of the measurement protocol~\cite{suh2017emp}.) First, we observed several outliers in PT\null. (We will explain later that we will remove such outliers in our analysis; Version~5 of our measurement protocol~\cite{suh2017emp} supports such removal.) The measured values at the 90th and the 820th executions in Figure~\ref{fig:16_sec_pt_all} are significantly \emph{higher} than the central band formed around 18,130 msec. Several outliers around at the 700th (\textsf{INC32}) and 10th (\textsf{INC64}) executions were also observed, as seen in Figures~\ref{fig:32_sec_pt_all} and~\ref{fig:64_sec_pt_all}. 

There are three findings that we can draw from this phenomenon. First, every experiment reveals outlying PT values. Second, the data points under the main PT band are sometimes nondeterministic; cf. Figure~\ref{fig:16_sec_pt_all}. This peculiarity also holds true for the \textsf{INC32} and \textsf{INC64} programs. Third, the outliers appear irregularly during a given execution.

We hypothesize that these peculiarities are deeply related to the fact that the outliers correlate with processes that ran randomly during the \textsf{INC} execution. To this end, we further examined the data and found peaks in metrics other than program time, across these experiments. Specifically, the number of context swaps captured by the \texttt{CPU\_COUNT} metric, available in the \texttt{proc} filesystem, positively correlates with those peaks. In other words, we found that PT tends to grow proportionally with the increase in the number of total context switches. As evidence, the correlation coefficient between PT and context switches is 0.67, which is surprisingly high. Moreover, there was a positive correlation between PT and the number of d{\ae}mon processes executed during the run of \textsf{INC}\null. Based on these findings, we conclude that this phenomenon involves other (d{\ae}mon) processes executing in parallel with the \textsf{INC} process under test.

\subsubsection{Repeatable program times across real-world compute-bound programs\label{sec:repeatable_pts}} 
\begin{figure}
\centering
	\subfigure[Per-execution PT on \textsf{SORT288}]{
		\includegraphics[scale=0.238]{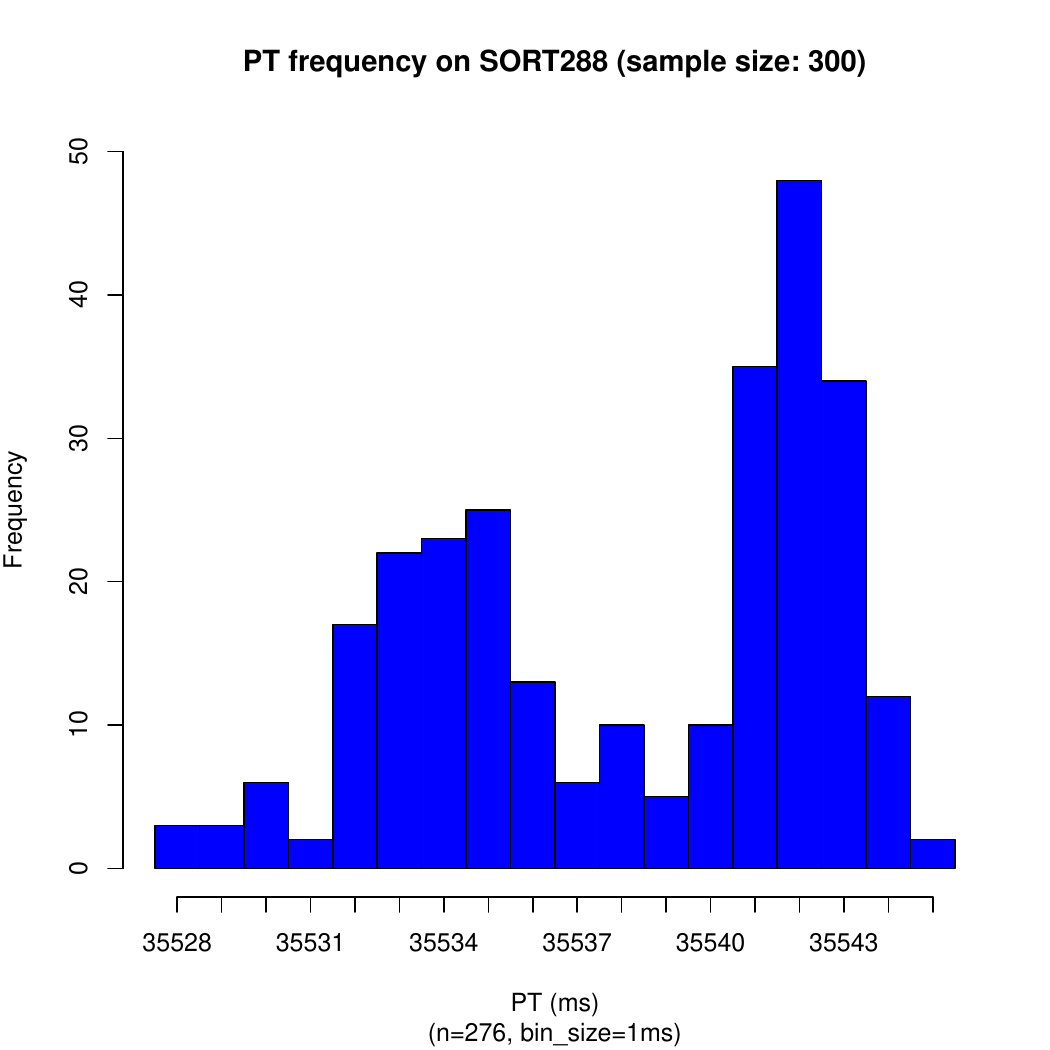}
		\label{fig:sort288_sec_pt_all}
	}
	\subfigure[Per-execution PT on \textsf{MATC8192}]{
		\includegraphics[scale=0.238]{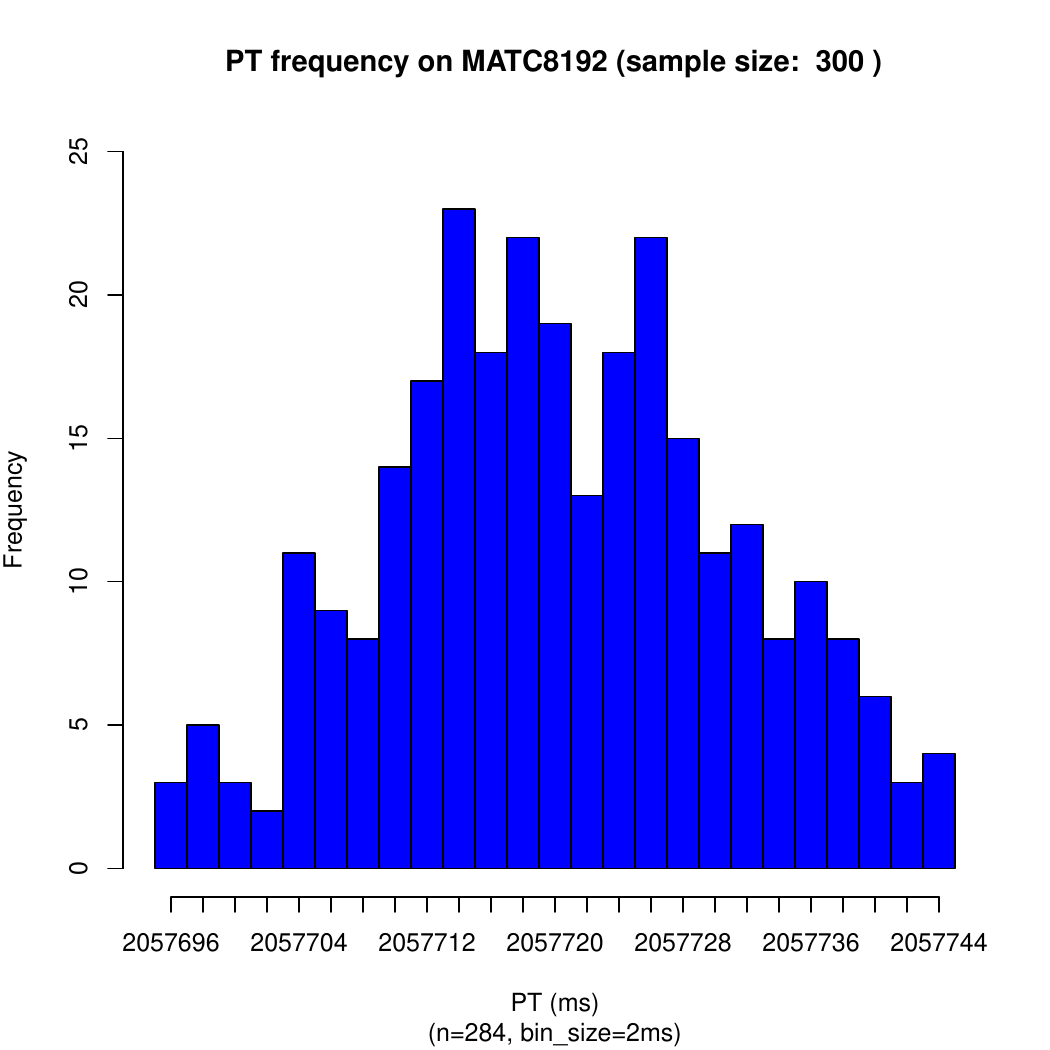}
		\label{fig:matc8192_sec_pt_all}
	}
	\subfigure[Per-execution PT on \textsf{MATR8192}]{
		\includegraphics[scale=0.238]{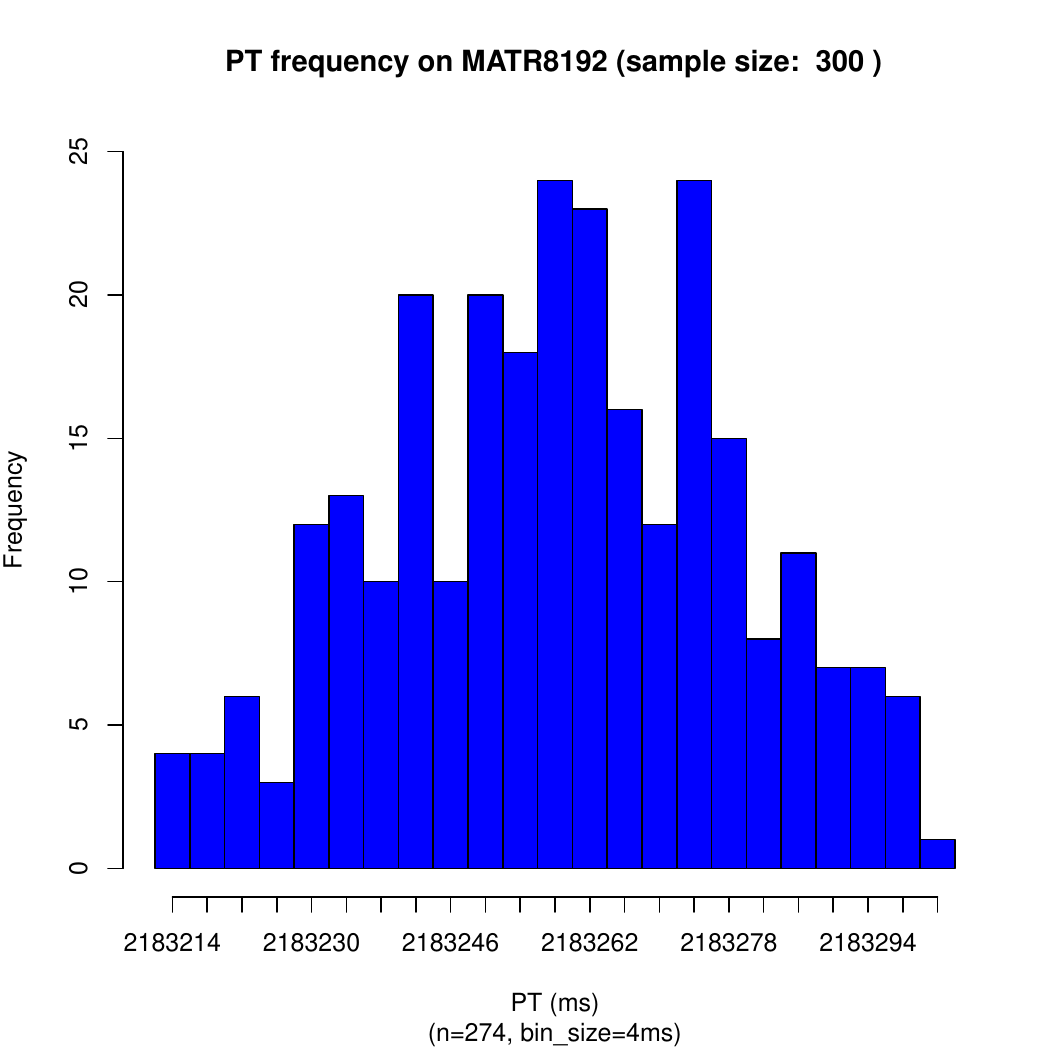}
		\label{fig:matr8192_sec_pt_all}
	}
	\caption{Per-execution PT on \textsf{SORT288}, \textsf{MATC8192}, and \textsf{MATR8192}~\label{fig:real_programs}}
\end{figure}

Figure~\ref{fig:real_programs} shows the runtime histograms of three different kinds of more sophisticated compute-bound, real-world C programs using CP (our collection protocol), where the \underline{task length}, which is the \underline{\textsf{INC} number} for the \textsf{INC} program, is replaced with the \emph{number of \underline{elements}} to be sorted, e.g., \textsf{SORT288} for an insertion sort program, or the \emph{number of \underline{columns}} to be matched, e.g., \textsf{MATC8192} for a matrix multiplication program in column major order, or the \emph{number of \underline{rows}} to be matched, e.g., \textsf{MATR8192} for a matrix multiplication program in row major order. We note that not only can we apply CP to a more general compute-bound program, but we also observe similar behavior (cf. Figure~\ref{fig:sort288_sec_pt_all}), which is,  in its bimodality, strikingly similar to Figure~\ref{fig:inc35_sec_pt_hist} above.

\begin{figure}
	\centering
	\subfigure[PT frequency on \textsf{INC4}]{
		\includegraphics[width=0.37\textwidth]{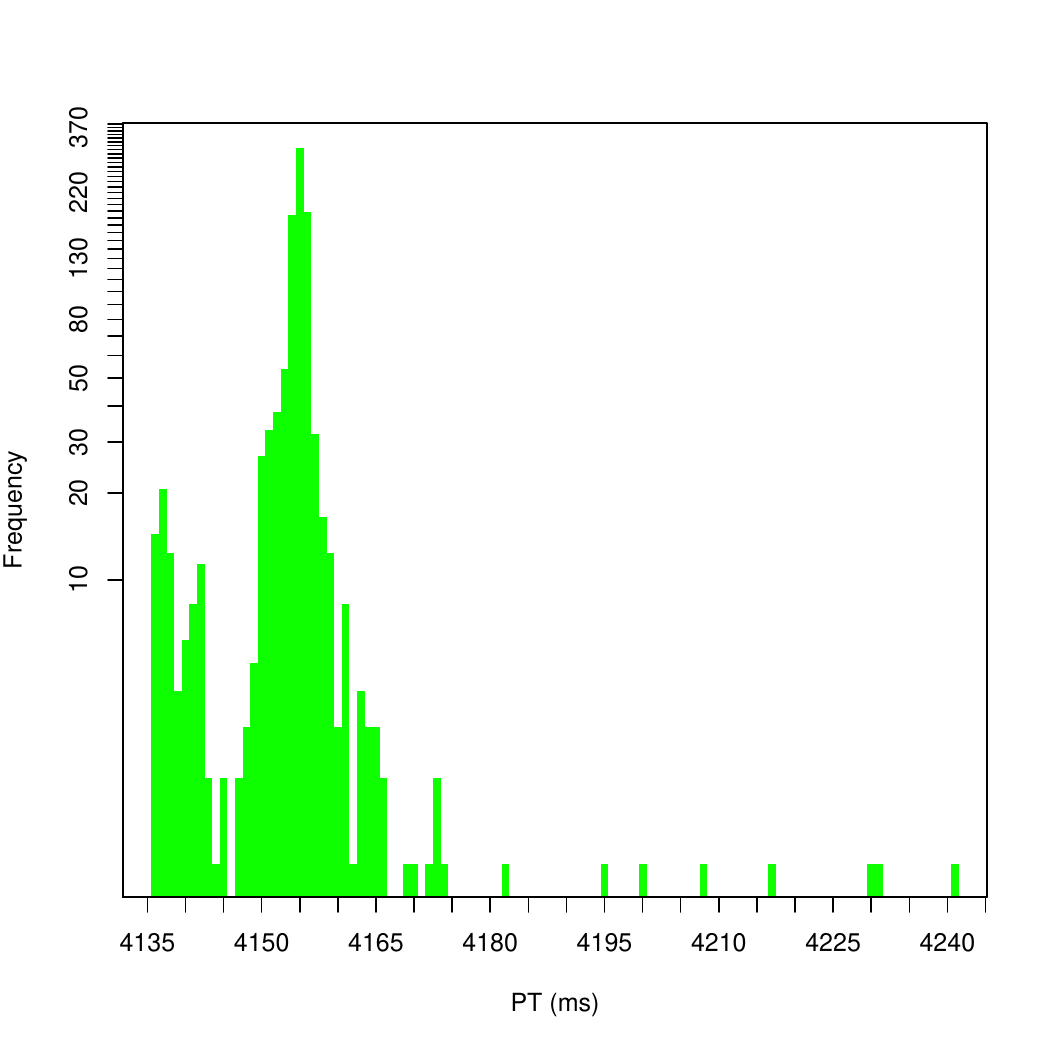}
		\label{fig:4_sec_pt_hist}
	}
	\subfigure[PT frequency on \textsf{INC8}]{
		\includegraphics[width=0.37\textwidth]{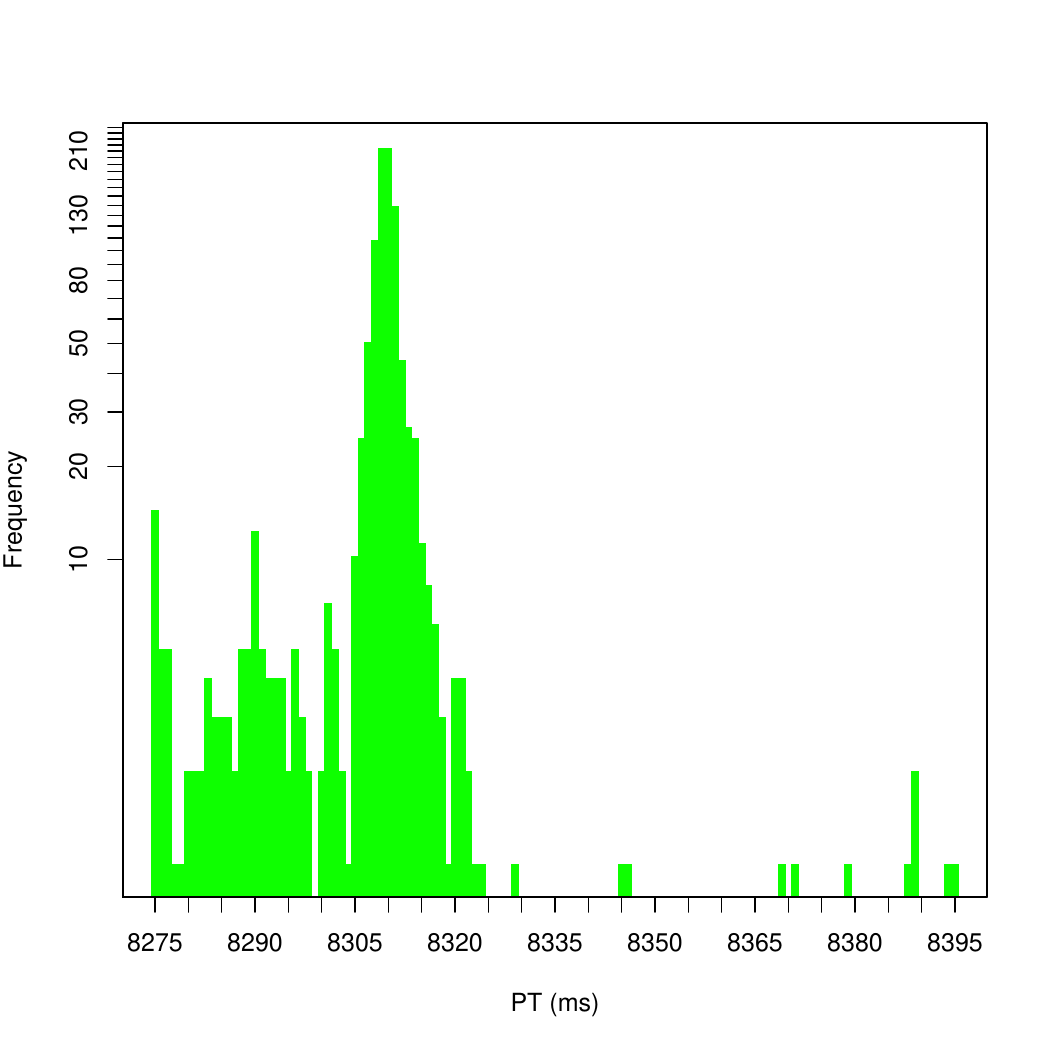}
		\label{fig:8_sec_pt_hist}
	}
	\subfigure[PT frequency on \textsf{INC16}]{
		\includegraphics[width=0.37\textwidth]{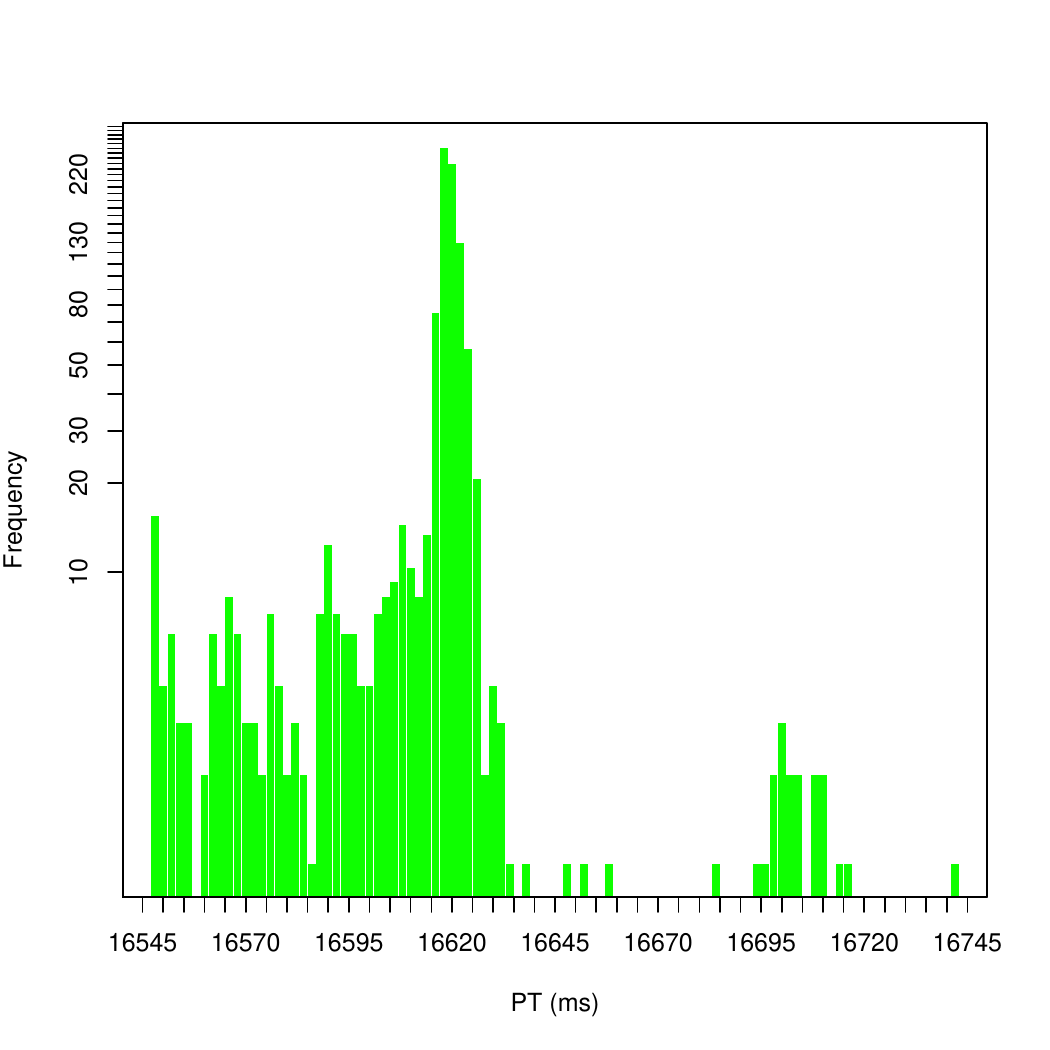}
		\label{fig:16_sec_pt_hist}
	}
	\subfigure[PT frequency on \textsf{INC32}]{
		\includegraphics[width=0.37\textwidth]{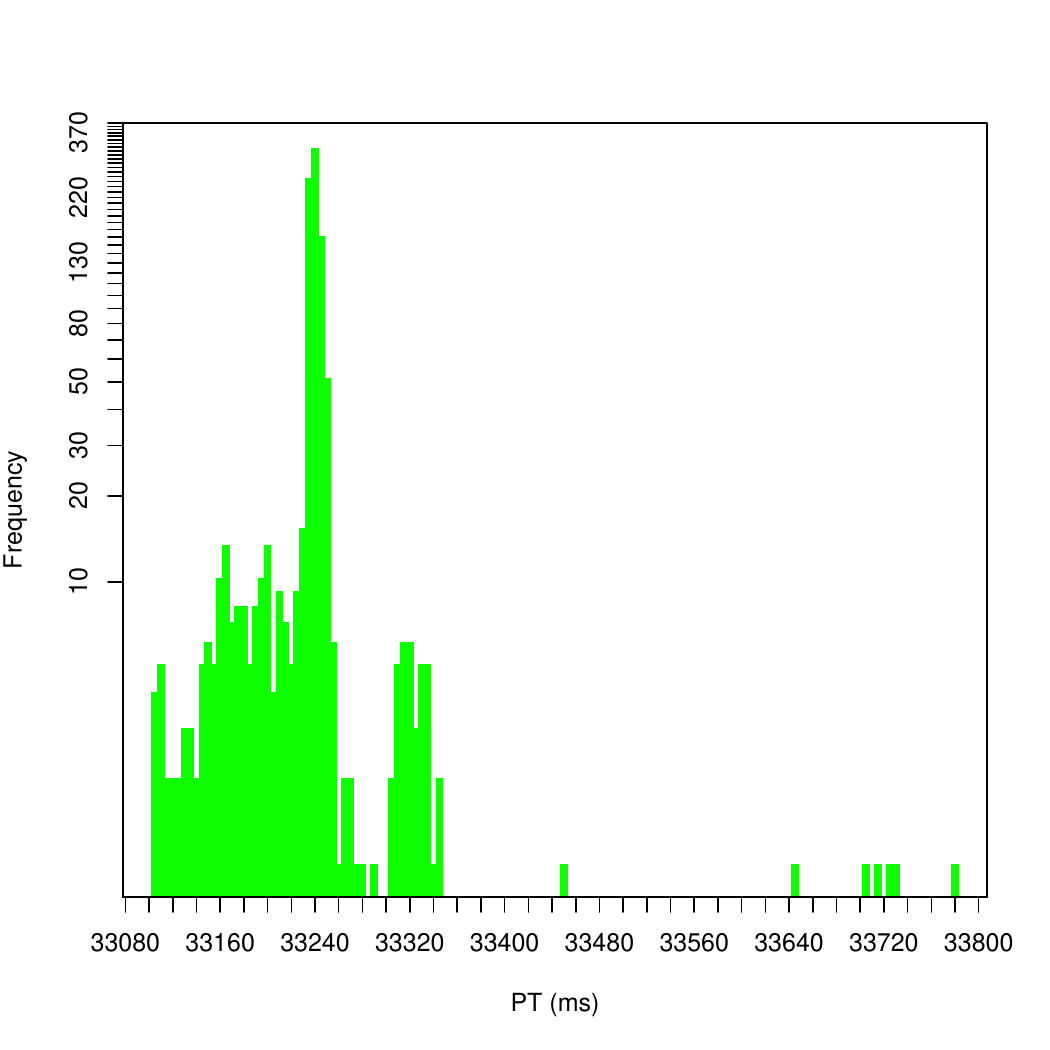}
		\label{fig:32_sec_pt_hist}
	}
	\caption{PT frequency on \textsf{INC4}, \textsf{INC8}, \textsf{INC16} and \textsf{INC32} on a logarithmic scale~\label{fig:pt_hist}}
\end{figure}

Figure~\ref{fig:sort288_sec_pt_all} shows the program times of an insertion sort program (\textsf{SORT}) in which 288,000 integer elements are ordered. Figures~\ref{fig:matc8192_sec_pt_all}--\ref{fig:matr8192_sec_pt_all} show the program times of column-major and row-major matrix multiplication programs (\textsf{MATC} and \textsf{MATR}, respectively), where each matrix is of size 8192$\times$8192.  In Figure~\ref{fig:real_programs}, each program was executed 300 times, and the CP removed extreme outliers from the execution batch. As one sees, the CP yielded histograms and runtime distributions with shapes similar to those observed in a simple for-loop \textsf{INC} program. These results demonstrate that the employed CP is generalizable to real-world compute-bound programs. Nondeterministic runtimes deserve further investigation in such general contexts.

\subsubsection{Multiple peaks of program time\label{sec:sev_pt}}
Returning to the \textsf{INC} PT measurements, another phenomenon we notice is that the phenomenon of multiple peaks, which may be observed in the real-world programs of Section~\ref{sec:repeatable_pts}, is also observed in these measurements. Our presumption is that, since PT consists solely of user and system times of a running process, without I/O time shared with other running processes~\cite{currim2016dbms}, there should be no other peak in PT frequency besides the main peak. However, several peaks are indeed present across different \textsf{INC} programs in our experiments, which we feel is significant. We also see a small number of extreme outliers, which as explained above, can plausibly be attributed to regularly scheduled or to d\ae{mon} processes.

Figure~\ref{fig:pt_hist} shows the histograms of measured PT values from \textsf{INC4} through \textsf{INC32}, which are plotted on a logarithmic scale, so as better to reveal the presence of (weak) additional peaks. 
(These histograms, in Figure~\ref{fig:pt_hist}, were obtained from the data of Version 2 of the protocol~\cite{suh2017emp}, with turbo mode turned \emph{on} and NTP turned \emph{off}, in contrast with the remaining experiments discussed further below, in which turbo mode was \emph{off}, but NTP was \emph{on}.) As seen in Figure~\ref{fig:4_sec_pt_hist}, the highest peak appears at around 4,155 msec, and the second and third highest peaks appear at around 4,138 msec and 4,142 msec. As noted, several outlying bars are also present. In addition, three peaks were observed at 8,275~msec, 8,292~msec, and 8,318~msec, with the highest being the last, for \textsf{INC8}, as shown in Figure~\ref{fig:8_sec_pt_hist}. There may be periodic spacing of peaks, each peak resulting from the concentration of the same repeated PT values, in the \textsf{INC4} and \textsf{INC8} processes. There are scattered values above the main peaks of the distribution for the four \textsf{INC} numbers in Figure~\ref{fig:pt_hist}. Low PT values were observed, where the PT periodically went down to its minimum value, as discussed in Section~\ref{sec:pd_pt}. Consequently, we observe several peaks in frequency. This tendency still holds true for \textsf{INC16} and \textsf{INC32}, as seen in Figures~\ref{fig:16_sec_pt_hist}--\ref{fig:32_sec_pt_hist}, respectively.

\subsubsection{Runtime dynamics\label{sec:runtime_dynamics}} 
\begin{figure}
	\centering
	\subfigure[PT frequency on \textsf{INC1}\shorten{}]{
		\includegraphics[scale=0.21]{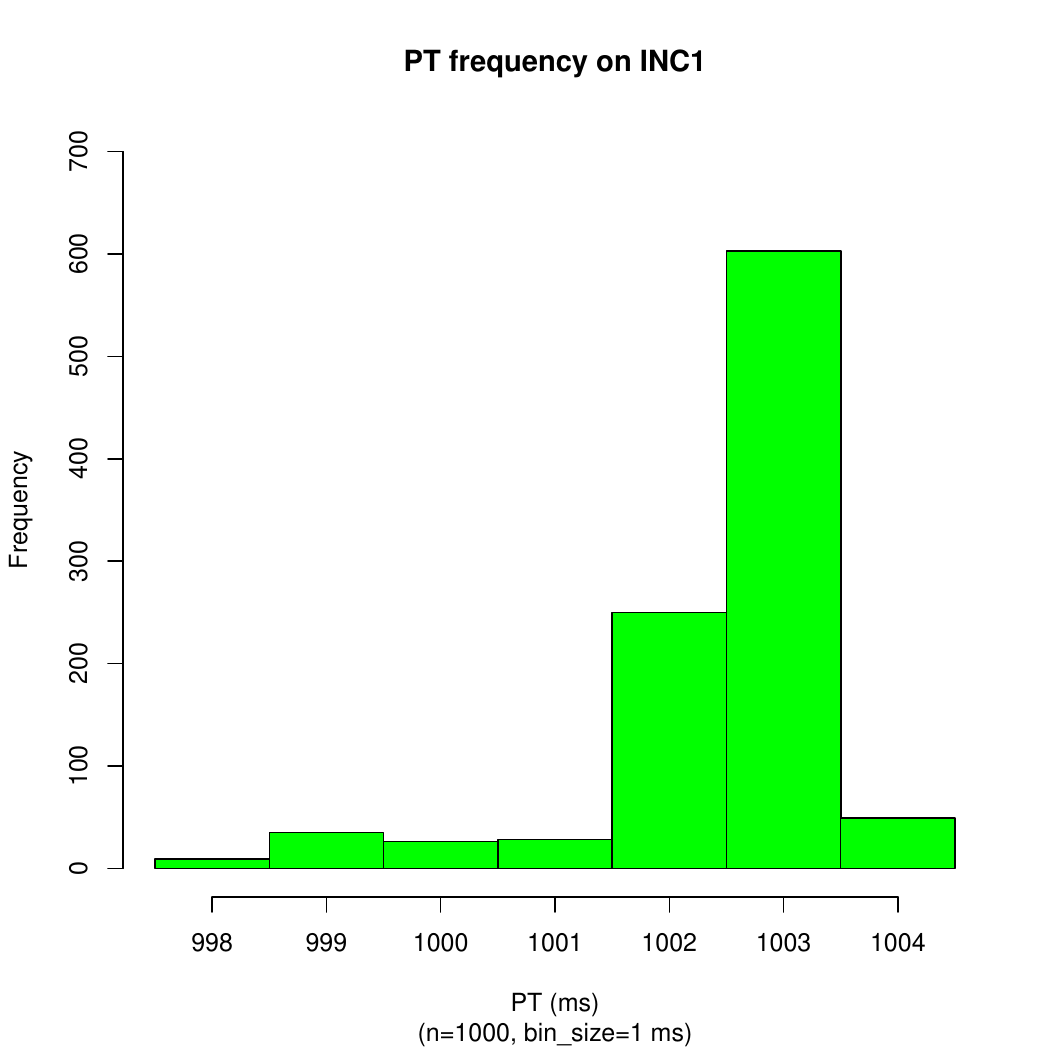}
		\label{fig:inc1_2nd_rep_hist}
	}
	\subfigure[PT frequency on \textsf{INC2}\shorten{}]{
		\includegraphics[scale=0.21]{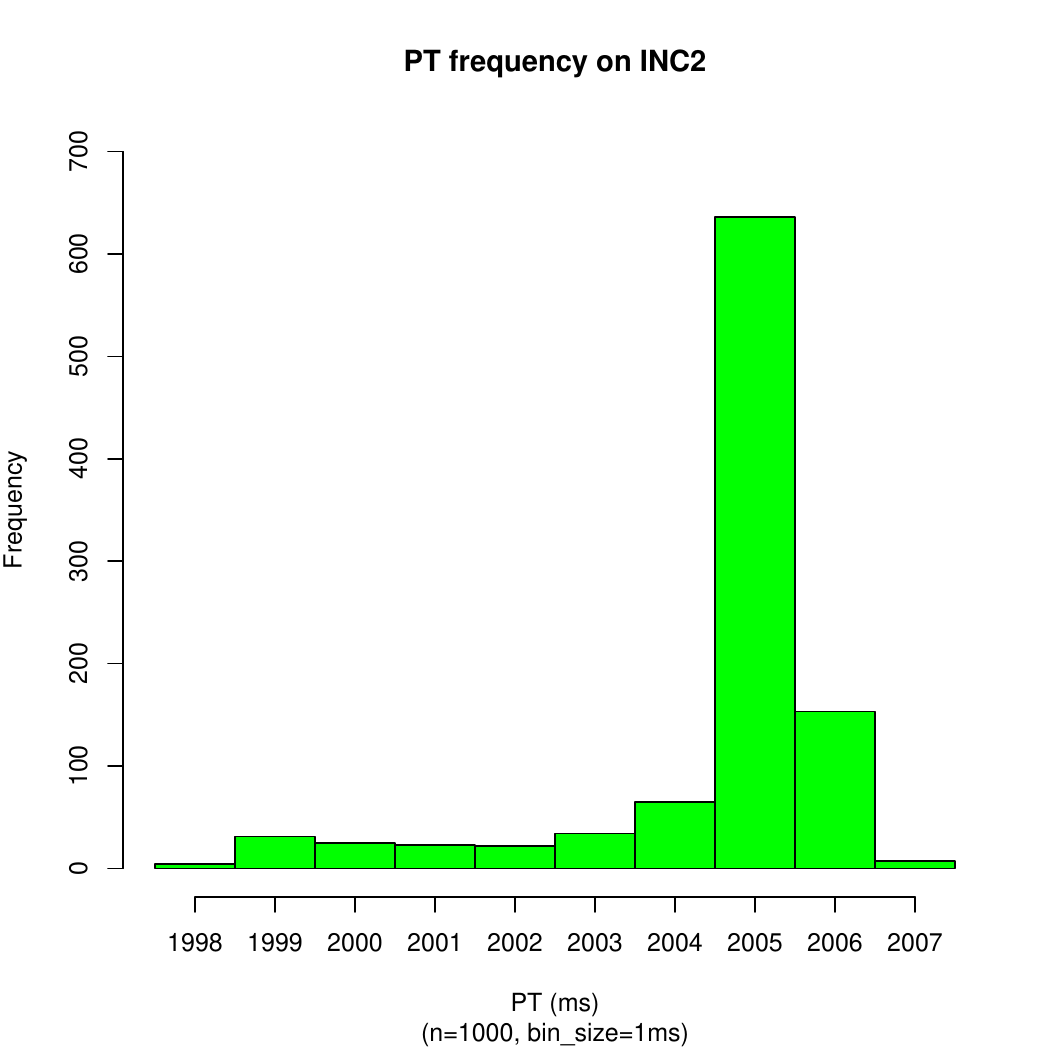}
		\label{fig:inc2_2nd_rep_hist}
	}
	\subfigure[PT frequency on \textsf{INC4}\shorten{}]{
		\includegraphics[scale=0.21]{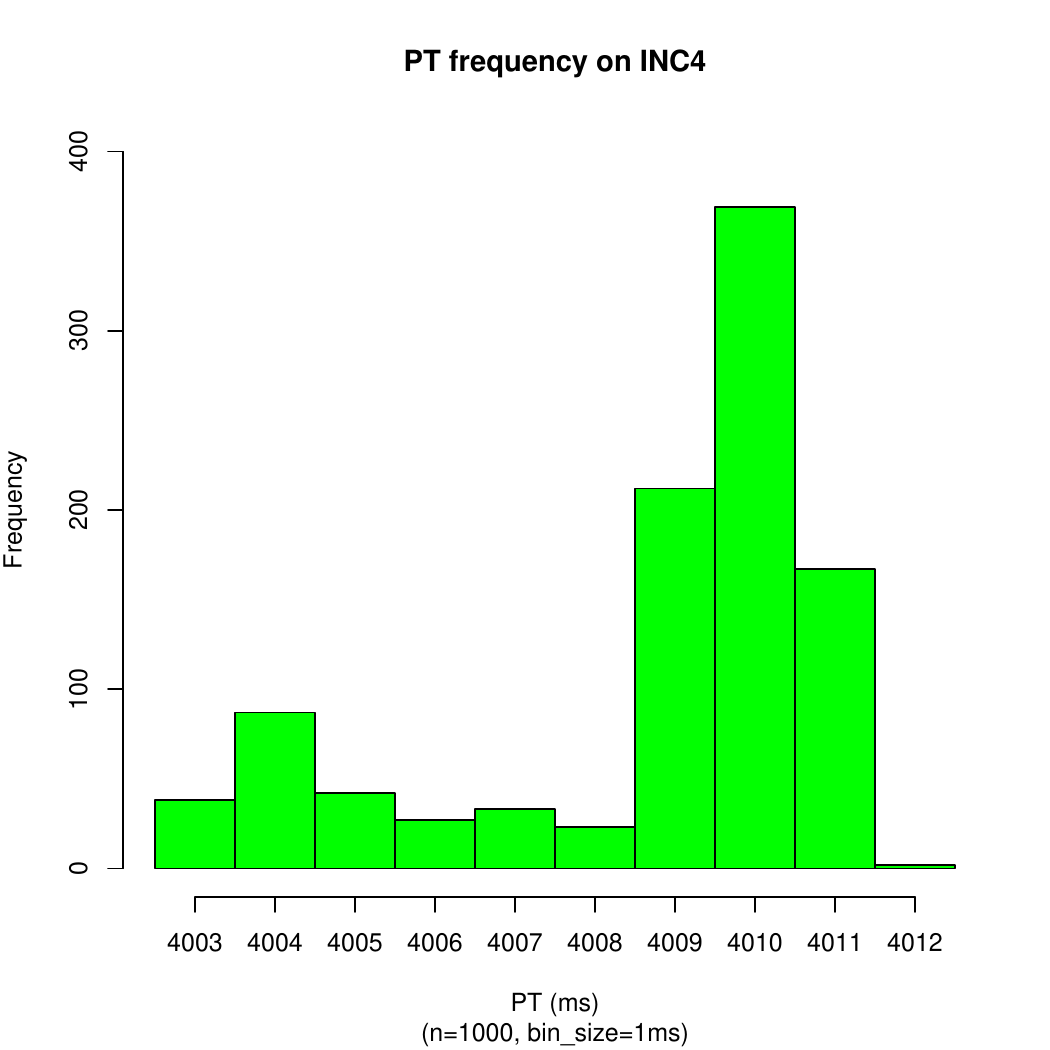}
		\label{fig:inc4_2nd_rep_hist}
	}
	\subfigure[PT frequency on \textsf{INC8}\shorten{}]{
		\includegraphics[scale=0.21]{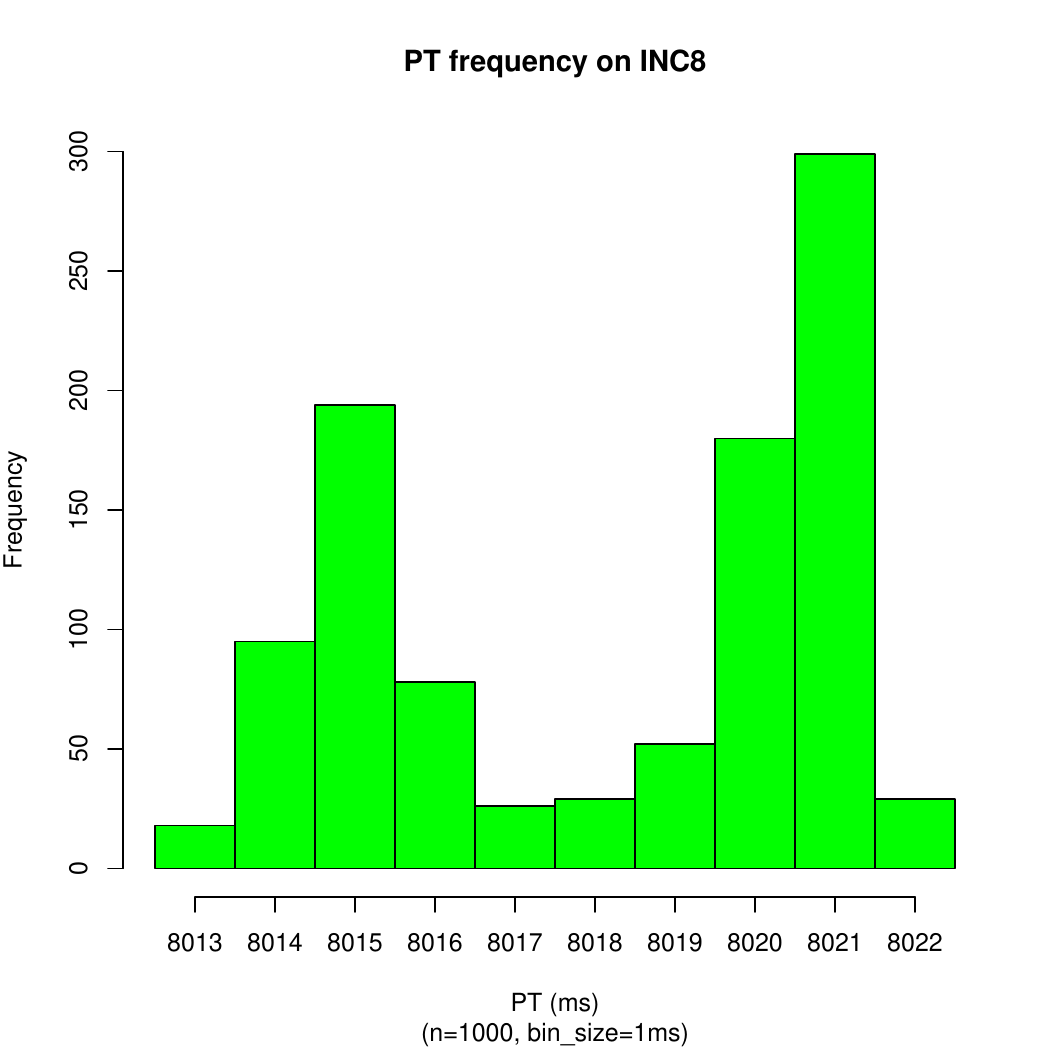}
		\label{fig:inc8_2nd_rep_hist}
	}
	\subfigure[PT frequency on \textsf{INC16}\shorten{}]{
		\includegraphics[scale=0.21]{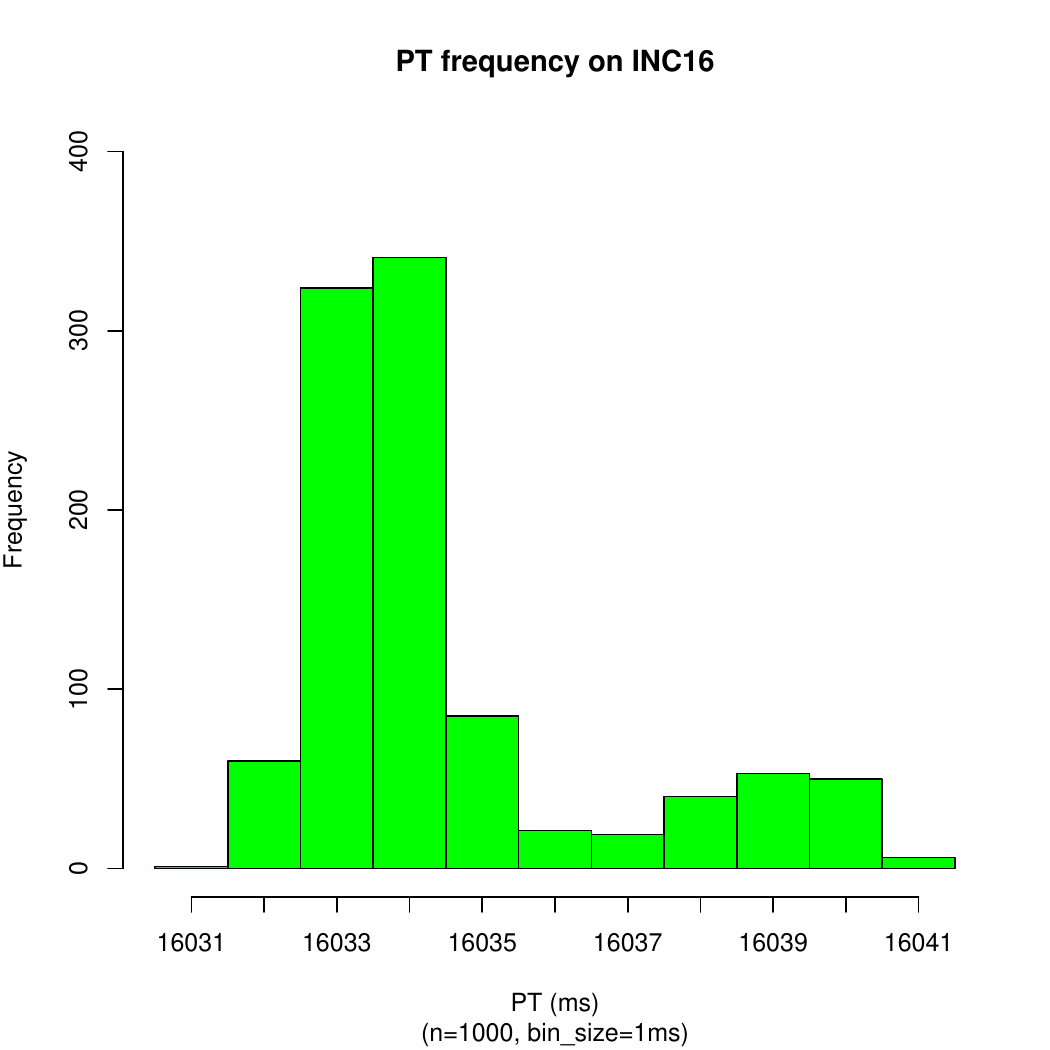}
		\label{fig:inc16_2nd_rep_hist}
	}
	\subfigure[PT frequency on \textsf{INC32}\shorten{}]{
		\includegraphics[scale=0.21]{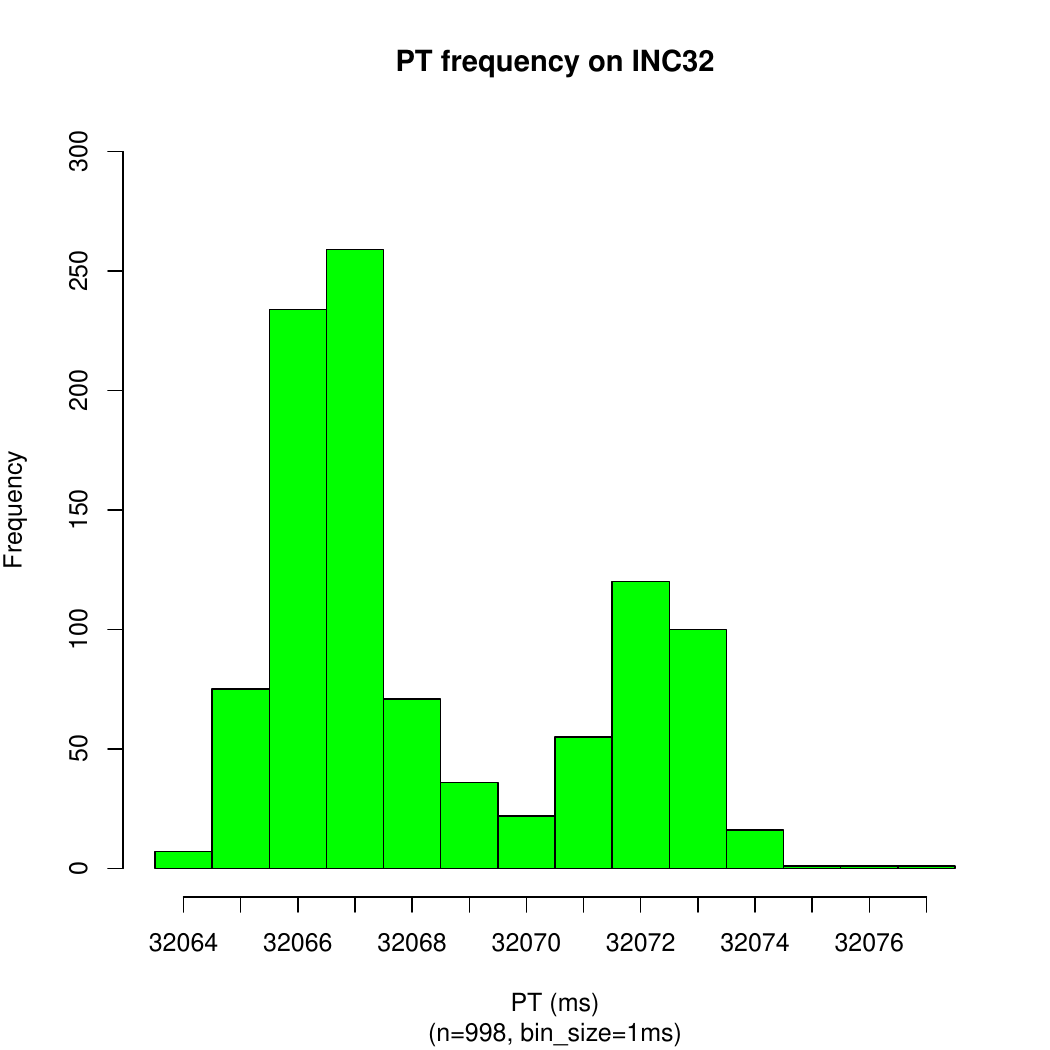}
		\label{fig:inc32_2nd_rep_hist}
	}
	\subfigure[PT frequency on \textsf{INC64}\shorten{}]{
		\includegraphics[scale=0.21]{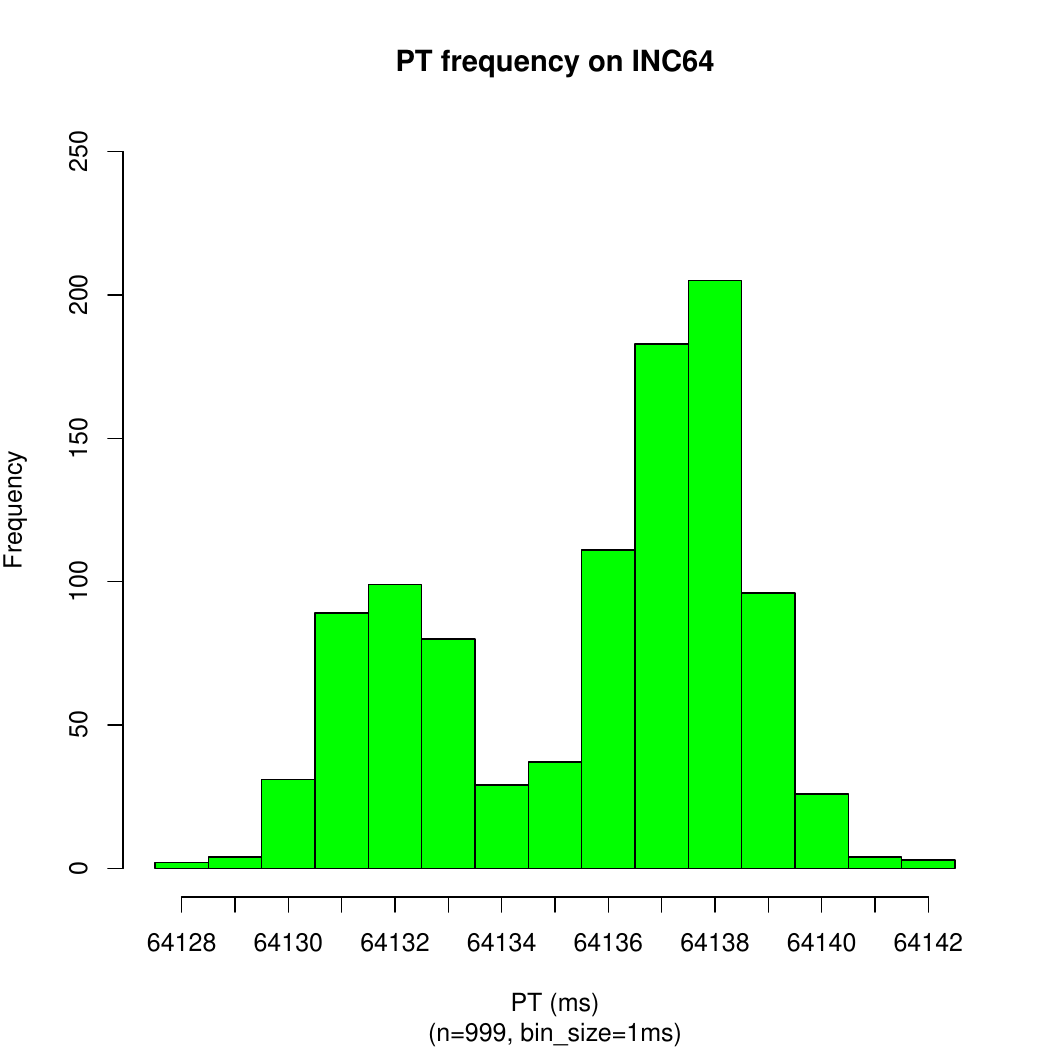}
		\label{fig:inc64_2nd_rep_hist}
	}
	\subfigure[PT frequency on \textsf{INC128}\shorten{}]{
		\includegraphics[scale=0.21]{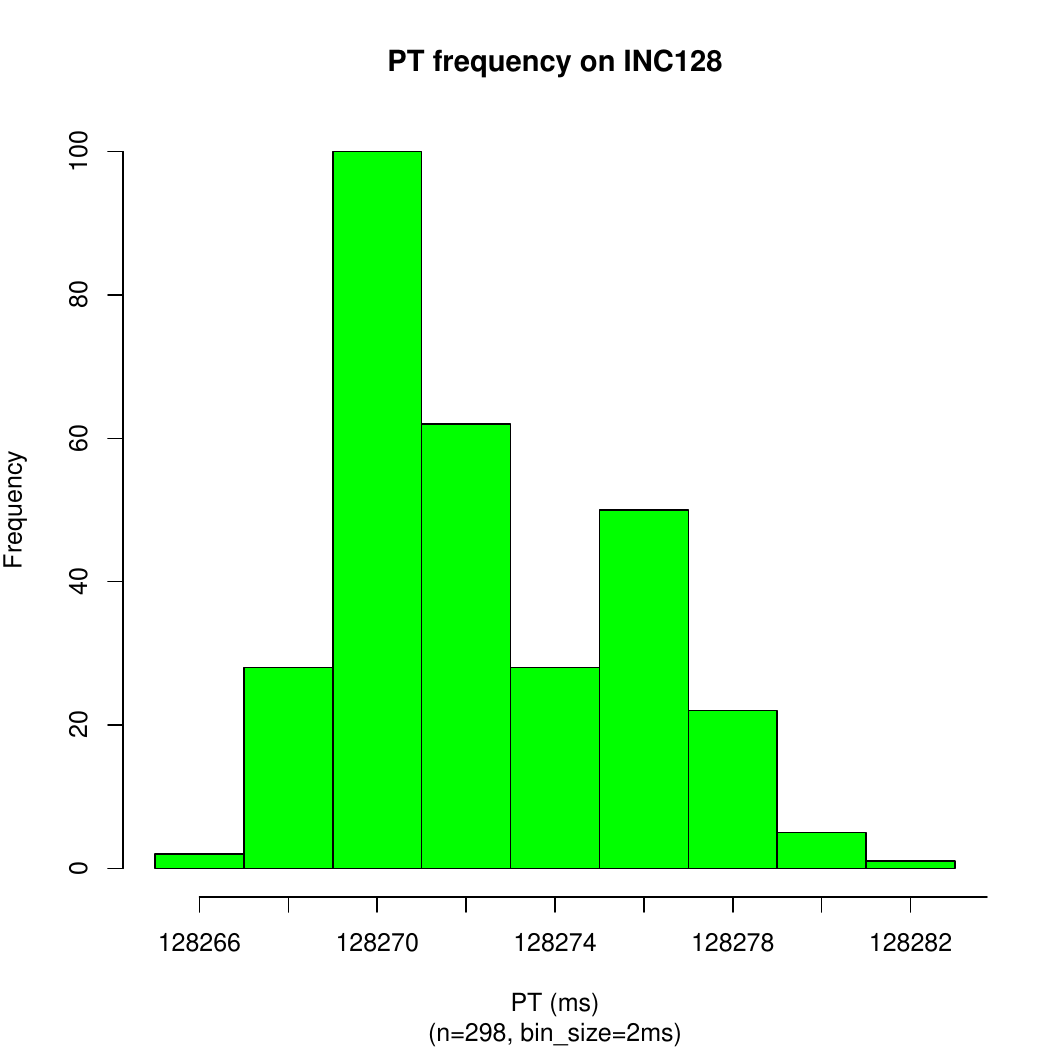}
		\label{fig:inc128_2nd_rep_hist}
	}
	\subfigure[PT frequency on \textsf{INC256}\shorten{}]{
		\includegraphics[scale=0.21]{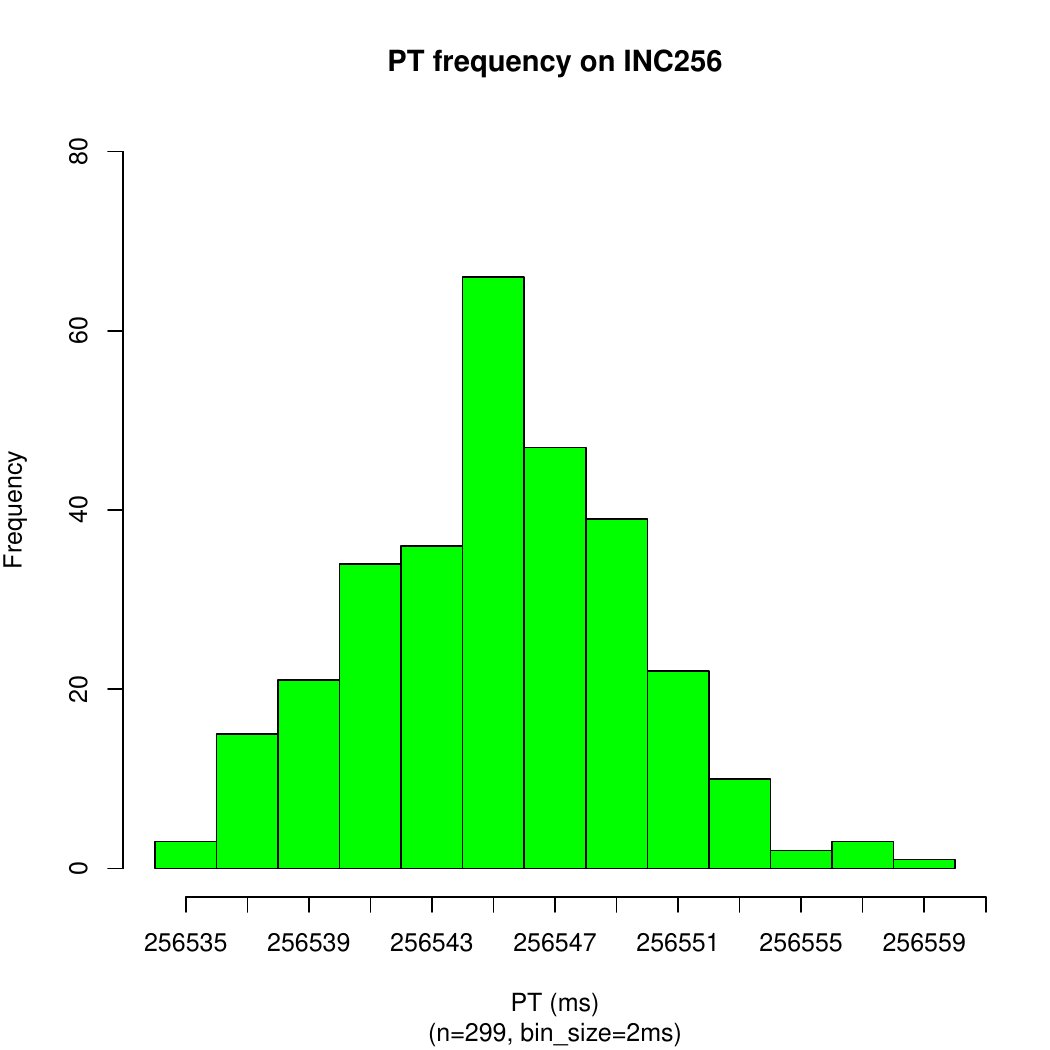}
		\label{fig:inc256_2nd_rep_hist}
	}
	\subfigure[PT frequency on \textsf{INC512}\shorten{}]{
		\includegraphics[scale=0.21]{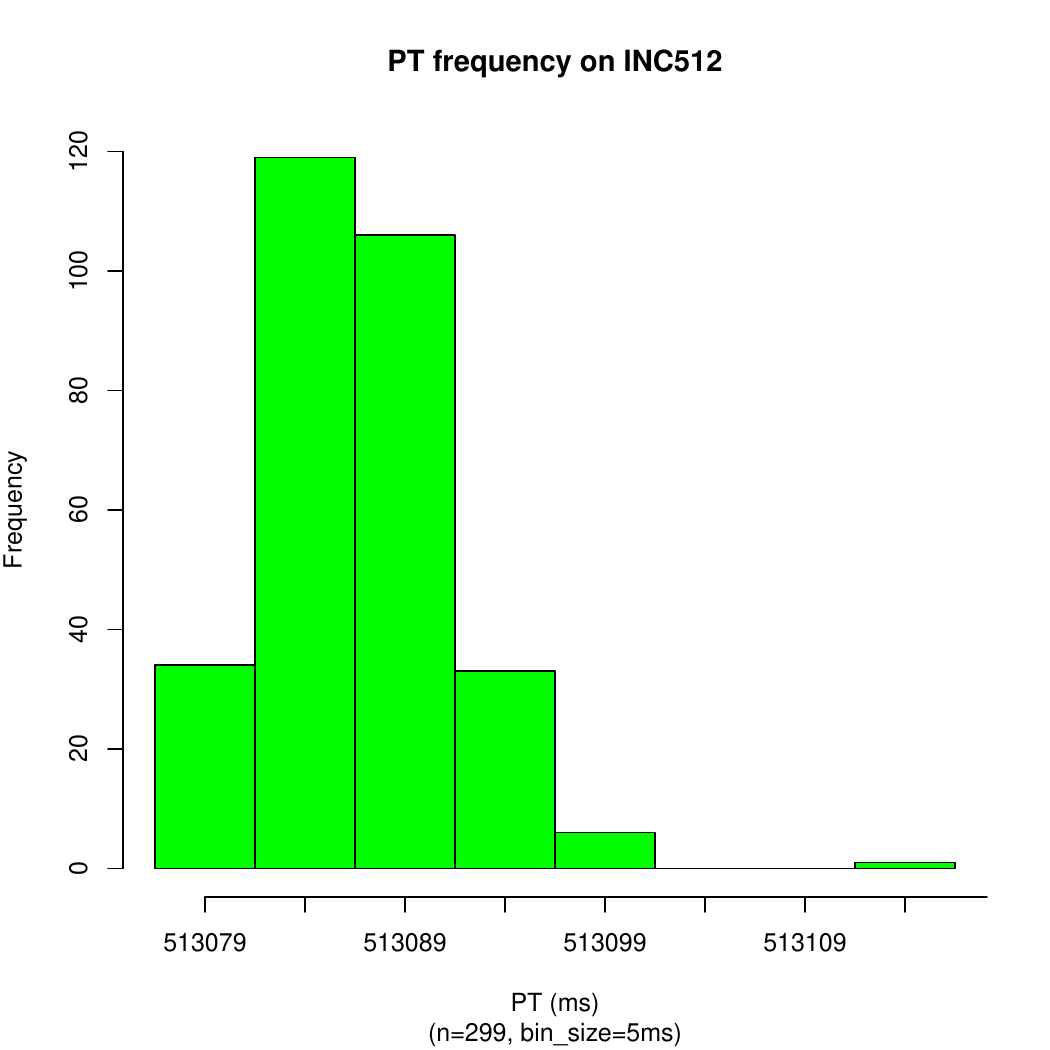}
		\label{fig:inc512_2nd_rep_hist}
	}
	\subfigure[PT frequency on \textsf{INC1024}\shorten{}]{
		\includegraphics[scale=0.21]{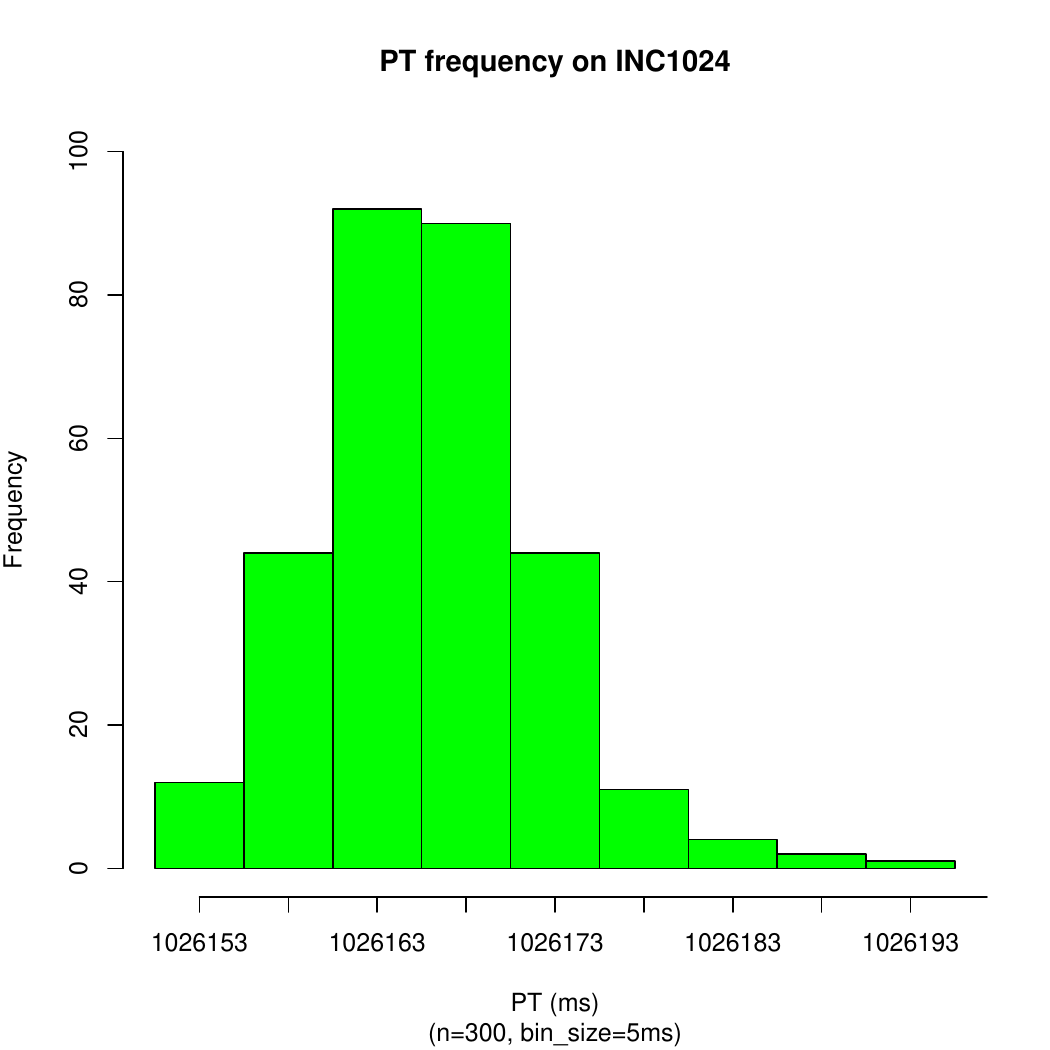}
		\label{fig:inc1024_2nd_rep_hist}
	}
	\subfigure[PT frequency on \textsf{INC2048}\shorten{}]{
		\includegraphics[scale=0.21]{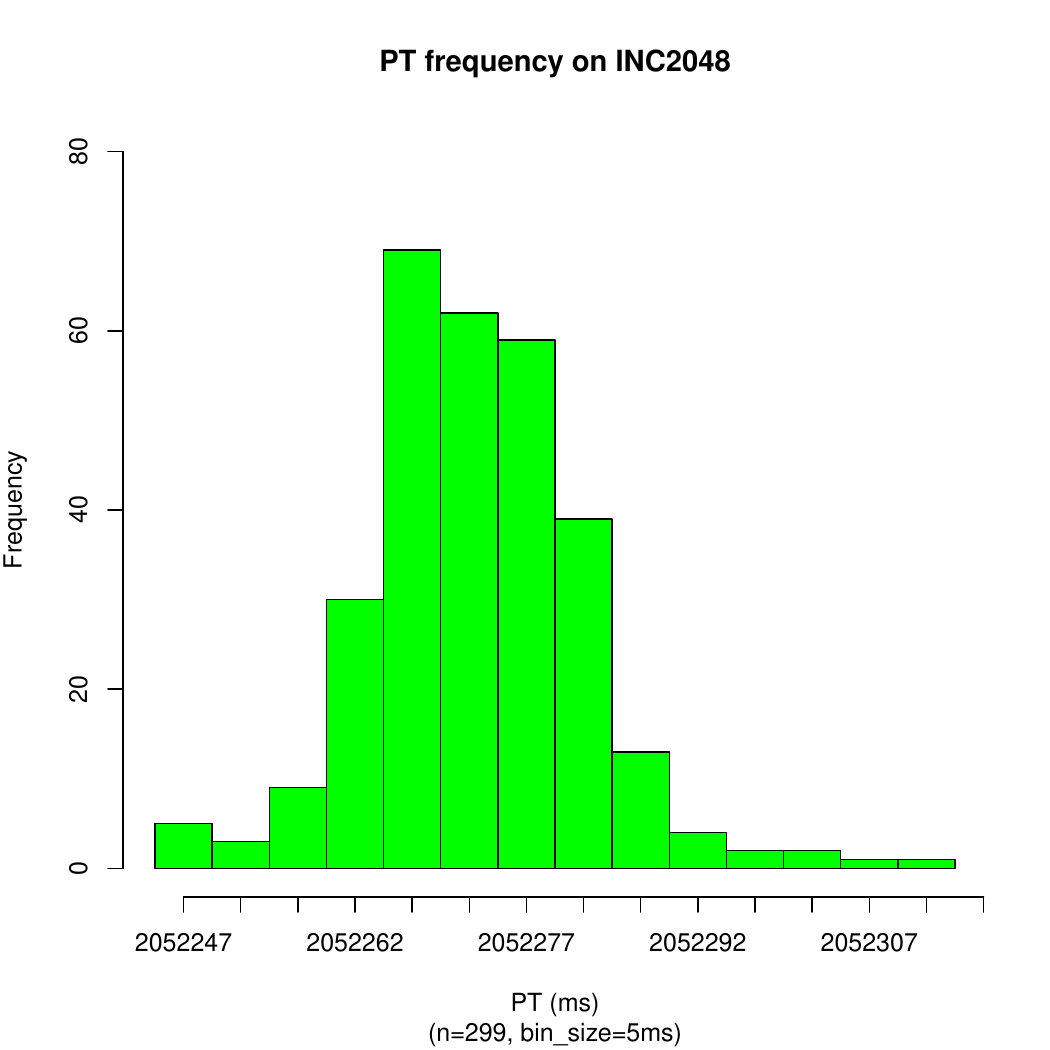}
		\label{fig:inc2048_2nd_rep_hist}
	}
	\subfigure[PT frequency on \textsf{INC4096}\shorten{}]{
		\includegraphics[scale=0.21]{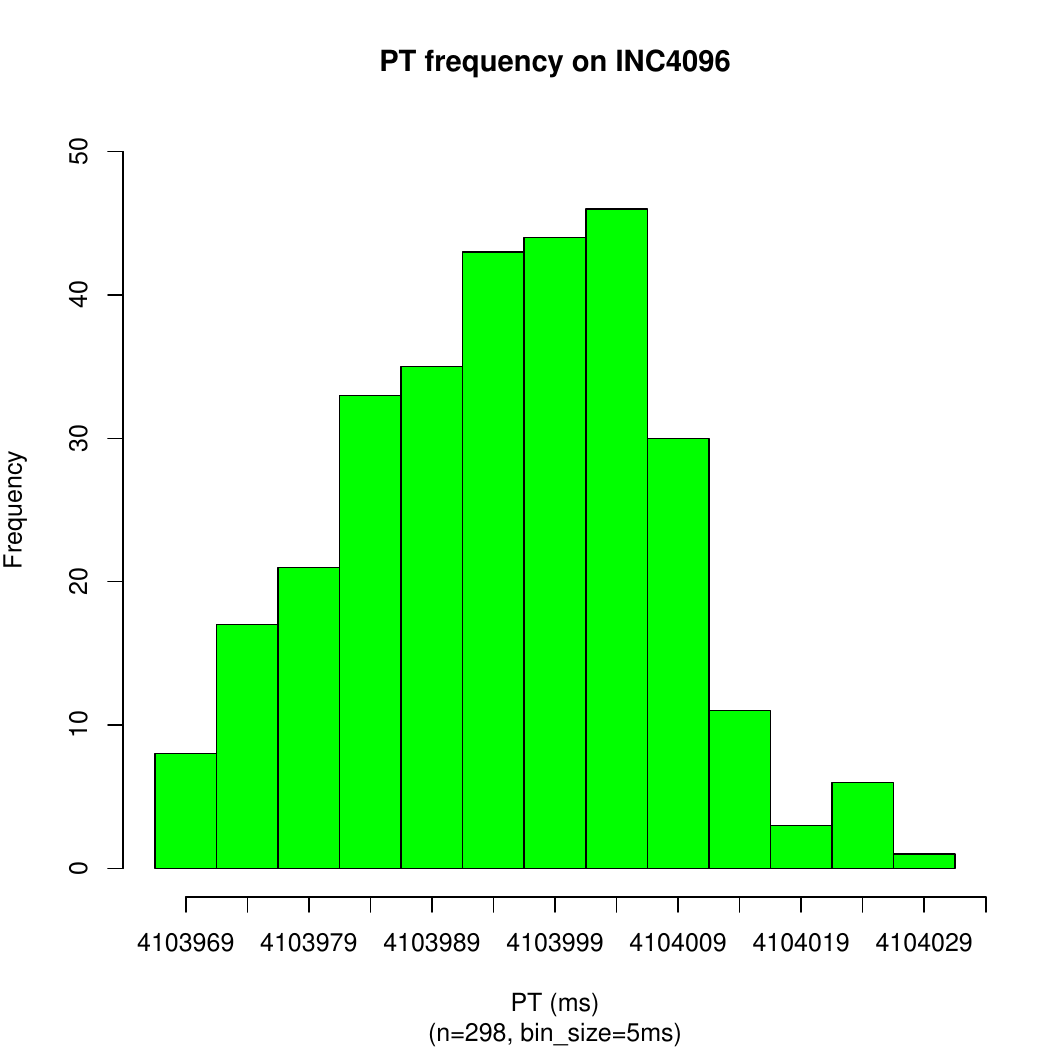}
		\label{fig:inc4096_2nd_rep_hist}
	}
	\subfigure[PT frequency on \textsf{INC8192}\shorten{}]{
		\includegraphics[scale=0.21]{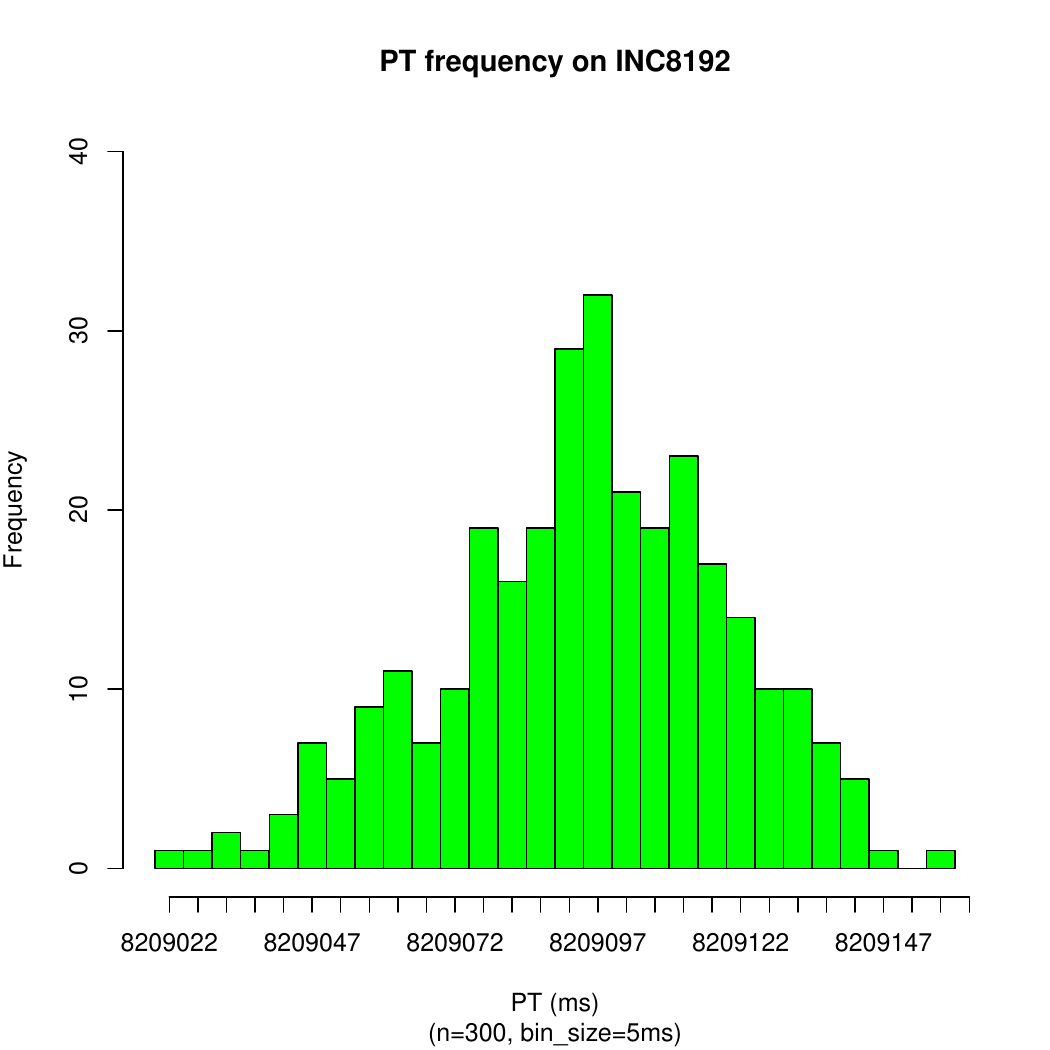}
		\label{fig:inc8192_2nd_rep_hist}
	}
    \subfigure[PT frequency on \textsf{INC16384}\shorten{}]{
		\includegraphics[scale=0.21]{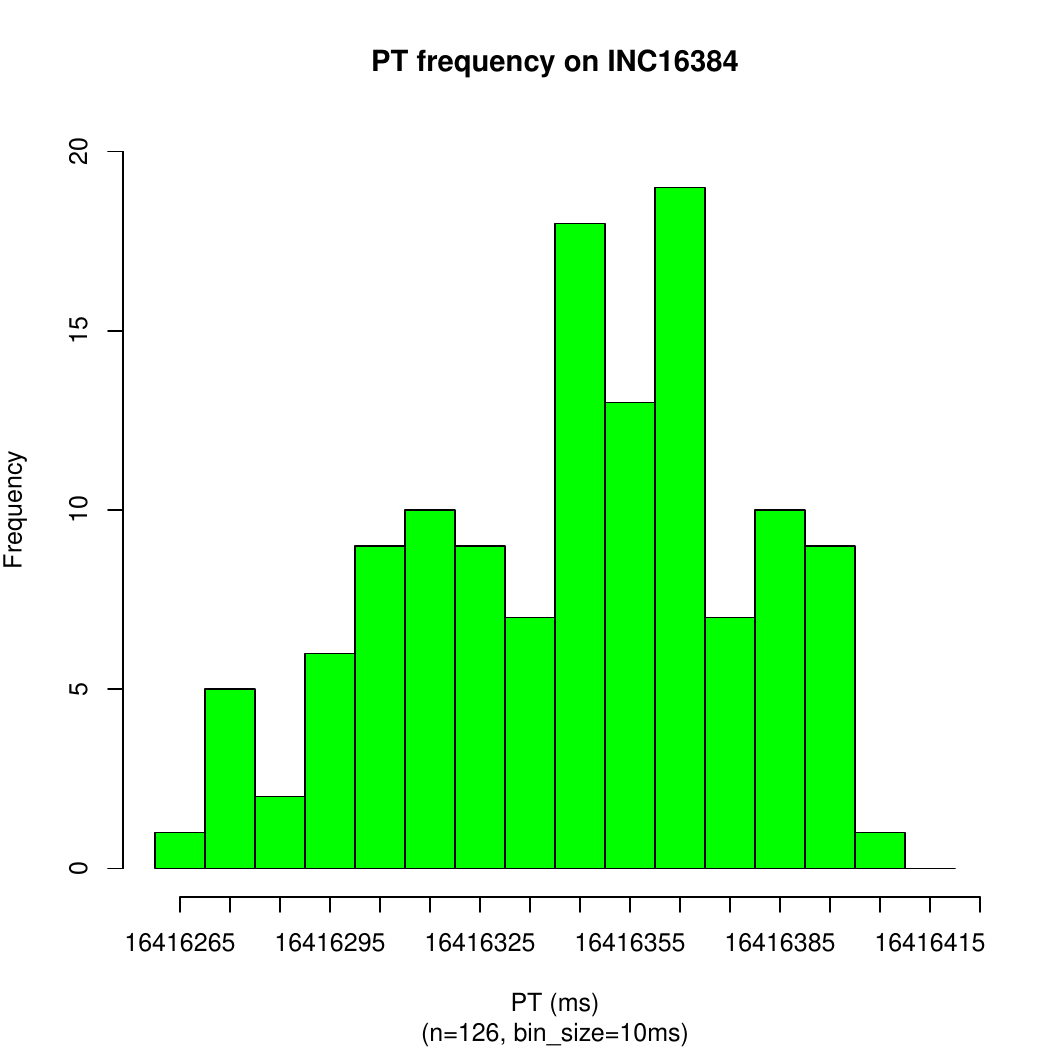}
		\label{fig:inc16384_2nd_rep_hist}
	}
    \caption{PT histograms of \textsf{INC1} to \textsf{INC16384}~\label{fig:runtime_dynamics}}
\end{figure}

The striking phenomenon we now discuss is the variation in processing time (PT) distributions across different \textsf{INC} programs, as exhibited in Figure~\ref{fig:runtime_dynamics}. (We now return to experiments with turbo mode turned \emph{off} and NTP turned \emph{on}.)
There is not merely a (bimodal) \hbox{non-deterministic} distribution of PTs; the distribution evolves in a predictable, structured way as the task length increases. These patterns were identified using data collected under Version~5 of the measurement protocol~\cite{suh2017emp}, with turbo mode turned \emph{off}, as noted in Section~\ref{sec:pd_pt}, and NTP turned \emph{on}.

Figure~\ref{fig:runtime_dynamics} displays the PT histograms for \textsf{INC} programs with progressively increasing task lengths, ranging from \textsf{INC1} to \textsf{INC16384}. 
The \textsf{INC} numbers between \textsf{INC1} and \textsf{INC64} were run 1,000 times: see the second column of Tables 1---3. (A very small number of samples were discarded because they were extreme outliers, indicating significant external d{\ae}mon activity.) The rest of the \textsf{INC} numbers were run fewer times, typically 300 times. The largest \textsf{INC} number was run 130 times.
Note that in this data, \emph{in all cases}, there is a distribution of runtimes that is narrow but clearly non-deterministic.

Figures~\ref{fig:inc1_2nd_rep_hist} and~\ref{fig:inc2_2nd_rep_hist} show single peaks centered around 1,003 ms and 2,005 ms, respectively, both slightly altered by the inclusion of extended left tails. In contrast, Figures~\ref{fig:inc4_2nd_rep_hist} and~\ref{fig:inc8_2nd_rep_hist} display bimodal distributions, with the right-hand peaks higher than the left. Conversely, Figures~\ref{fig:inc16_2nd_rep_hist} and~\ref{fig:inc32_2nd_rep_hist} show similar bimodal shapes but with dominant left-hand peaks. In Figure~\ref{fig:inc64_2nd_rep_hist}, the two peaks reappear, once again, but now with the right-hand peak being higher.

From Figures~\ref{fig:inc128_2nd_rep_hist} through ~\ref{fig:inc8192_2nd_rep_hist}, the bimodal pattern disappears, and we instead observe single peaks resembling normal distributions. However, in Figure~\ref{fig:inc16384_2nd_rep_hist}, representing \textsf{INC16384}---designed to run for approximately 4.5 hours---what appears to be the bimodal pattern unexpectedly reemerges. 
Notably, due to the outlier-filtering capabilities of Version~5 of the measurement protocol~\cite{suh2017emp}, the histograms lack the long tails produced by earlier versions, such as Version~3.

Despite these observations, little research has explored the reasons behind these behaviors: why bimodal distributions appear, what causes the asymmetry in peak heights, why the dominant peak alternates between the left and right, and why some single-peaked distributions exhibit a wider spread rather than a sharp central bar. Understanding the root causes of these dynamic patterns is essential for ensuring consistent and repeatable PT measurements across different \textsf{INC} programs.

\begin{figure}
	\centering
    \includegraphics[width=0.7\textwidth]{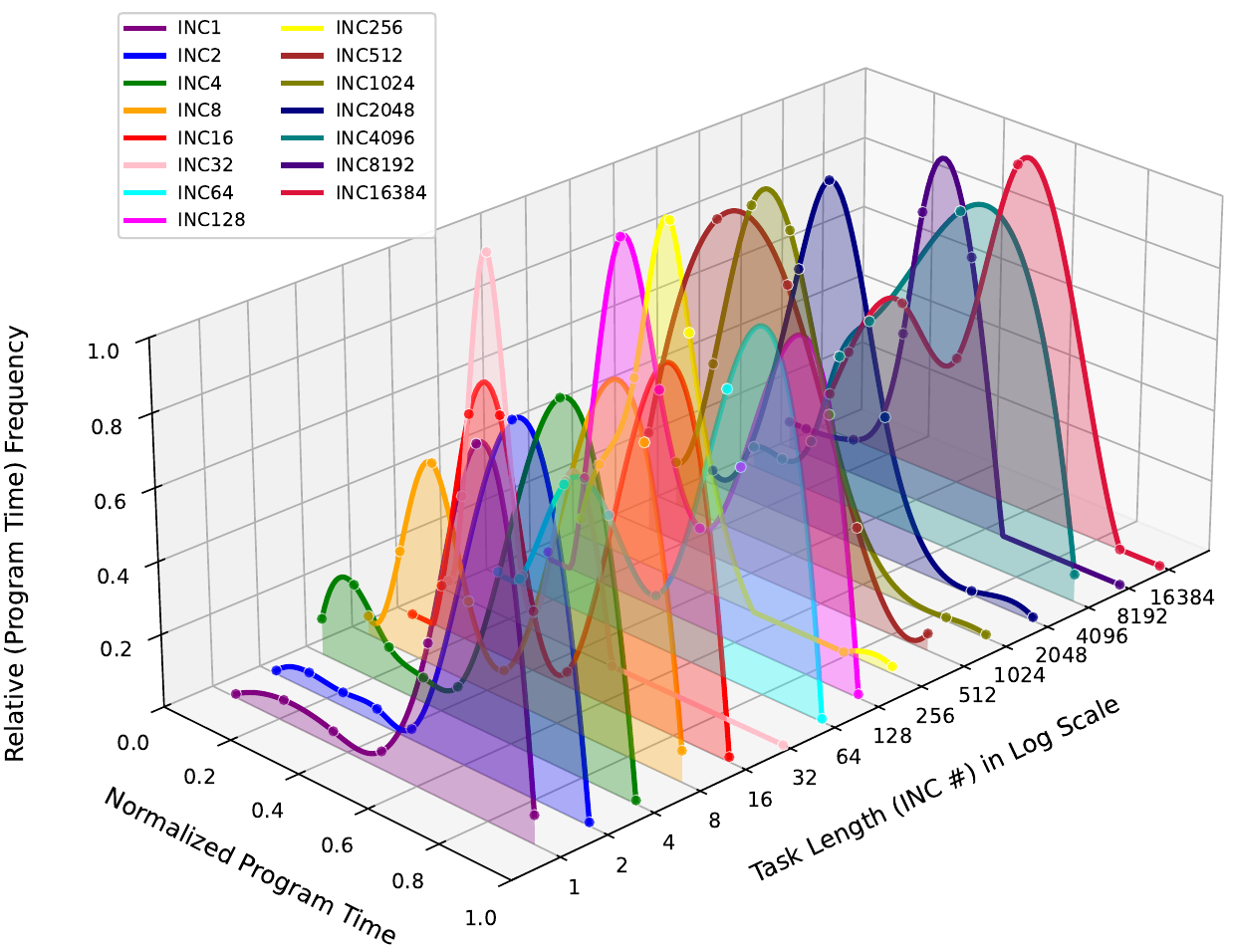}
	\caption{3D histograms of PT on increasing \textsf{INC} numbers. Here we show the task length in an exponential fashion~\label{fig:hist3d}}
\end{figure}

\subsubsection{Stacked histograms in a 3D plot\label{sec:3d_hist}}
Figure~\ref{fig:hist3d} displays a stack of the PT histograms shown in Figure~\ref{fig:runtime_dynamics}, each now being smoothed.
(See the legend in the upper left corner of Figure~\ref{fig:hist3d} for more details on specific task lengths.) The $x$-axis corresponds to the normalized PT relative to the minimum, ranging from 0 to 100. The $y$-axis represents task length, increasing by a factor of two on a log scale; the intermediate \textsf{INC} numbers are not included in this figure. The $z$-axis corresponds to the normalized frequency relative to the highest bar for each histogram. As shown in the plot, the dynamics of the histograms as task lengths grow are evident; at \textsf{INC1}, we can see a bimodal distribution in which one of the two peaks is higher than the other, and as the \textsf{INC} number increases, the right peak is higher than the left peak; they merge, producing what looks like a normal distribution, and again the right peak is higher than the left peak at \textsf{INC16384}. The sources underlying these dynamics are not well known, thereby soliciting further investigation.

\subsection{Modeling runtime distributions\label{sec:runtime_dist_modeling}}  
Tables~\ref{tab:fitting1}--\ref{tab:fitting4} display the results of our fitting of (bi)normal distributions to the empirical runtime distributions, as produced by the collection and analysis protocols (CP and AP).  Each row displays the results obtained for a single \textsf{INC} number, with the size of the corresponding batch of runtimes equal to the ``number of samples''. The parameters \emph{Mean}, \emph{StdDev} of the normal fit, and the parameters \emph{Mean1}, \emph{Mean2}, \emph{StdDev1}, \emph{StdDev2}, \emph{Scale1}, and \emph{Scale2}=$1.0-$\emph{Scale1} of the binormal fit are shown. \emph{Mean1} is defined to be the lesser of the two means, and \emph{StdDev1} and \emph{Scale1} are associated with \emph{Mean1}; similarly, for \emph{Mean2}.
The corresponding goodness-of-fit (negated) values are \emph{DiscN} and \emph{DiscB}; as noted in the text, in almost all cases, the binormal fit is an improvement over the normal fit.

\begin{table}
\caption{\textsf{INC1} to \textsf{INC21.625}~\label{tab:fitting1}}
\centering
\resizebox{1\textwidth}{!}{
\begin{tabular}{c|c|c|c|c|c|c|c|c|c|c|c|c|c|c}
\hline
\rowcolor[HTML]{E0E0E0}
       \textbf{\textsf{INC}} & \shorten{}  \textbf{Number} &      \textbf{Min} &        \textbf{Mean} &       \textbf{Mean1} &      \textbf{Mean2} &    \textbf{M2-M1} &     \textbf{SD} &    \textbf{SD1} &      \textbf{SD2} &   \textbf{Scale1} &   \textbf{Scale2} & \shorten{}\textbf{Higher}   &   \textbf{DiscN} &   \textbf{DiscB} \\
\rowcolor[HTML]{E0E0E0}
&    \textbf{of Samples} &   &       &      &    &   &   &   &   &   & &  &  & \\
\hline
     1     & \shorten{}      1000 &      998 &     0.368   &    -2.25    &     0.656  &  2.91    &  1.08  &  1.05  &  0.578   &   0.0983 &  0.902   & R       &    1.49 &    1.21 \\
     1.5   & \shorten{}      1000 &     1497 &     0.358   &    -2.98    &     0.795  &  3.78    &  1.4   &  1.51  &  0.534   &   0.115  &  0.885   & R       &    1.76 &    1.23 \\
     2     & \shorten{}      1000 &     1998 &     0.313   &    -3.19    &     0.926  &  4.12    &  1.74  &  2.12  &  0.492   &   0.149  &  0.851   & R       &    1.97 &    1.28 \\
     2.5   & \shorten{}      1000 &     2499 &     0.293   &    -3.76    &     1.02   &  4.78    &  1.9   &  1.66  &  0.524   &   0.152  &  0.848   & R       &    2.06 &    1.36 \\
     3     & \shorten{}      1000 &     3000 &     0.262   &    -3.87    &     1.13   &  5       &  2.11  &  1.7   &  0.638   &   0.174  &  0.826   & R       &    2.16 &    1.58 \\
     3.5   & \shorten{}      1000 &     3501 &     0.25    &    -4       &     1.28   &  5.28    &  2.29  &  1.53  &  0.689   &   0.195  &  0.805   & R       &    2.25 &    1.68 \\
     4     & \shorten{}      1000 &     4003 &     0.25    &    -4.88    &     1.43   &  6.31    &  2.7   &  1.99  &  0.752   &   0.187  &  0.813   & R       &    2.41 &    1.78 \\
     4.5   & \shorten{}      1000 &     4504 &     0.227   &    -3.91    &     1.5    &  5.41    &  2.48  &  1.3   &  0.783   &   0.235  &  0.765   & R       &    2.32 &    1.82 \\
     5     & \shorten{}      1000 &     5005 &     0.278   &    -3.86    &     1.73   &  5.59    &  2.62  &  1.23  &  0.793   &   0.259  &  0.741   & R       &    2.38 &    1.86 \\
     5.5   & \shorten{}      1000 &     5506 &     0.771   &    -3.32    &     2.32   &  5.64    &  2.77  &  1.46  &  1       &   0.275  &  0.725   & R       &    2.44 &    2.08 \\
     6     & \shorten{}       999 &     6007 &     1.26    &    -3.02    &     2.97   &  5.99    &  2.89  &  1.14  &  0.962   &   0.285  &  0.715   & R       &    2.48 &    2.02 \\
     6.5   & \shorten{}      1000 &     6508 &     1.32    &    -2.73    &     3.29   &  6.02    &  2.98  &  1.1   &  0.848   &   0.328  &  0.672   & R       &    2.51 &    1.96 \\
     7     & \shorten{}       999 &     7010 &     1.27    &    -2.46    &     3.36   &  5.82    &  2.96  &  1.24  &  0.817   &   0.359  &  0.641   & R       &    2.5  &    2.01 \\
     7.5   & \shorten{}      1000 &     7511 &     1.23    &    -2.6     &     3.48   &  6.09    &  3.1   &  1.19  &  0.837   &   0.37   &  0.63    & R       &    2.55 &    2.02 \\
     8     & \shorten{}      1000 &     8013 &     1.24    &    -2.05    &     3.67   &  5.72    &  2.99  &  1.27  &  0.693   &   0.424  &  0.576   & R       &    2.51 &    1.98 \\
     9     & \shorten{}      1000 &     9014 &     0.914   &    -2.04    &     3.63   &  5.67    &  2.95  &  0.785 &  0.812   &   0.48   &  0.52    & R       &    2.5  &    1.88 \\
    10     & \shorten{}       999 &    10017 &     0.91    &    -1.98    &     3.74   &  5.72    &  3     &  0.825 &  0.998   &   0.495  &  0.505   & R       &    2.52 &    2.01 \\
    11     & \shorten{}      1000 &    11019 &     0.801   &    -2.19    &     3.82   &  6.02    &  3.17  &  0.77  &  1.18    &   0.502  &  0.498   & L       &    2.57 &    2.06 \\
    11.125 & \shorten{}      2000 &    11144 &     0.798   &    -1.76    &     3.98   &  5.74    &  3.01  &  0.949 &  0.964   &   0.555  &  0.445   & L       &    2.52 &    2.05 \\
    11.25  & \shorten{}      1000 &    11270 &     0.785   &    -1.7     &     4.14   &  5.84    &  3.04  &  1.07  &  0.773   &   0.574  &  0.426   & L       &    2.53 &    2.03 \\
    11.375 & \shorten{}      1000 &    11395 &     0.763   &    -2.03    &     4.04   &  6.07    &  3.2   &  0.982 &  1.1     &   0.539  &  0.461   & L       &    2.58 &    2.13 \\
    11.5   & \shorten{}       999 &    11521 &     0.86    &    -1.51    &     4.28   &  5.79    &  2.99  &  0.885 &  0.948   &   0.591  &  0.409   & L       &    2.51 &    1.99 \\
    11.625 & \shorten{}      1000 &    11645 &     0.788   &    -1.68    &     4.14   &  5.82    &  3.02  &  0.885 &  0.946   &   0.576  &  0.424   & L       &    2.52 &    2    \\
    11.75  & \shorten{}      1000 &    11771 &     0.742   &    -1.89    &     4.09   &  5.99    &  3.13  &  0.908 &  1.06    &   0.56   &  0.44    & L       &    2.56 &    2.07 \\
    11.875 & \shorten{}      1000 &    11897 &     0.772   &    -1.67    &     3.95   &  5.62    &  2.96  &  0.775 &  1.22    &   0.566  &  0.434   & L       &    2.5  &    2.03 \\
    12     & \shorten{}      1000 &    12022 &     1.26    &    -0.91    &     4.79   &  5.7     &  2.93  &  0.966 &  0.933   &   0.619  &  0.381   & L       &    2.49 &    2.03 \\
    13     & \shorten{}      1000 &    13024 &     0.676   &    -1.18    &     4.25   &  5.43    &  2.77  &  0.949 &  1.17    &   0.659  &  0.341   & L       &    2.44 &    2.05 \\
    14     & \shorten{}      1000 &    14024 &     0.551   &    -1.35    &     4.69   &  6.04    &  3     &  1.11  &  1       &   0.686  &  0.314   & L       &    2.52 &    2.1  \\
    15     & \shorten{}      1000 &    15028 &     0.458   &    -0.934   &     4.67   &  5.61    &  2.61  &  0.942 &  1.09    &   0.752  &  0.238   & L       &    2.38 &    1.94 \\
    16     & \shorten{}      1001 &    16030 &     0.647   &    -0.849   &     5.21   &  6.06    &  2.83  &  1.01  &  1.28    &   0.753  &  0.237   & L       &    2.46 &    2.03 \\
    17     & \shorten{}      1000 &    17033 &     0.291   &    -0.619   &     4.47   &  5.09    &  2.18  &  0.868 &  1.37    &   0.821  &  0.179   & L       &    2.2  &    1.81 \\
    18     & \shorten{}      999 &    18035 &     0.174   &    -0.387   &     3.84   &  4.23    &  1.7   &  0.759 &  1.62    &   0.867  &  0.133   & L       &    1.95 &    1.59 \\
    19     & \shorten{}       999 &    19038 &     0.121   &    -0.168   &     1.15   &  1.32    &  1.18  &  0.552 &  1.98    &   0.781  &  0.219   & L       &    1.59 &    1.34 \\
    19.125 & \shorten{}       999 &    19162 &     0.0867  &    -0.111   &     3.09   &  3.2     &  1.09  &  0.77  &  0.706   &   0.938  &  0.0616  & L       &    1.5  &    1.37 \\
    19.25  & \shorten{}      1000 &    19288 &     0.054   &    -0.237   &     3.55   &  3.8     &  1.32  &  0.786 &  1.19    &   0.921  &  0.0792  & L       &    1.69 &    1.46 \\
    19.375 & \shorten{}      1000 &    19413 &     0.0795  &    -0.0657  &     1.52   &  1.59    &  0.969 &  0.666 &  1.9     &   0.909  &  0.0908  & L       &    1.39 &    1.24 \\
    19.5   & \shorten{}      1000 &    19538 &     0.027   &    -0.238   &     1.82   &  2.07    &  1.29  &  0.675 &  2.42    &   0.866  &  0.134   & L       &    1.68 &    1.39 \\
    19.625 & \shorten{}       999 &    19664 &     0.0858  &    -0.0153  &     1.92   &  1.94    &  0.885 &  0.765 &  0.897   &   0.948  &  0.0519  & L       &    1.3  &    1.27 \\
    19.75  & \shorten{}       999 &    19789 &     0.0375  &    -0.00024 &     1.06   &  1.06    &  0.741 &  0.672 &  1.42    &   0.963  &  0.0367  & L       &    1.12 &    1.1  \\
    19.875 & \shorten{}      1000 &    19914 &     0.0265  &    -0.111   &     3      &  3.11    &  0.975 &  0.72  &  1.03    &   0.956  &  0.0444  & L       &    1.39 &    1.26 \\
    20     & \shorten{}      1000 &    20039 &    -0.037   &    -0.081   &     0.467  &  0.548   &  0.78  &  0.644 &  1.62    &   0.922  &  0.0781  & L       &    1.17 &    1.12 \\
    20.125 & \shorten{}      1000 &    20162 &     0.0075  &    -0.318   &     0.0638 &  0.382   &  0.947 &  1.81  &  0.681   &   0.147  &  0.853   & R       &    1.36 &    1.29 \\
    20.25  & \shorten{}      1000 &    20289 &    -0.072   &    -0.142   &     0.801  &  0.944   &  0.967 &  0.708 &  2.33    &   0.925  &  0.0752  & L       &    1.38 &    1.26 \\
    20.375 & \shorten{}       998 &    20415 &     0.138   &    -0.292   &     0.197  &  0.489   &  0.808 &  1.41  &  0.666   &   0.118  &  0.882   & R       &    1.2  &    1.17 \\
    20.5   & \shorten{}      1000 &    20540 &    -0.026   &    -0.196   &    -0.015  &  0.181   &  0.784 &  1.38  &  0.724   &   0.0627 &  0.937   & R       &    1.17 &    1.17 \\
    20.625 & \shorten{}      1000 &    20665 &    -0.0455  &    -0.536   &     0.103  &  0.639   &  0.813 &  1.07  &  0.646   &   0.232  &  0.768   & R       &    1.21 &    1.19 \\
    20.75  & \shorten{}      1000 &    20787 &    -0.072   &    -0.599   &     0.0196 &  0.618   &  1.38  &  2.91  &  0.832   &   0.15   &  0.85    & R       &    1.74 &    1.58 \\
    \hline
    \end{tabular}
}
\end{table}

\begin{table}
\caption{\textsf{INC20.875} to \textsf{INC66}~\label{tab:fitting2}}
\centering
\resizebox{1\textwidth}{!}{
\begin{tabular}{c|c|c|c|c|c|c|c|c|c|c|c|c|c|c}
\hline
\rowcolor[HTML]{E0E0E0}
       \textbf{\textsf{INC}} & \shorten{}  \textbf{Number} &      \textbf{Min} &        \textbf{Mean} &       \textbf{Mean1} &      \textbf{Mean2} &    \textbf{M2-M1} &     \textbf{SD} &    \textbf{SD1} &      \textbf{SD2} &   \textbf{Scale1} &   \textbf{Scale2} & \shorten{}\textbf{Higher}   &   \textbf{DiscN} &   \textbf{DiscB} \\
\rowcolor[HTML]{E0E0E0}
&     \shorten{}  \textbf{of Samples} &   &       &      &    &   &   &   &   &   & &  &  & \\
    20.875 & \shorten{}       998 &    20912 &    -0.0169  &    -1.85    &     0.22   &  2.07    &  1.22  &  2.25  &  0.734   &   0.113  &  0.887   & R       &    1.61 &    1.4  \\
    21     & \shorten{}      1000 &    21038 &    -0.021   &    -1.19    &     0.211  &  1.4     &  1.35  &  2.49  &  0.798   &   0.164  &  0.836   & R       &    1.72 &    1.55 \\
    21.125 & \shorten{}       998 &    21163 &    -0.12    &    -2.37    &     0.117  &  2.49    &  1.14  &  1.56  &  0.763   &   0.0946 &  0.905   & R       &    1.55 &    1.39 \\
    21.25  & \shorten{}      1000 &    21289 &    -0.112   &    -1.65    &     0.186  &  1.83    &  1.23  &  2.02  &  0.678   &   0.163  &  0.837   & R       &    1.62 &    1.41 \\
    21.375 & \shorten{}      1000 &    21413 &    -0.0495  &    -3.06    &     0.313  &  3.38    &  1.36  &  1.49  &  0.771   &   0.106  &  0.894   & R       &    1.73 &    1.49 \\
    21.5   & \shorten{}      1000 &    21539 &    -0.134   &    -2.26    &     0.257  &  2.52    &  1.45  &  2.18  &  0.792   &   0.156  &  0.844   & R       &    1.79 &    1.57 \\
    21.625 & \shorten{}       998 &    21664 &    -0.102   &    -1.87    &     0.389  &  2.26    &  1.46  &  2.11  &  0.623   &   0.217  &  0.783   & R       &    1.8  &    1.49 \\
    21.75  & \shorten{}      1000 &    21788 &    -0.196   &    -4.09    &     0.277  &  4.37    &  1.62  &  1.5   &  0.785   &   0.108  &  0.892   & R       &    1.9  &    1.56 \\
    21.875 & \shorten{}      1000 &    21914 &    -0.136   &    -3.94    &     0.328  &  4.27    &  1.62  &  1.5   &  0.829   &   0.108  &  0.892   & R       &    1.9  &    1.59 \\
    22     & \shorten{}       999 &    22039 &    -0.129   &    -4.13    &     0.53   &  4.66    &  1.89  &  1.47  &  0.841   &   0.142  &  0.858   & R       &    2.05 &    1.7  \\
    23     & \shorten{}       999 &    23041 &    -0.274   &    -4.27    &     0.51   &  4.78    &  2.02  &  1.2   &  0.925   &   0.165  &  0.835   & R       &    2.12 &    1.81 \\
    24     & \shorten{}       999 &    24044 &     0.717   &    -3.32    &     2.02   &  5.34    &  2.52  &  1.28  &  0.954   &   0.233  &  0.757   & R       &    2.34 &    1.97 \\
    25     & \shorten{}      1000 &    25045 &    -0.333   &    -4.53    &     1.03   &  5.55    &  2.6   &  1.24  &  0.931   &   0.235  &  0.755   & R       &    2.37 &    1.96 \\
    26     & \shorten{}       999 &    26048 &    -0.475   &    -4.35    &     1.29   &  5.65    &  2.82  &  1.17  &  0.967   &   0.314  &  0.686   & R       &    2.46 &    2.05 \\
    27     & \shorten{}      1000 &    27049 &    -0.395   &    -4.22    &     1.53   &  5.75    &  2.91  &  1.22  &  0.956   &   0.334  &  0.666   & R       &    2.49 &    2.07 \\
    28     & \shorten{}      1000 &    28052 &    -0.596   &    -3.86    &     1.74   &  5.6     &  2.94  &  1.23  &  0.793   &   0.416  &  0.584   & R       &    2.5  &    2.03 \\
   29     & \shorten{}       998 &    29054 &    -0.702   &    -4.02    &     1.74   &  5.76    &  3.02  &  0.885 &  1.1     &   0.423  &  0.577   & R       &    2.52 &    2.09 \\
    30     & \shorten{}      1000 &    30057 &    -0.214   &    -3.22    &     2.56   &  5.78    &  3.06  &  0.94  &  1.06    &   0.48   &  0.52    & R       &    2.54 &    2.1  \\
    31     & \shorten{}      1000 &    31060 &     0.162   &    -2.61    &     3.36   &  5.97    &  3.14  &  0.966 &  1.04    &   0.536  &  0.464   & L       &    2.56 &    2.1  \\
    32     & \shorten{}       998 &    32064 &     0.595   &    -1.7     &     3.72   &  5.42    &  3.06  &  1.68  &  1.17    &   0.577  &  0.423   & L       &    2.54 &    2.39 \\
    39     & \shorten{}      1000 &    39078 &     1.29    &     0.609   &     5.84   &  5.23    &  2.13  &  1.18  &  1.37    &   0.871  &  0.129   & L       &    2.17 &    1.96 \\
    39.25  & \shorten{}       998 &    39330 &     1.22    &     0.718   &     5.11   &  4.39    &  1.82  &  1.08  &  1.76    &   0.886  &  0.114   & L       &    2.02 &    1.83 \\
    39.5   & \shorten{}      1000 &    39580 &     1.19    &     0.618   &     5.39   &  4.77    &  1.94  &  1.08  &  1.67    &   0.88   &  0.12    & L       &    2.08 &    1.86 \\
    39.75  & \shorten{}       999 &    39829 &     1.2     &     0.739   &     2.92   &  2.18    &  1.88  &  1.04  &  2.98    &   0.787  &  0.213   & L       &    2.05 &    1.88 \\
    40     & \shorten{}      1000 &    40078 &     1.21    &     0.745   &     2.62   &  1.87    &  1.99  &  1.07  &  3.11    &   0.749  &  0.251   & L       &    2.11 &    1.96 \\
    40.25  & \shorten{}       999 &    40332 &     1.36    &     1.01    &     5.17   &  4.16    &  1.56  &  1.02  &  1.41    &   0.917  &  0.0828  & L       &    1.86 &    1.71 \\
    40.5   & \shorten{}       999 &    40582 &     1.09    &     0.813   &     2.53   &  1.71    &  1.51  &  1.05  &  2.45    &   0.839  &  0.161   & L       &    1.83 &    1.74 \\
    40.75  & \shorten{}       999 &    40830 &     1.35    &     1.24    &     1.79   &  0.55    &  1.58  &  1.04  &  2.71    &   0.784  &  0.216   & L       &    1.87 &    1.8  \\
    41     & \shorten{}      1000 &    41082 &     1.08    &     0.637   &     5.66   &  5.02    &  1.84  &  1.1   &  1.58    &   0.911  &  0.0893  & L       &    2.03 &    1.81 \\
    48     & \shorten{}      1000 &    48095 &     0.92    &    -0.727   &     3.61   &  4.33    &  2.75  &  1.97  &  1.39    &   0.62   &  0.38    & L       &    2.43 &    2.39 \\
    50     & \shorten{}       999 &    50099 &     0.00501 &    -2.97    &     2.92   &  5.89    &  3.17  &  1.16  &  1.16    &   0.494  &  0.506   & R       &    2.57 &    2.24 \\
    52     & \shorten{}       998 &    52104 &    -0.424   &    -2.87    &     2.83   &  5.7     &  3.06  &  1.05  &  1.34    &   0.571  &  0.429   & L       &    2.54 &    2.22 \\
    54     & \shorten{}      1000 &    54108 &    -0.622   &    -2.54    &     3.27   &  5.81    &  2.99  &  1.09  &  1.38    &   0.67   &  0.33    & L       &    2.51 &    2.19 \\
    56     & \shorten{}       999 &    56112 &    -1.05    &    -2.3     &     2.75   &  5.04    &  2.54  &  1.15  &  1.71    &   0.753  &  0.237   & L       &    2.35 &    2.13 \\
    58     & \shorten{}       998 &    58116 &    -0.849   &    -1.61    &     3.33   &  4.94    &  2.14  &  1.11  &  1.5     &   0.847  &  0.153   & L       &    2.18 &    1.96 \\
    60     & \shorten{}       998 &    60122 &    -0.83    &    -0.991   &     2.39   &  3.38    &  1.21  &  0.951 &  1.38    &   0.952  &  0.0481  & L       &    1.61 &    1.52 \\
    60.125 & \shorten{}       999 &    60247 &     0.234   &    -0.554   &     4.06   &  4.61    &  2.25  &  1.3   &  1.93    &   0.829  &  0.171   & L       &    2.23 &    2.08 \\
    60.25  & \shorten{}       998 &    60372 &     0.121   &    -0.661   &     3.21   &  3.87    &  2.17  &  1.17  &  2.44    &   0.798  &  0.202   & L       &    2.19 &    2.02 \\
    60.375 & \shorten{}       998 &    60498 &    -0.042   &    -0.927   &     4.22   &  5.14    &  2.35  &  1.24  &  1.63    &   0.828  &  0.172   & L       &    2.27 &    2.07 \\
    60.5   & \shorten{}       999 &    60619 &    -0.862   &    -0.866   &    -0.862  &  0.00363 &  1.34  &  2.65  &  1.04    &   0.121  &  0.879   & R       &    1.71 &    1.66 \\
    60.625 & \shorten{}      1000 &    60745 &     0.232   &    -0.59    &     2.16   &  2.75    &  2.32  &  1.23  &  3.03    &   0.702  &  0.298   & L       &    2.26 &    2.13 \\
    60.75  & \shorten{}       999 &    60873 &     0.00858 &    -0.717   &     3.58   &  4.29    &  2.12  &  1.24  &  1.92    &   0.831  &  0.169   & L       &    2.17 &    2.03 \\
    60.875 & \shorten{}       999 &    60998 &     0.292   &    -0.372   &     2.76   &  3.14    &  2.01  &  1.05  &  2.67    &   0.788  &  0.212   & L       &    2.11 &    1.92 \\
    61     & \shorten{}       999 &    61121 &    -1.06    &    -1.16    &    -0.952  &  0.21    &  1.86  &  1.06  &  2.45    &   0.53   &  0.47    & L       &    2.04 &    2    \\
    61.5   & \shorten{}       998 &    61621 &    -0.943   &    -1.12    &    -0.875  &  0.235   &  1.82  &  2.97  &  1.09    &   0.278  &  0.722   & R       &    2.02 &    1.94 \\
    62     & \shorten{}      1000 &    62122 &    -0.663   &    -1.79    &    -0.228  &  1.56    &  1.83  &  2.72  &  1.05    &   0.279  &  0.721   & R       &    2.02 &    1.91 \\
    62.5   & \shorten{}       999 &    62623 &    -0.279   &    -1.93    &     0.119  &  2.05    &  1.8   &  2.91  &  1.09    &   0.194  &  0.806   & R       &    2.01 &    1.87 \\
    63     & \shorten{}       998 &    63125 &    -0.0285  &    -1.37    &     0.495  &  1.87    &  1.88  &  2.65  &  1.1     &   0.28   &  0.72    & R       &    2.05 &    1.95 \\
    63.5   & \shorten{}       998 &    63626 &    -0.206   &    -1.95    &     0.635  &  2.59    &  2.14  &  2.66  &  1.09    &   0.326  &  0.674   & R       &    2.18 &    2.04 \\
    64     & \shorten{}       999 &    64128 &    -0.0947  &    -0.978   &     1      &  1.98    &  2.41  &  2.77  &  1.17    &   0.553  &  0.447   & L       &    2.3  &    2.25 \\
    65     & \shorten{}       998 &    65129 &     0.0711  &    -2.09    &     1.58   &  3.66    &  2.7   &  2.91  &  0.994   &   0.41   &  0.59    & R       &    2.41 &    2.21 \\
    66     & \shorten{}       999 &    66131 &     0.175   &    -2.08    &     1.9    &  3.99    &  2.87  &  2.94  &  1.01    &   0.434  &  0.566   & R       &    2.47 &    2.28 \\
   \hline
   \end{tabular}
   }
\end{table}

\begin{table}
\caption{\textsf{INC67} to \textsf{INC108}~\label{tab:fitting3}}
\centering
\resizebox{1\textwidth}{!}{
\begin{tabular}{c|c|c|c|c|c|c|c|c|c|c|c|c|c|c}
\hline
\rowcolor[HTML]{E0E0E0}
       \textbf{\textsf{INC}} & \shorten{}  \textbf{Number} &      \textbf{Min} &        \textbf{Mean} &       \textbf{Mean1} &      \textbf{Mean2} &    \textbf{M2-M1} &     \textbf{SD} &    \textbf{SD1} &      \textbf{SD2} &   \textbf{Scale1} &   \textbf{Scale2} & \shorten{}\textbf{Higher}   &   \textbf{DiscN} &   \textbf{DiscB} \\
\rowcolor[HTML]{E0E0E0}
&     \shorten{}  \textbf{of Samples} &   &       &      &    &   &   &   &   &   & &  &  & \\

\hline
    67     & \shorten{}       998 &    67133 &    -0.0206  &    -3.94    &     1.87   &  5.81    &  3     &  1.3   &  1.25    &   0.325  &  0.675   & R       &    2.52 &    2.25 \\
    68     & \shorten{}      1000 &    68135 &    -0.2     &    -3.53    &     1.99   &  5.52    &  3.03  &  1.49  &  1.3     &   0.396  &  0.604   & R       &    2.53 &    2.34 \\
    69     & \shorten{}       999 &    69137 &    -0.225   &    -3.54    &     2.13   &  5.67    &  3.09  &  1.26  &  1.34    &   0.415  &  0.585   & R       &    2.55 &    2.32 \\
    70     & \shorten{}       999 &    70140 &    -0.029   &    -3.12    &     2.68   &  5.8     &  3.23  &  1.39  &  1.49    &   0.467  &  0.533   & R       &    2.59 &    2.42 \\
    71     & \shorten{}       998 &    71144 &     0.93    &    -1.83    &     3.96   &  5.79    &  3.14  &  1.21  &  1.23    &   0.524  &  0.476   & L       &    2.56 &    2.28 \\
    72     & \shorten{}       999 &    72144 &     1.75    &    -0.93    &     4.62   &  5.55    &  3.17  &  1.45  &  1.61    &   0.517  &  0.483   & L       &    2.57 &    2.45 \\
    74     & \shorten{}       999 &    74148 &    -0.123   &    -1.82    &     3.46   &  5.28    &  2.89  &  1.49  &  1.49    &   0.679  &  0.321   & L       &    2.48 &    2.35 \\
    76     & \shorten{}       997 &    76154 &     0.971   &    -0.197   &     5.22   &  5.41    &  2.66  &  1.5   &  1.28    &   0.784  &  0.216   & L       &    2.4  &    2.26 \\
    78     & \shorten{}       999 &    78159 &    -0.227   &    -0.903   &     3.43   &  4.34    &  2.13  &  1.33  &  1.93    &   0.844  &  0.156   & L       &    2.18 &    2.06 \\
    78.25  & \shorten{}       998 &    78410 &    -0.0394  &    -0.695   &     4.01   &  4.7     &  2.11  &  1.24  &  1.85    &   0.86   &  0.14    & L       &    2.17 &    2.01 \\
    78.5   & \shorten{}       998 &    78660 &    -0.219   &    -0.846   &     3.85   &  4.69    &  2.05  &  1.19  &  1.75    &   0.866  &  0.134   & L       &    2.14 &    1.96 \\
    78.75  & \shorten{}       998 &    78908 &    -0.272   &    -0.896   &     0.723  &  1.62    &  2.25  &  1.28  &  2.97    &   0.615  &  0.385   & L       &    2.23 &    2.16 \\
    79     & \shorten{}       999 &    79159 &    -0.295   &    -0.662   &     0.621  &  1.28    &  2.05  &  1.23  &  3.13    &   0.714  &  0.286   & L       &    2.14 &    2.05 \\    
    79.25  & \shorten{}       999 &    79409 &    -0.109   &    -0.516   &     0.863  &  1.38    &  2.03  &  1.13  &  3.1     &   0.704  &  0.296   & L       &    2.13 &    2.02 \\
    79.5   & \shorten{}       999 &    79659 &    -0.254   &    -0.779   &     0.355  &  1.13    &  2.36  &  1.41  &  3.01    &   0.538  &  0.462   & L       &    2.28 &    2.24 \\
    79.75  & \shorten{}       998 &    79914 &     1.13    &     0.525   &     5.38   &  4.86    &  2.1   &  1.33  &  1.51    &   0.876  &  0.124   & L       &    2.16 &    2.03 \\
    80     & \shorten{}       998 &    80163 &     2.8     &     1.07    &     3.62   &  2.55    &  2.27  &  3.07  &  1.02    &   0.321  &  0.679   & R       &    2.24 &    2.06 \\
    80.25  & \shorten{}       999 &    80414 &     0.975   &    -0.222   &     4.77   &  4.99    &  2.68  &  1.46  &  2.04    &   0.76   &  0.23    & L       &    2.4  &    2.28 \\
    80.5   & \shorten{}       999 &    80665 &     1.48    &     0.399   &     5.57   &  5.17    &  2.57  &  1.41  &  1.67    &   0.79   &  0.21    & L       &    2.36 &    2.22 \\
    80.75  & \shorten{}       998 &    80916 &     1.88    &     0.772   &     5.66   &  4.89    &  2.54  &  1.3   &  2.07    &   0.773  &  0.227   & L       &    2.35 &    2.19 \\
    81     & \shorten{}       999 &    81166 &     1.88    &     0.952   &     6.02   &  5.07    &  2.46  &  1.41  &  1.74    &   0.817  &  0.183   & L       &    2.32 &    2.19 \\
    81.25  & \shorten{}      1000 &    81416 &     2.05    &     1.33    &     3.28   &  1.96    &  2.51  &  1.42  &  3.33    &   0.629  &  0.371   & L       &    2.34 &    2.26 \\
    81.5   & \shorten{}       998 &    81665 &     1.77    &     0.837   &     3.79   &  2.96    &  2.42  &  1.47  &  2.8     &   0.683  &  0.317   & L       &    2.3  &    2.22 \\
    81.75  & \shorten{}       997 &    81919 &     1.88    &     1.37    &     6.35   &  4.98    &  2.11  &  1.45  &  1.68    &   0.898  &  0.102   & L       &    2.16 &    2.06 \\
    82     & \shorten{}       997 &    82165 &    -0.379   &    -1.75    &     0.23   &  1.98    &  1.96  &  2.62  &  1.14    &   0.308  &  0.692   & R       &    2.09 &    2    \\
    84     & \shorten{}      1000 &    84166 &    -0.59    &    -1.8     &     0.905  &  2.71    &  2.77  &  3.07  &  1.21    &   0.552  &  0.448   & L       &    2.44 &    2.36 \\
    86     & \shorten{}       998 &    86172 &    -0.775   &    -4.96    &     0.883  &  5.84    &  3.03  &  1.44  &  1.52    &   0.284  &  0.716   & R       &    2.53 &    2.36 \\
    86.25  & \shorten{}       999 &    86424 &     1.58    &     0.909   &     2.14   &  1.23    &  2.24  &  2.94  &  1.17    &   0.453  &  0.547   & R       &    2.23 &    2.16 \\
    86.5   & \shorten{}       997 &    86674 &     1.67    &     1       &     2.27   &  1.26    &  2.4   &  3.01  &  1.43    &   0.47   &  0.53    & R       &    2.29 &    2.26 \\
    86.75  & \shorten{}       998 &    86926 &     1.46    &     0.583   &     2.1    &  1.51    &  2.39  &  3.11  &  1.37    &   0.419  &  0.581   & R       &    2.29 &    2.24 \\
    87     & \shorten{}       997 &    87176 &     1.25    &    -0.0487  &     2.37   &  2.42    &  2.57  &  3.09  &  1.15    &   0.462  &  0.538   & R       &    2.36 &    2.26 \\
    87.25  & \shorten{}       998 &    87427 &     1.73    &     0.601   &     2.65   &  2.05    &  2.54  &  3.11  &  1.38    &   0.452  &  0.548   & R       &    2.35 &    2.29 \\
    87.5   & \shorten{}       998 &    87676 &     1.4     &    -0.265   &     2.67   &  2.94    &  2.81  &  3.34  &  1.26    &   0.432  &  0.568   & R       &    2.45 &    2.33 \\
    87.75  & \shorten{}       998 &    87927 &     1.53    &     0.297   &     2.68   &  2.38    &  2.72  &  3.32  &  1.12    &   0.484  &  0.516   & R       &    2.42 &    2.31 \\
    88     & \shorten{}       998 &    88177 &     1.06    &    -1.97    &     2.99   &  4.96    &  2.91  &  1.47  &  1.7     &   0.389  &  0.611   & R       &    2.48 &    2.42 \\
    92     & \shorten{}       998 &    92185 &    -1.26    &    -3.3     &     1.9    &  5.2     &  3.02  &  1.57  &  1.73    &   0.607  &  0.393   & L       &    2.52 &    2.44 \\
    92.5   & \shorten{}       998 &    92688 &     1.65    &    -1.69    &     3.96   &  5.65    &  3.21  &  1.55  &  1.65    &   0.408  &  0.592   & R       &    2.58 &    2.47 \\
    93     & \shorten{}       998 &    93188 &     1.27    &    -1.92    &     3.65   &  5.57    &  3.33  &  1.89  &  1.86    &   0.428  &  0.572   & R       &    2.62 &    2.56 \\
    93.5   & \shorten{}       998 &    93689 &     1.06    &    -1.93    &     3.74   &  5.67    &  3.27  &  1.61  &  1.68    &   0.473  &  0.527   & R       &    2.6  &    2.5  \\
    94     & \shorten{}       998 &    94192 &     1.58    &    -1.52    &     4.27   &  5.78    &  3.39  &  1.45  &  2.01    &   0.465  &  0.535   & R       &    2.64 &    2.54 \\
    94.5   & \shorten{}       999 &    94692 &     1.33    &     1.3     &    13.8    & 12.5     &  3.43  &  3.39  &  0.722   &   0.998  &  0.00212 & L       &    2.65 &    2.65 \\
    95     & \shorten{}       997 &    95193 &     1.38    &    -1.53    &     4.27   &  5.8     &  3.38  &  1.57  &  1.86    &   0.499  &  0.501   & R       &    2.63 &    2.53 \\
    95.5   & \shorten{}       998 &    95696 &     2.43    &    -0.322   &     5.18   &  5.5     &  3.42  &  1.57  &  2.41    &   0.5    &  0.5     & R       &    2.65 &    2.57 \\
    96     & \shorten{}       998 &    96197 &     3.57    &     3.49    &     3.72   &  0.228   &  2.06  &  1.36  &  2.97    &   0.657  &  0.343   & L       &    2.14 &    2.1  \\
    97     & \shorten{}       998 &    97197 &     0.754   &    -0.463   &     4.78   &  5.24    &  2.97  &  2.02  &  1.82    &   0.768  &  0.232   & L       &    2.51 &    2.47 \\
    98     & \shorten{}       996 &    98200 &     1.17    &    -0.23    &     1.93   &  2.16    &  2.85  &  1.52  &  3.1     &   0.35   &  0.65    & R       &    2.46 &    2.44 \\
    99     & \shorten{}       999 &    99201 &     0.553   &    -0.323   &     4.28   &  4.6     &  2.61  &  1.89  &  1.86    &   0.809  &  0.191   & L       &    2.38 &    2.35 \\
    100     & \shorten{}       999 &   100202 &    -0.923   &    -1.08    &    -0.0679 &  1.01    &  2.39  &  1.9   &  4.08    &   0.849  &  0.151   & L       &    2.29 &    2.25 \\
    101     & \shorten{}       998 &   101206 &     1.41    &     0.984   &     2.69   &  1.71    &  2.14  & 1.43  &  3.16    &   0.75   &  0.25    & L       &    2.18 &    2.11 \\
     102     & \shorten{}       999 &   102208 &     1.71    &     1.12    &     2.14   &  1.02    &  2.17  & 2.93  &  1.21    &   0.424  &  0.576   & R       &    2.2  &    2.14 \\
    103     & \shorten{}       997 &   103208 &     0.824   &    -0.0863  &     1.51   &  1.59    &  2.3   & 2.94  &  1.29    &   0.429  &  0.571   & R       &    2.25 &    2.19 \\
    104     & \shorten{}       998 &   104211 &     0.881   &    -0.893   &     1.95   &  2.84    &  2.46  & 2.84  &  1.35    &   0.376  &  0.624   & R       &    2.32 &    2.24 \\
    108     & \shorten{}       999 &   108216 &    -0.555   &    -3.16    &     1.69   &  4.86    &  3.12  & 1.95  &  1.96    &   0.463  &  0.537   & R       &    2.56 &    2.53 \\
  \hline
   \end{tabular}
   }
\end{table}

\begin{table}
\caption{\textsf{INC112} to \textsf{INC16384}~\label{tab:fitting4}}
\centering
\resizebox{1\textwidth}{!}{
\begin{tabular}{c|c|c|c|c|c|c|c|c|c|c|c|c|c|c}
\hline
\rowcolor[HTML]{E0E0E0}
       \textbf{\textsf{INC}} & \shorten{}  \textbf{Number} &      \textbf{Min} &        \textbf{Mean} &       \textbf{Mean1} &      \textbf{Mean2} &    \textbf{M2-M1} &     \textbf{SD} &    \textbf{SD1} &      \textbf{SD2} &   \textbf{Scale1} &   \textbf{Scale2} & \shorten{}\textbf{Higher}   &   \textbf{DiscN} &   \textbf{DiscB} \\
\rowcolor[HTML]{E0E0E0}
&     \shorten{}  \textbf{of Samples} &   &       &      &    &   &   &   &   &   & &  &  & \\

\hline
     112     & \shorten{}       998 &   112228 &     1.23    &    -1.34    &     3.44   &  4.78    &  3.25  & 1.94  &  2.41    &   0.464  &  0.536   & R       &    2.6  &    2.58 \\
   118     & \shorten{}       999 &   118241 &     0.38    &    -2.4     &     3.43   &  5.84    &  3.54  & 1.57  &  2.41    &   0.523  &  0.477   & L       &    2.68 &    2.59 \\
    119     & \shorten{}       998 &   119241 &     0.28    &    -1.46    &     2.22   &  3.68    &  3.09  &  2.34  &  2.63    &   0.527  &  0.473   & L       &    2.55 &    2.54 \\
    119.25  & \shorten{}       997 &   119495 &     1.76    &     0.0134  &     5.17   &  5.16    &  3.1   &  1.75  &  2.15    &   0.661  &  0.339   & L       &    2.55 &    2.49 \\
    119.5   & \shorten{}       999 &   119745 &     1.88    &     0.302   &     5.65   &  5.35    &  3.12  &  1.82  &  2.23    &   0.704  &  0.296   & L       &    2.56 &    2.49 \\
    119.75  & \shorten{}       998 &   119997 &     1.71    &     0.0729  &     4.07   &  4       &  2.94  &  1.64  &  2.79    &   0.591  &  0.409   & L       &    2.5  &    2.44 \\
    120     & \shorten{}       999 &   120246 &     0.916   &     0.276   &     2.18   &  1.9     &  2.45  &  1.38  &  3.43    &   0.665  &  0.335   & L       &    2.32 &    2.23 \\
    120.25  & \shorten{}       999 &   120497 &     1.93    &     0.549   &     3.21   &  2.66    &  2.93  &  1.79  &  3.18    &   0.479  &  0.521   & R       &    2.49 &    2.46 \\
    120.5   & \shorten{}       997 &   120748 &     1.98    &     0.532   &     4.93   &  4.4     &  2.84  &  1.84  &  2.14    &   0.67   &  0.33    & L       &    2.46 &    2.43 \\
    120.75  & \shorten{}       998 &   120998 &     1.86    &     0.886   &     4.74   &  3.86    &  2.85  &  2.13  &  2.76    &   0.748  &  0.252   & L       &    2.47 &    2.44 \\
   121     & \shorten{}      999 &   121248 &     0.532   &    -1.26    &     2.88   &  4.14    &  3.08  &  1.78  &  2.82    &   0.566  &  0.434   & L       &    2.54 &    2.5  \\
   123     & \shorten{}       997 &   123251 &     0.376   &    -1.04    &     1.8    &  2.84    &  2.84  &  1.47  &  3.15    &   0.5    &  0.5     & L       &    2.46 &    2.4  \\
   128     & \shorten{}       298 &   128266 &     1.54    &    -2.48    &     3.01   &  5.49    &  3.19  &  1.5   &  2.23    &   0.268  &  0.732   & R       &    2.58 &    2.53 \\
   160     & \shorten{}       998 &   160329 &     1.25    &    -0.664   &     3.5    &  4.16    &  3.41  &  2.29  &  3.12    &   0.541  &  0.459   & L       &    2.65 &    2.63 \\
   192     & \shorten{}       999 &   192395 &     1.75    &     1.37    &     5.93   &  4.56    &  4.11  &  3.83  &  4.7     &   0.916  &  0.0835  & L       &    2.83 &    2.83 \\
   224     & \shorten{}       998 &   224460 &     1.45    &     0.302   &     1.84   &  1.54    &  3.73  &  1.62  &  4.14    &   0.252  &  0.748   & R       &    2.74 &    2.72 \\
   256     & \shorten{}       299 &   256535 &     1.96    &     1.54    &    10.4    &  8.85    &  3.99  &  3.6   &  0.00195 &   0.953  &  0.047   & L       &    2.8  &    2.54 \\
   512     & \shorten{}       299 &   513079 &     1.94    &     1.36    &    12.2    & 10.8     &  4.85  &  4.28  &  1.37    &   0.947  &  0.0534  & L       &    3    &    2.97 \\
   1024     & \shorten{}       300 &  1026153 &    -7.03    &    -7.5     &    14.5    & 22       &  7.45  &  6.77  &  3.13    &   0.979  &  0.0214  & L       &    3.43 &    3.4  \\
   2048     & \shorten{}       299 &  2052247 &   -20.3     &   -24.1     &    -4.18   & 20       & 11.8   &  9     &  7.67    &   0.81   &  0.19    & L       &    3.88 &    3.86 \\
  4096     & \shorten{}       298 &  4103969 &   -26.3     &   -50.8     &   -22.1    & 28.7     & 18.5   & 11.5   & 16.1     &   0.146  &  0.854   & R       &    4.34 &    4.33 \\
  8192     & \shorten{}       300 &  8209021 &  -109       &  -149       &  -104      & 45.2     & 24.7   & 14.8   & 20.6     &   0.116  &  0.884   & R       &    4.63 &    4.61 \\
 16384     & \shorten{}       126 & 16416267 & -2060       & -2100       & -2040      & 53.8     & 33.5   & 22.8   & 19.4     &   0.378  &  0.622   & R       &    4.93 &    4.88 \\
    \hline
   \end{tabular}
   }
\end{table}

\subsection{Fine-grained measurement\label{sec:fine_grained_measurement}} 
The irregularly spaced \textsf{INC} numbers in the first column of Tables~\ref{tab:fitting1}--\ref{tab:fitting4} require comment.  As was explained in Section~\ref{sec:data_analysis_protocol}, the initial investigation increased the \textsf{INC} numbers geometrically from 1 (thus \textsf{INC1}, \textsf{INC2}, \textsf{INC4}, \textsf{INC8}, etc.). But to explore the dependence of the fitted runtime distributions in \textsf{INC} number, many linearly spaced \textsf{INC} numbers (e.g., which cover the range \textsf{INC1}--\textsf{INC30} with an increment of unity) were manually added.  It was then realized that the characteristics of the fitted distributions, such as the extent to which one mode dominates over the other (which is specified by $Scale1$ and $Scale2=1.0-Scale1$), varied remarkably rapidly, though repeatably, as the \textsf{INC} number is varied.  This motivated further refinement and further discoveries.

An example is the following.  As one sees in Table~\ref{tab:fitting1}, between \textsf{INC20.125} and \textsf{INC20.25}, $Scale1$ increases abruptly from 0.147 to 0.925.  For all \textsf{INC} numbers, the dominance of the left or right mode (i.e., $L$ or $R$) is indicated in the ``Higher" column.  The sensitivity of the shape of the fitted binormal distributions to variations in task length, i.e., the \textsf{INC} number, clearly requires further study.

\begin{figure}
\centering
	\subfigure[3D histograms of PT between \textsf{INC20} and \textsf{INC21}]{
		\includegraphics[scale=0.35]{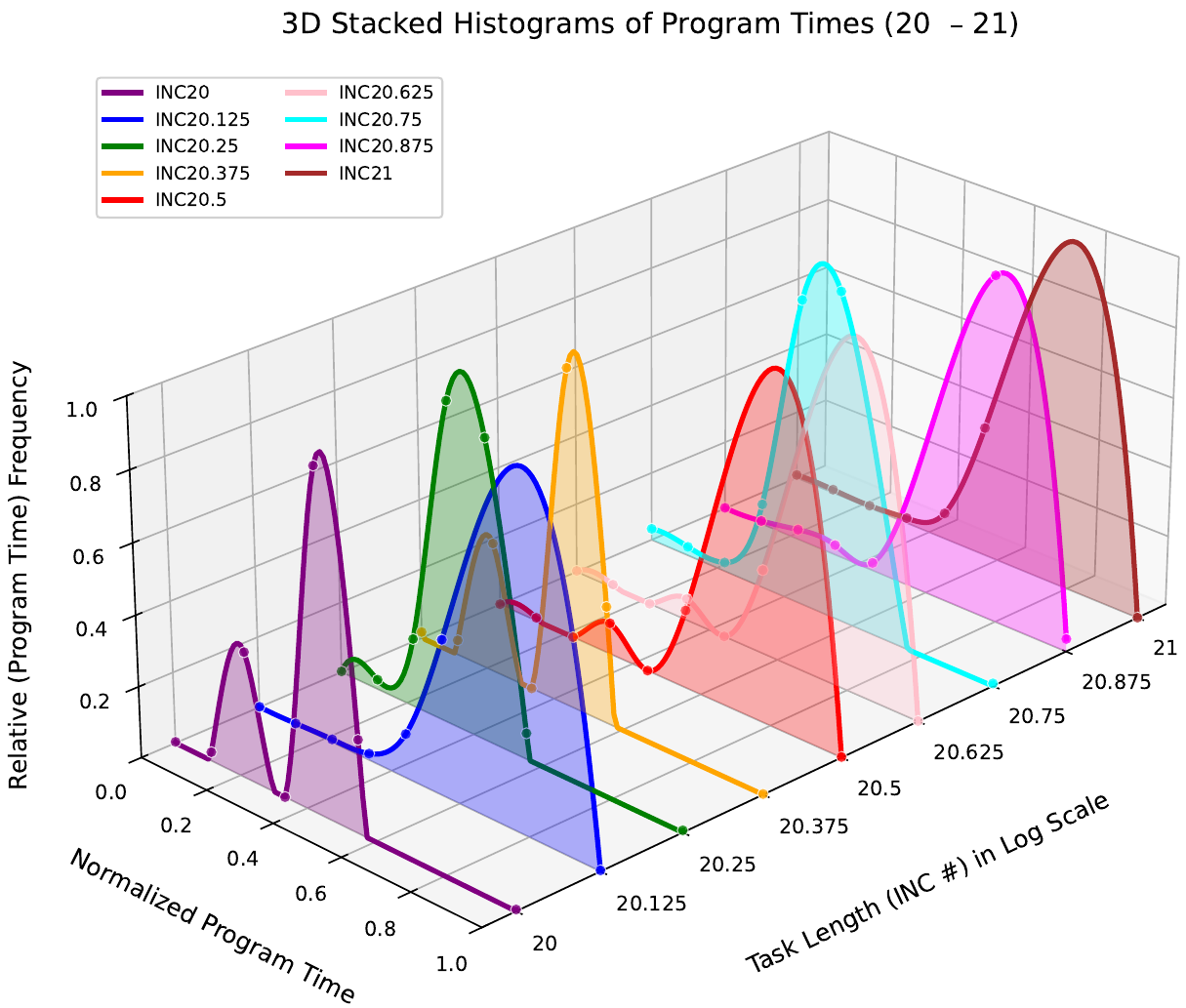}
		\label{fig:hist3d_inc20_21}
	}
	\subfigure[3D histograms of PT between \textsf{INC60} and \textsf{INC61}]{
		\includegraphics[scale=0.35]{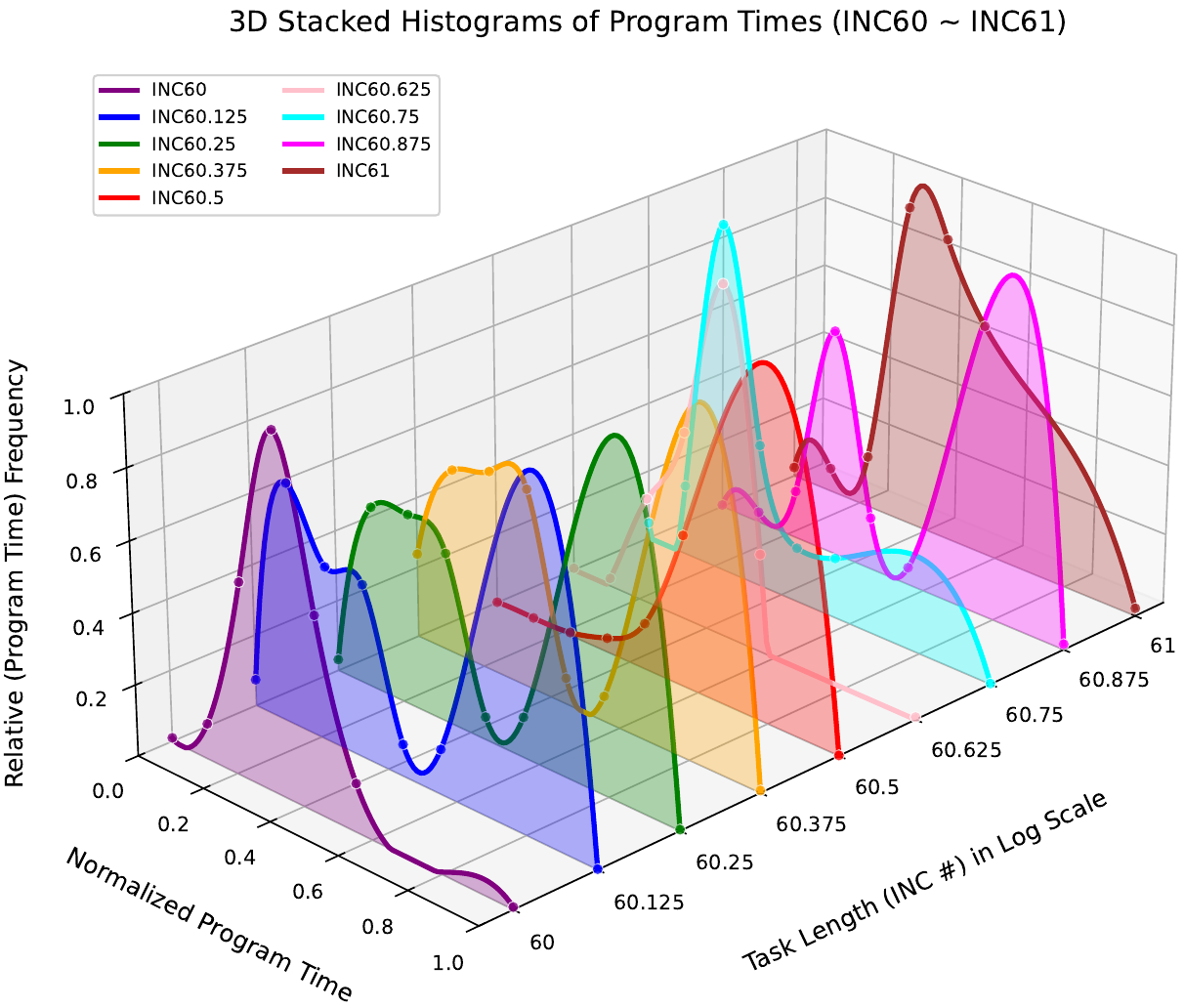}
		\label{fig:hist3d_inc60_61}
	}
    \caption{Examples of 3D histograms on several fine-grained \textsf{INC} programs~\label{fig:hist3d_inc20_60}}
\end{figure}

\begin{figure}
\centering
	\subfigure[Per-execution PT on \textsf{INC60}]{
		\includegraphics[scale=0.22]{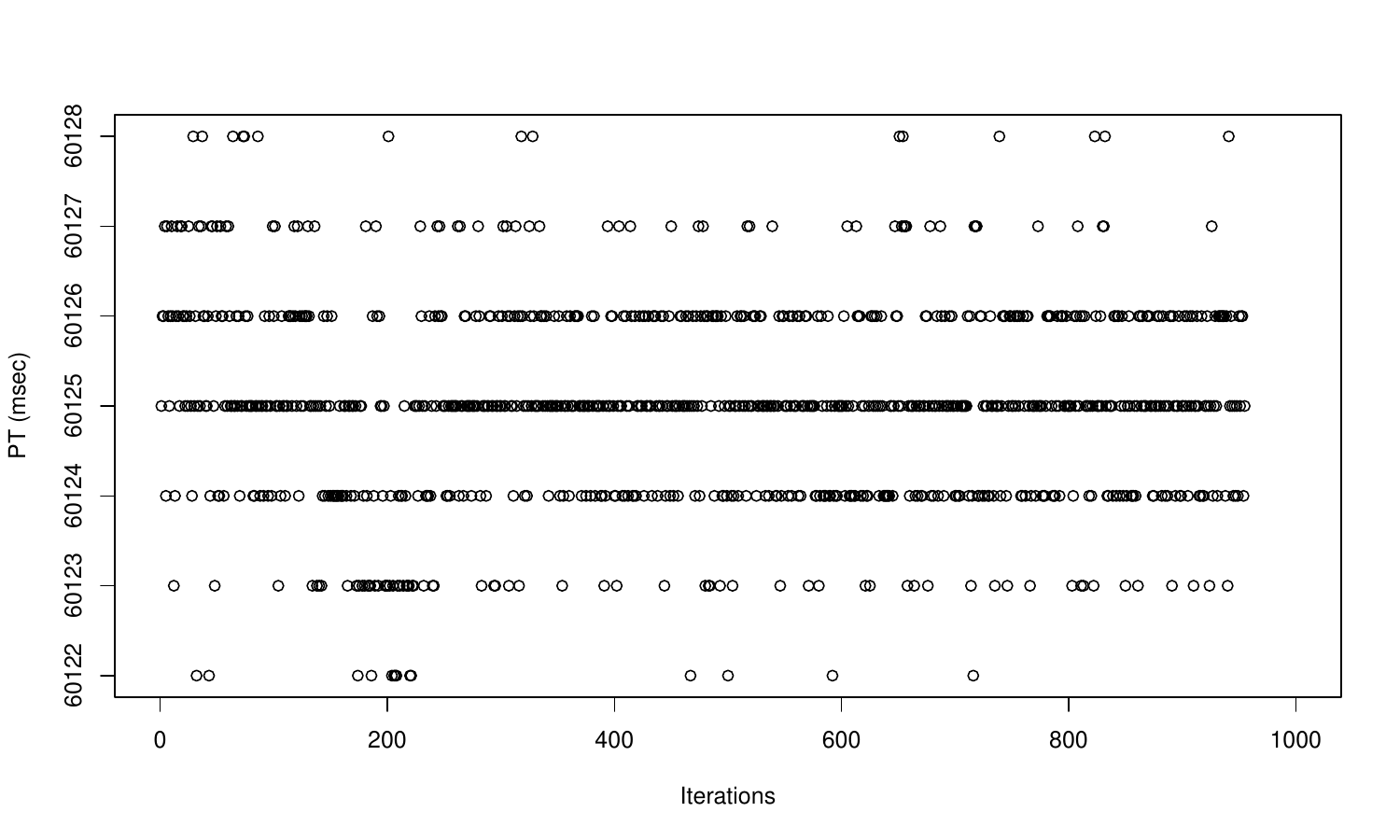}
		\label{fig:inc_60_pt_all}
	}
    \subfigure[Per-execution PT on \textsf{INC60.125}]{
		\includegraphics[scale=0.22]{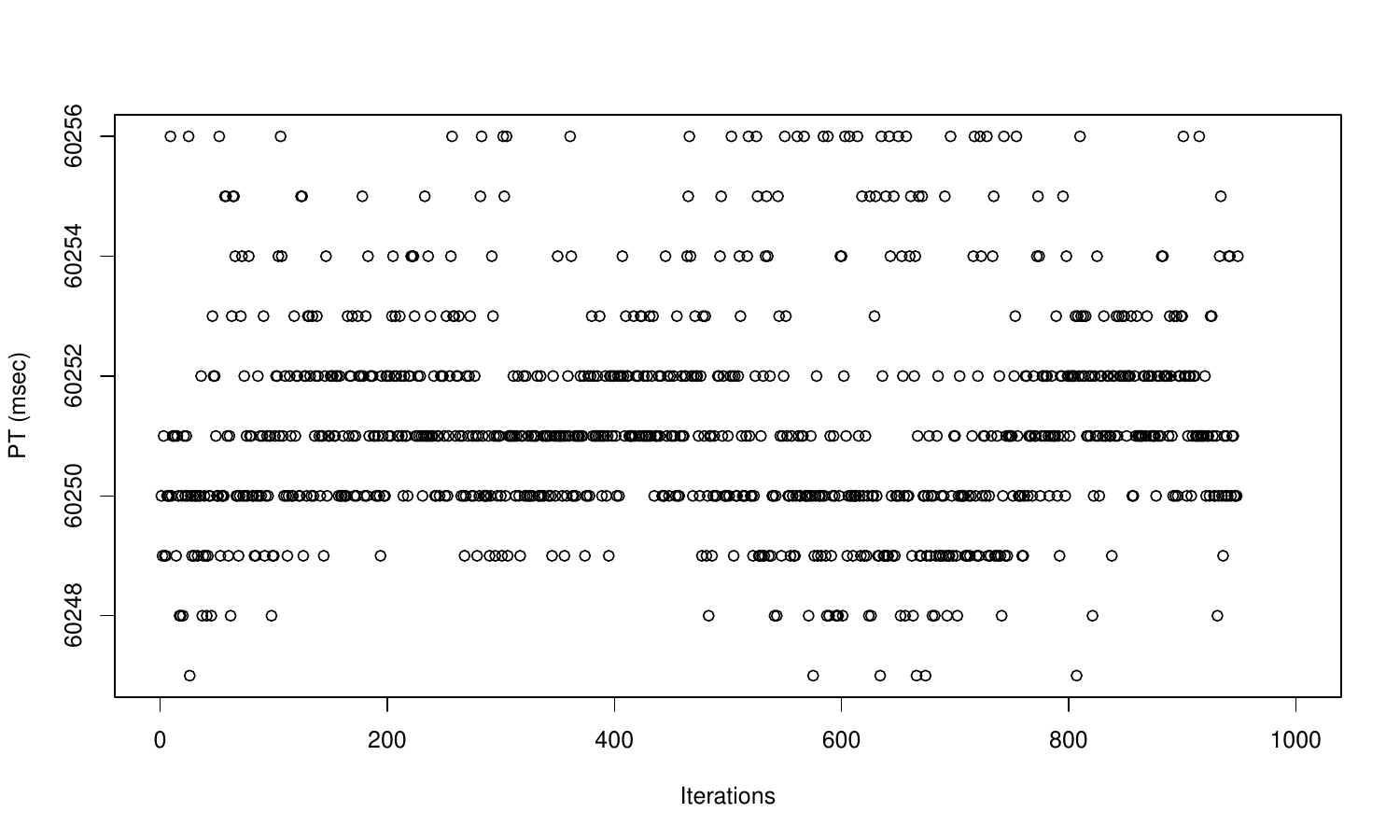}
		\label{fig:inc_60_125_pt_all}
	}
    \subfigure[Per-execution PT on \textsf{INC60.25}]{
		\includegraphics[scale=0.22]{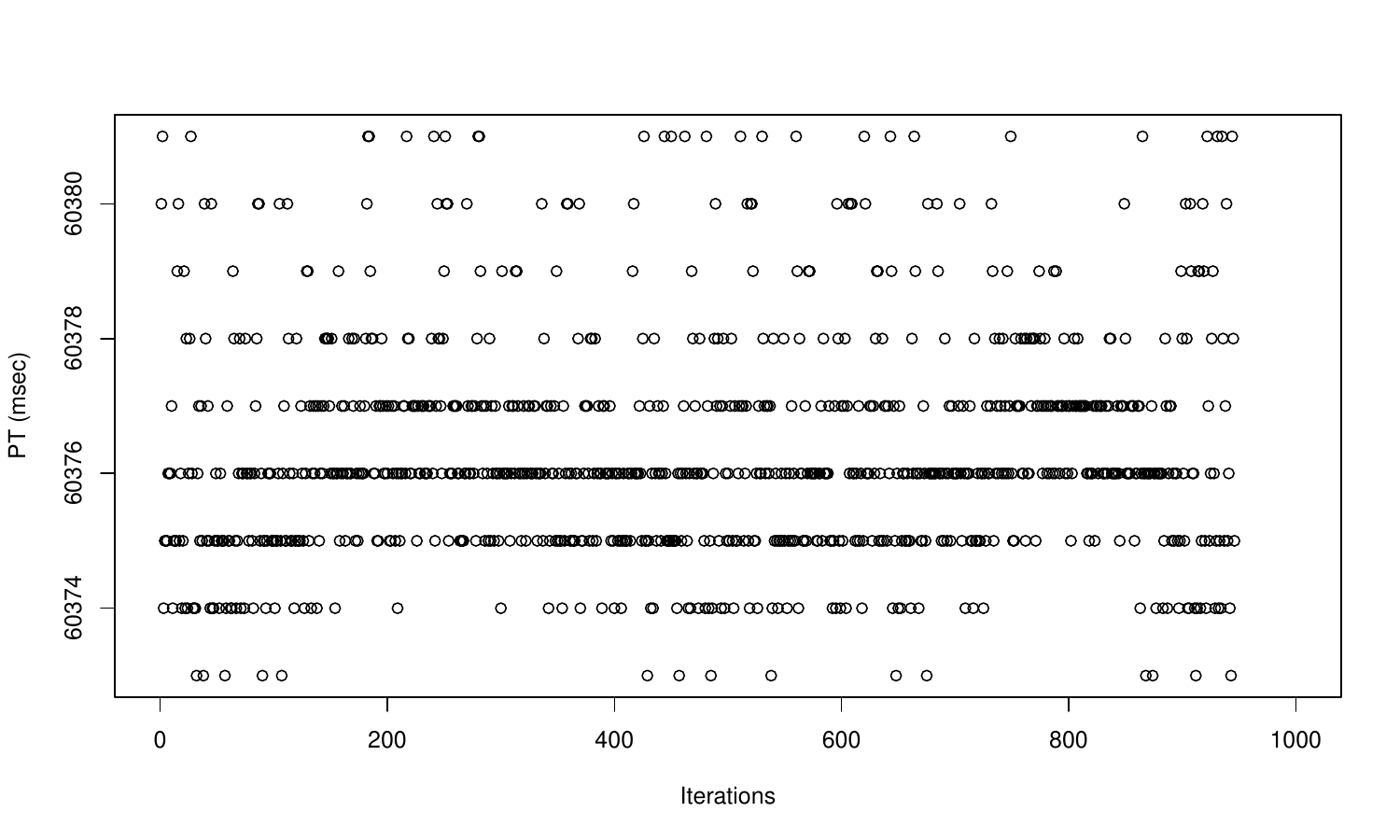}
		\label{fig:inc_60_25_pt_all}
	}
    \subfigure[Per-execution PT on \textsf{INC60.5}]{
		\includegraphics[scale=0.22]{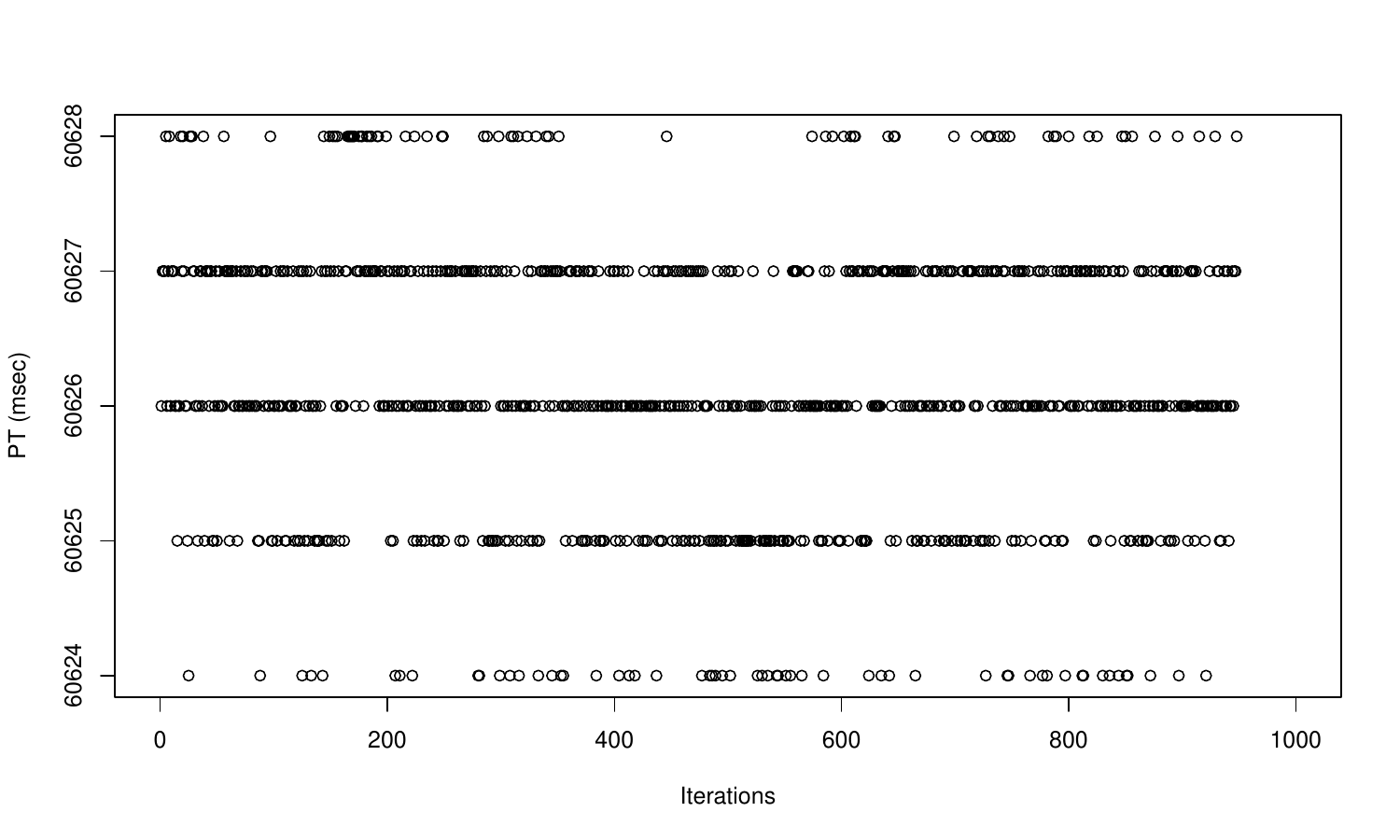}
		\label{fig:inc_60_5_pt_all}
	}
	  \subfigure[Per-execution PT on \textsf{INC60.625}]{
		\includegraphics[scale=0.22]{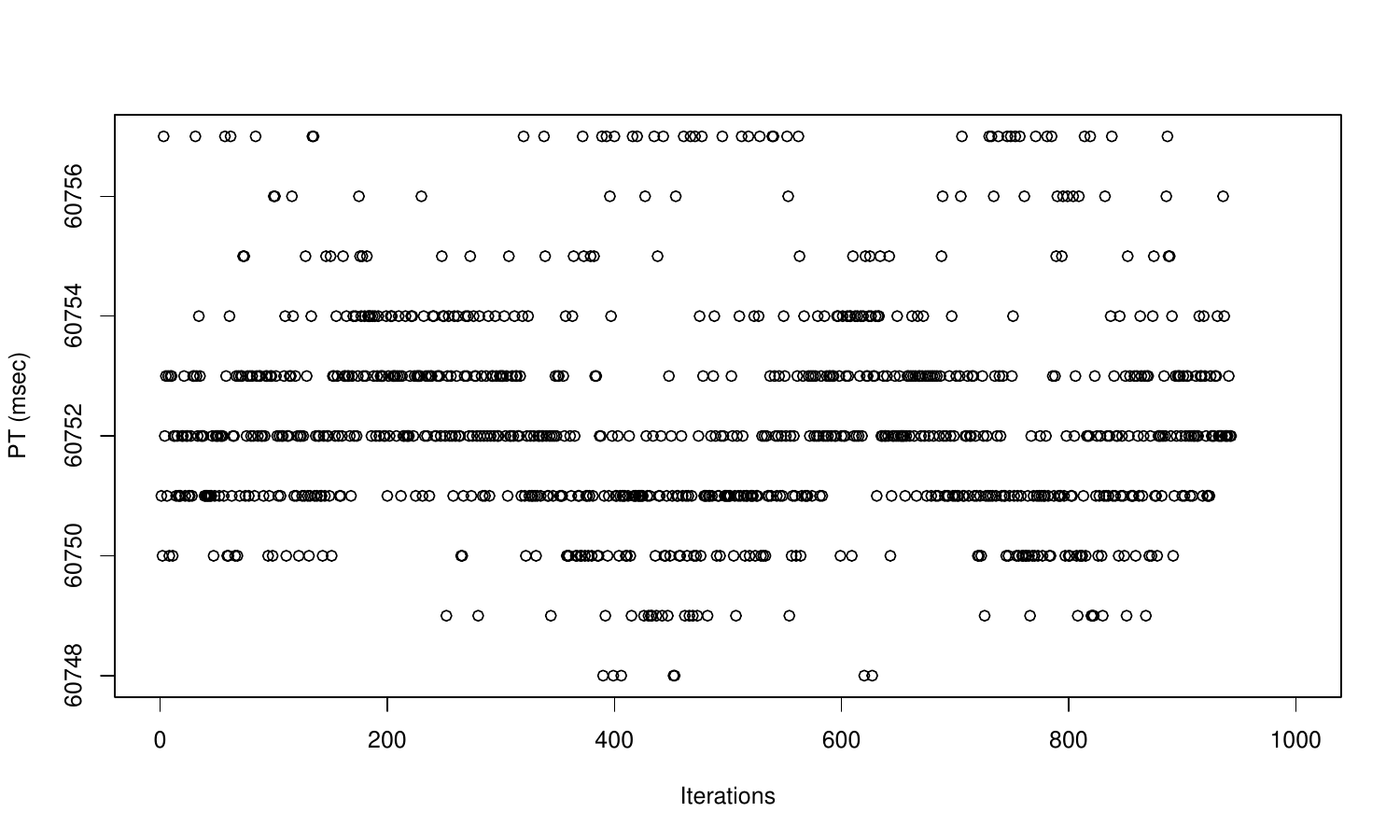}
		\label{fig:inc_60_625_pt_all}
	}
    \subfigure[Per-execution PT on \textsf{INC60.75}]{
		\includegraphics[scale=0.22]{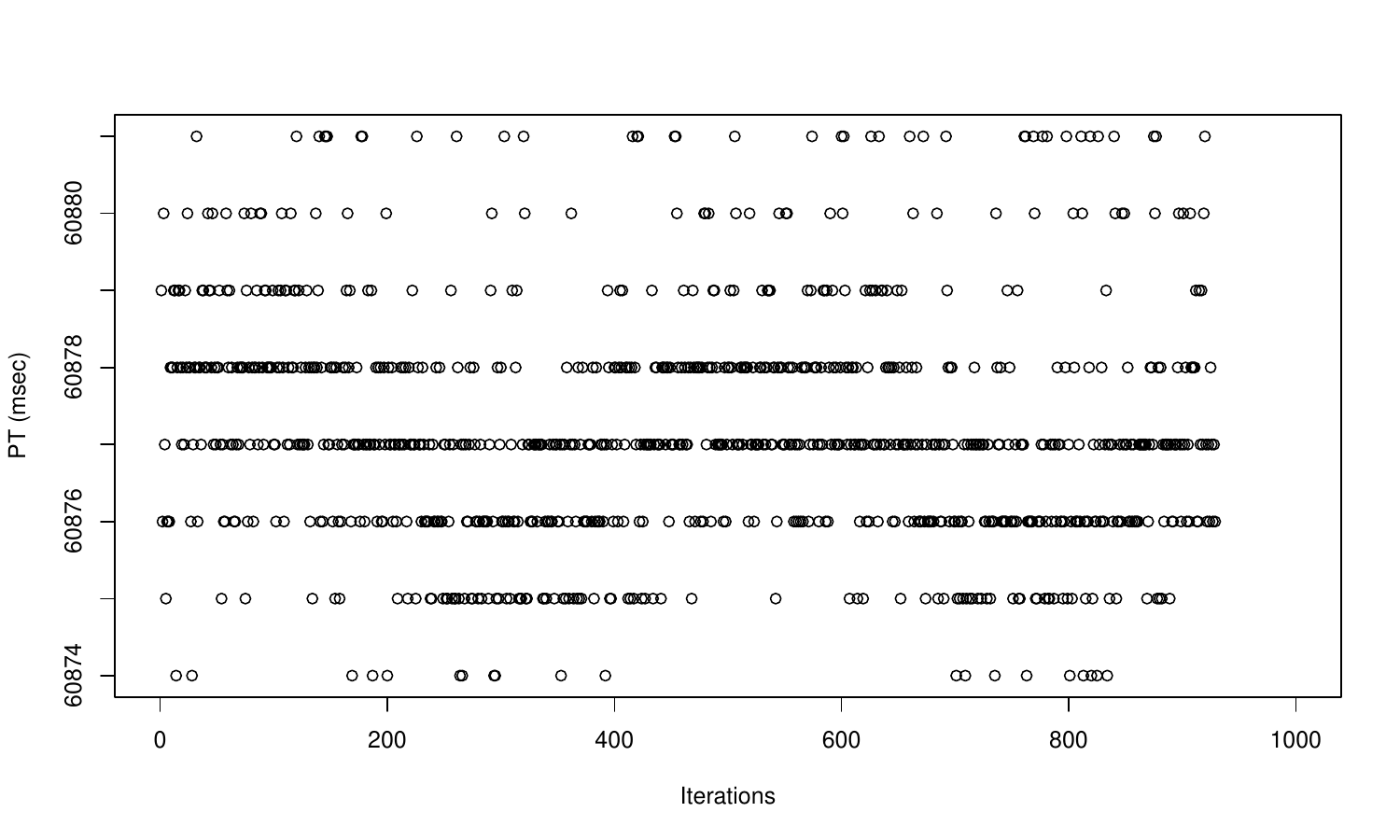}
		\label{fig:inc_60_75_pt_all}
	}
    \subfigure[Per-execution PT on \textsf{INC60.875}]{
		\includegraphics[scale=0.22]{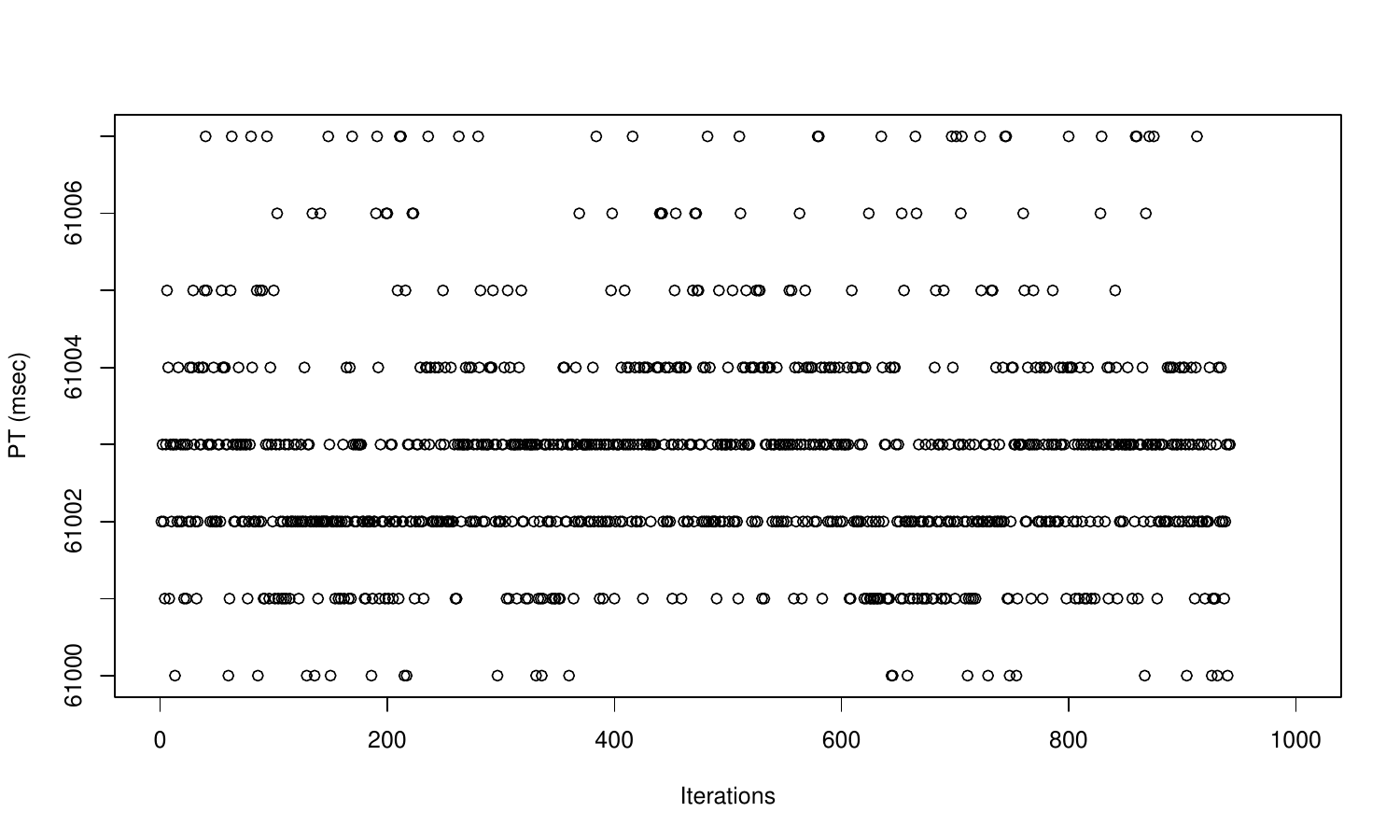}
		\label{fig:inc_60_875_pt_all}
	}
    \subfigure[Per-execution PT on \textsf{INC61}]{
		\includegraphics[scale=0.22]{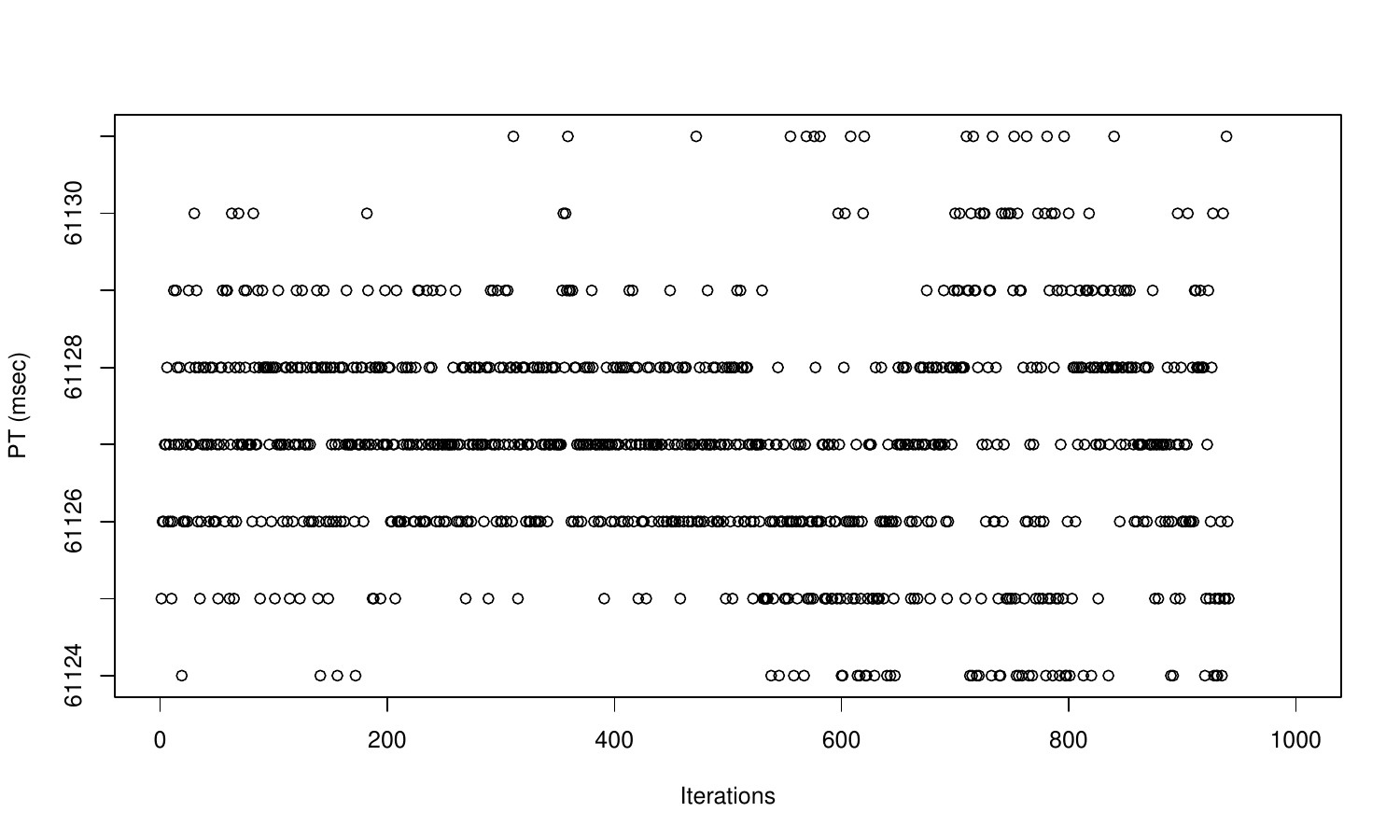}
		\label{fig:inc_61_pt_all}
	}
    \caption{Per-execution PT on \textsf{INC60}--\textsf{INC61}~\label{fig:inc_fg_collection}}
\end{figure}

Along this line, stacked histograms of runtime distributions in the ranges \textsf{INC20}--\textsf{INC21} and \textsf{INC60}--\textsf{INC61} are displayed in Figure~\ref{fig:hist3d_inc20_60}. (The latter range is another that was investigated at a fine granularity.)  Also, per-execution PT values for eight \textsf{INC} numbers in the \textsf{INC60}--\textsf{INC61} range are displayed in Figure~\ref{fig:inc_fg_collection}, over 1000 successive executions.  As one progresses from Figure~\ref{fig:inc_60_pt_all} to Figure~\ref{fig:inc_61_pt_all}, more than one shift in qualitative behavior seems to occur.

\section{Discussion: potential sources of non-determinism in runtimes\label{sec:discussion}} 
We now discuss what sources of non-determinism potentially affect runtimes.

\subsection{Possible factors causing varying runtimes} 
\begin{figure*}
	\centering
    \includegraphics[scale=0.62]
    {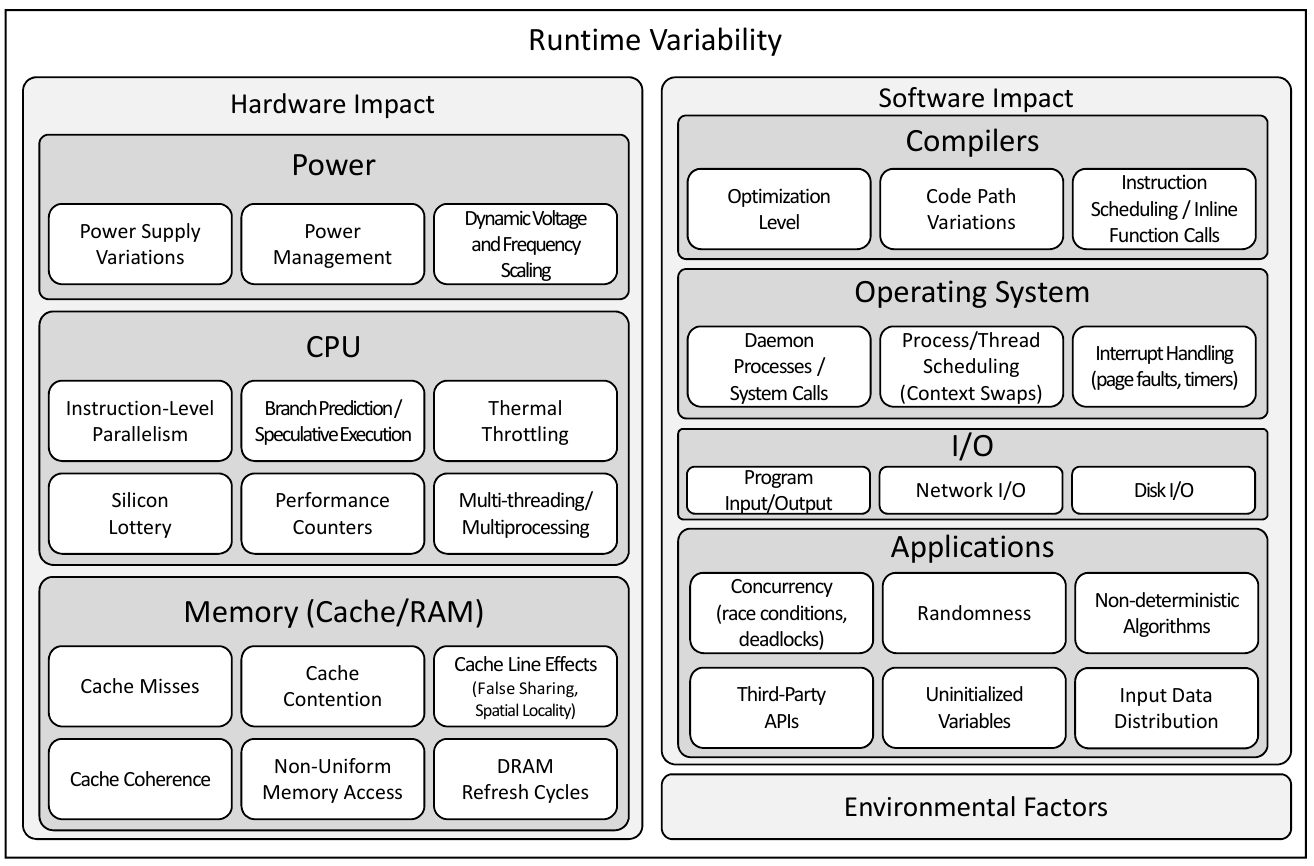}    
    \caption{An exhaustive list of factors causing program runtime variations~\label{fig:factor_diagram}}
\end{figure*}

Daemon processes, as discussed in Section~\ref{sec:evaluation}, are only one of many possible software causes.
Here, we examine a list of factors (see Figure~\ref{fig:factor_diagram}) that could potentially cause execution time variations in a program under test.  In this analysis, we differentiate between hardware and software factors. 

For some executing applications, some of these factors may be truly significant. For other applications, some are relevant to specific situations; we mention those situations that are salient. However, we emphasize that a great majority of these factors are \textit{not} relevant to the program under test that we examined: a very simple three-line compute-bound C~program consisting of a single loop, which does no~I/O.

\begin{itemize}
\item{\em Power:} 
Minor fluctuations in the power supply may affect CPU performance, though this impact is mitigated in modern CPUs via power management. Furthermore, modern CPUs may engage in dynamic voltage and frequency scaling (for example, turbo Boost mode) and thermal throttling. However, the simple structure of the \textsf{INC} program under test in our study should not induce CPU behavior of this kind. Additionally, power-saving modes of peripheral devices, if entered, should not be an issue.

\item{\em CPU:} 
\begin{itemize}
    \item Modern CPUs include instruction-level parallelism, branch prediction, and speculative execution~\cite{guo2020specusym,lin2019branch,wu2019abstract}.  These may affect execution times (especially of code with conditionals or loops with varying iteration counts).  It is doubtful whether such sophisticated CPU features would impact the execution of such a simple program as the one under test. For example, while variations in branch prediction accuracy and speculative execution path can cause slight timing differences, our \textsf{INC} program does not have conditionals or loops with varying iteration counts.
    That said, thermal throttling~\cite{benoit2020impact,schuchart2016shift} and silicon lottery~\cite{balaji2012accurate,bowman2007impact,mittal2016survey}, i.e., manufacturing variations in voltage and frequency characteristics, may still (slightly) influence the performance of such a simple program.
   
    \item Run-to-run variability of execution times, even for simple pieces of code, could also be due to the unreliability of performance counters in x86-64 chips, which has been observed~\cite{weaver2013non}.
    
    \item In multiprocessing and the execution of multi-threaded code, a potential source of runtime variability is the fact that some cores could outperform others. However, we turned off all but one core of our single CPU, so multi-core as well as multi-threading effects should not be relevant. 
\end{itemize}

In sum, we expect that the aforementioned CPU effects would not be encountered, other than the possibility of unreliable \hbox{chip-level} performance counters, in our simple program. 

\item{\em Memory:} Broadly, memory-related factors can be divided into (i)~those related to {\em cache memory}, including cache misses, cache contention, cache line effects (false sharing and spatial locality), and cache coherence~\cite{klug2011autopin}, and (ii)~those related to {\em main memory}, including non-uniform memory access and DRAM refresh cycles~\cite{nair2014refresh}. Concerning (i), the 40 bytes required for the variables in the \textsf{INC} program will easily fit in the cache. Variations in memory access patterns within a single process (e.g., row-wise vs. column-wise accesses to a 2D array) may impact cache performance, but such variations do not occur in our \textsf{INC} program. Thus, cache misses, cache contention, cache line effects, and cache coherence factors should not be relevant here. Concerning (ii), it does not appear that our variables, which require all of 40 bytes, will experience either of the effects just mentioned.

\item{\em Compilers:} Different optimization levels (\texttt{-O0}, \texttt{-O1}, \texttt{-O2}, \texttt{-O3}) may produce differently optimized loops, inlined functions, and other machine code features. However, our experiments used the same optimization level for each value of the \textsf{INC} parameter and, of course, the same target architecture. In particular, the \textsf{INC} program is just a simple nested for-loop with no function calls. 
Compilers may also exploit the alignment of data structures and slight differences in the execution path, reorder instructions, and utilize various inlining and loop optimizations, again to improve performance.
However, there is little opportunity for such sophisticated compiler optimizations on our simple program. 

\item{\em Operating system (OS):} 
Varying system and memory usage of other applications running on the same system may affect the runtime of an executable under test.  

\begin{itemize}
    \item In particular, modern OSes run many d{\ae}mon processes in the background. There may even be unpredictably scheduled system update processes. OS scheduling decisions are not always transparent, in the sense of being predictable. To reduce sources of noise in our experiments, we disabled as many user-level processes and noncritical OS d{\ae}mon processes as possible, as was explained in Section~\ref{sec:evaluation}.

    \item Any system call may have nondeterministic execution time. That said, there are no system calls in the program under test examined here. 
    
    \item There were neither other users nor user programs to affect performance measures during these experiments. Thus, process and thread scheduling are not an issue here.

    \item Interrupts from various hardware devices and peripherals, such as disk drives and network cards, occur randomly.  Also, timers or scheduler interruptions (i.e., software interrupts) may induce some jitter~\cite{gonzalez2017jitter}. Furthermore, context swaps may incur some overhead, with the amount depending on the internal state of the CPU, including the contents of the data/instruction cache, and the virtual-to-physical memory translation table. The operating system’s process/thread scheduler may preempt tasks at different times, leading to variations in execution order and timing.  Also, for a multithreaded executable, thread migration between alternative cores or sockets, if present, may introduce performance fluctuations. 
    
    However, the simplicity of the \textsf{INC} program and the absence of other user programs during our study mitigate these possible effects.
\end{itemize}

\item{\em I/O:} 
The \textsf{INC} program does neither program input or output, network I/O, disk reads, nor disk writes.

\item{\em Applications:} 
The \textsf{INC} program involves no concurrency, randomness, non-determinism, third-party APIs, nor input of data with varying distributions. More specifically, the \textsf{INC} program does not employ any probabilistic method or heuristic, such as a pseudo-random or true random number generator (RNG). It neither invokes system calls and other operations with unspecified completion times, nor runs code that depends on system time, such as code that generates an RNG seed. Furthermore, the program has no variables that are uninitialized or have random values that may vary from run to run. In general, the choice of input data for whatever algorithm is implemented by an executable under test may greatly affect run time, due to its effects on data structures.  (An~extreme but familiar example is quicksort, the running time for $O(n)$ input in~which can degrade from \( O (n \log n)\) to \( O (n^2)\) if a `wrong' value for a pivot is chosen.) However, none of the preceding should apply to our \textsf{INC} program.

\item{\em Environmental Factors:} Even with throttling disabled, ambient temperature changes or thermal hotspots within the CPU can cause slight variations in execution speed. Variations in the behavior or availability of third-party services and APIs may also occur. Obscure changes in configuration files or environment variables may also cause variability in runtimes. Contention for shared resources (e.g., disk, network bandwidth) may also introduce nondeterminism. Again, we expect all of these environmental factors to be minor or \hbox{non-existent}.

\end{itemize}

\FloatBarrier
\subsection{Possible sources of a bimodal distribution of the program time}
There are a few possible sources of a bimodal distribution of the program/execution time occurring at a particular \textsf{INC} number. 

In a simplistic sense, the program time should be a single number of milliseconds for each \textsf{INC} number. That certainly is not what we see. In a more sophisticated analysis, one might expect a normal distribution around this single number created by small fluctuations in the environment. In fact, we see such distributions for large \textsf{INC} numbers, over 100. However, for smaller \textsf{INC} numbers, there is a more complex behavior (bimodal or loosely speaking binormal) that we now examine.

Suppose the distribution of the program time for a small \textsf{INC} number were completely discrete, i.e., that only two possible values for the time were seen, each with some probability.  One would attribute this to the environment in which the program is executed (i.e., the operating system and the hardware beneath it) always being in one of two distinct states.  Sometimes, when the program is run, the environment happens to be in one state, and sometimes it is in the other. If the state can affect the speed of the execution, then there would be two possible values for the program time.  With some likelihood, one value would be measured, and with the complementary likelihood, the other would be seen. 

This does not take into account the possibility that the environment could flip from one state to the other, not so much between successive executions but rather during individual executions.  (As the \textsf{INC} number increases, this would presumably become more likely.) This flipping would cause the bimodality to become increasingly `washed out.'  In fact, if many transitions between the two environmental states occur during each execution, then the program time distribution would look increasingly normal rather than bimodal.  This would be the case even if the rapid flipping occurs in a non-random, periodic way. 

What we see at some \textsf{INC} numbers is more or less a `binormal' distribution, which looks like a somewhat `broadened' version of the discrete, two-valued distribution just discussed.  Such a distribution could arise in the way just described: from repeated flipping of the environment between two states.  It is also possible that it could arise from an underlying, basic two-valuedness of the state of the environment, with the program time being additionally affected by one or more additional, unrelated features of the environment, which happen to be small and to vary randomly.  This would cause broadening of each of the two peaks. 

By the central limit theorem, the sum of many small, independent quantities will be normally distributed, at least approximately.  Adding many such small `disturbances' to a quantity, such as the program time, if it has a basically discrete, two-valued distribution, could broaden each of the two peaks in the distribution.  This is quite a different effect from the rapid flipping between the two states that was mentioned above.

And, of course, if the distribution of the program time looks rather normal (or at least unimodal and more or less symmetric), its nonzero `spread' could arise merely as the sum of many small disturbances, altering what would otherwise be a single, deterministic value.  This is also different from the bimodality plus rapid flipping effect mentioned above.

To summarize the preceding, where could a normal distribution come from? It could come from (a)~adding together more or less independent disturbances (central limit theorem), (b)~a two-state situation in which the environment in which the execution occurs flips many times between two states over the course of a large \textsf{INC} number of executions.  It could also come from a combination of (a) and~(b).

Note that we do \emph{not} see a normal distribution for small \textsf{INC} numbers, those below 256.  The boundary at which unimodality appears to transition to bimodality (or bimodality appearing to transition to unimodality) is not obvious in Figure~\ref{fig:runtime_dynamics}; the transition point is unclear and may be \hbox{ill-defined}. The transition warrants further study, including the use of statistical tests for bimodality as well as ``hidden'' bimodality, in which two closely spaced peaks are superimposed. However, to do so would require a substantially larger sample size (number of executions) at each \textsf{INC} number.

Also, notice that the preceding possible explanations for a non-deterministic execution or program time dealt largely with the distribution of the time at a particular \textsf{INC} number: not with how it changes as the \textsf{INC} number is varied (e.g., how the peaks of a binormal distribution move, or even move through each other). It is this phenomenon that is especially difficult to investigate.

What we are seeing in this data, in Figure~\ref{fig:runtime_dynamics}, as the \textsf{INC} number increases (from 1 up to 16384) is a combination of three behaviors. 
(1)~The first behavior is a unimodal distribution \textit{becoming a bimodal distribution} (i.e., a single peak smoothly splitting into two peaks), for instance, \textsf{INC1} to \textsf{INC4}. Another example of this behavior is between \textsf{INC8192} and \textsf{INC16384}.
(2)~The second behavior is a bimodal distribution \emph{becoming a unimodal distribution} (i.e., two peaks merging into a single peak), for instance, \textsf{INC32} to \textsf{INC128}.
(3)~The third behavior is a \textit{relative movement of peaks} of these distributions, 
such as one peak smoothly moving through the other, for instance, \textsf{INC4}, where there is a small peak followed by a big peak, to \textsf{INC16}, where there is a big peak followed by a small peak.
At this juncture, we do not have a causal explanation for any of these quite interesting behaviors, which were revealed by our collection and analysis protocol.

\shorten{}

\section{Conclusion and future work\label{sec:conclusion}}

We have seen that our collection protocol (CP) is able to uncover extremely interesting behavior of the simplest nontrivial compute-bound program running on complex hardware and operating systems; for example, see Figures~\ref{fig:pt_hist}--\ref{fig:hist3d_inc20_60} in Section~\ref{sec:sev_pt}.

Our study seeks to understand the very interesting runtime variability of this simplest program. Exploring and characterizing the resulting bimodal behavior of runtimes helps increase our understanding of these complex behaviors. This analysis allows us to move toward an understanding of their causes, and perhaps appreciably toward the longer-term goal of enhancing the predictability and reliability of compute-bound and other programs, with significant implications for both theory and practice. 

As one can see from the enumeration in Section~\ref{sec:discussion}, a large number of factors can each potentially cause runtime variability. That being said, little is known about the {\it shape} of the runtime distribution that may appear, even for simple, compute-bound programs for which nearly all the above factors are not an issue.  (By `shape' is meant the presence in the distribution of such features as bimodality or multimodality, and their magnitude.) 

In many situations, the distribution and shape will be parametric: they will depend on an externally selected parameter such as task length.  In our experiments, the presence of bimodality and the extent to which the magnitude of the separation between the two peaks in the runtime distribution depends on the externally selected task length are the parametric phenomena that require an explanation, preferably a quantitative one.

Concerning the methodology we adopt here, we have demonstrated that CAP is able to produce highly repeatable measurements and to uncover interesting behavior of an extremely simple program, though running on a very complex system, while raising several important questions, including the following: 
\begin{itemize}
    \item \textit{What are the fundamental cause(s) of the quite interesting \hbox{non-deterministic} behavior we uncovered?} 
    \item \textit{Will the varying behavior of runtimes always be limited to at most a bimodal distribution?} 
    \item \textit{Why do similar systems (hardware and software) produce complex, yet repeatable runtime distributions, for even the simplest program?} 
\end{itemize} 
Future work should involve refining the empirical models developed in this paper and exploring the broader implications of these findings in more complex systems and applications, to answer these fundamental questions.


\appendix 
\section{C source code for the \textsf{INC} program\label{sec:c_code}}

\begin{lstlisting}[language=C, caption={C source code of the \textsf{INC} program}]
#define COEF 1460000000
inline void incr_work(float task_length) {
	unsigned long long i, j, x;
	double fn = (long)COEF*(float)task_length;
    for (i = 1; i <= (unsigned long long)fn; i++) {
        x = 0;
        for (j = 0; j < UINT_MAX; j++) 
            x++;
    }
}
\end{lstlisting}

\balance
\section{Assembly code for the \textsf{INC} program\label{app:assembly_code}}
\begin{lstlisting}[language={[x86masm]Assembler}, caption={Assembly code of the \textsf{INC} program}]
incr_work:
.LFB0:
	; Function Prologue
    .cfi_startproc
	pushq	%rbp   ; Saves the caller's base pointer (%rbp) on the stack.
	.cfi_def_cfa_offset 16 ; Call Frame Information (CFI) directive, used for debugging and exception handling.
	.cfi_offset 6, -16
	movq	%rsp, %rbp    ; Sets up a new stack frame by copying the stack pointer (%rsp) into the base pointer (%rbp).
	.cfi_def_cfa_register 6
    
    ; Converting task_length to a double
	movss	%xmm0, -36(%rbp) ; Stores the single-precision floating-point argument (task_length) from %xmm0 into memory.
	movss	-36(%rbp), %xmm1 ; Loads task_length back into %xmm1.
	movss.LC0(%rip), %xmm0 ; Loads a constant from memory (most likely COEF).
	mulss	%xmm1, %xmm0 ; Multiplies task_length by COEF (xmm0 = xmm0 * xmm1).
	unpcklps	%xmm0, %xmm0 ; Unpacks the lower part of the packed single-precision float (used to prepare for conversion).
	cvtps2pd	%xmm0, %xmm0 ; Converts the packed single-precision float to a packed double-precision float.
	movsd	%xmm0, -8(%rbp) ; Stores the double-precision result in memory. At this point, fn = COEF * task_length is stored in -8(%rbp).
    
    ; Outer Loop Initialization -> for (i = 1; i <= fn; i++)
	movq	$1, -32(%rbp) ; Initializes i = 1 in memory.
	jmp	.L2 ; Jumps to the loop condition check.
; Inner Loop Initialization
.L7: 
	movq	$0, -16(%rbp) ; Initializes x = 0 in memory (x = 0).
	movq	$0, -24(%rbp) ; Initializes j = 0 in memory (j = 0).
	jmp	.L3 ; Jumps to the inner loop condition check.
; Inner Loop Body
.L4:
	addq	$1, -16(%rbp) ; Increments x by 1.
	addq	$1, -24(%rbp) ; Increments j by 1.
    
; Inner Loop Condition Check
.L3:
	movl	$4294967294, %eax ; Loads the max iteration value (UINT_MAX - 1).
	cmpq	%rax, -24(%rbp) ; Compares j with the max value.
	jbe	.L4   ; If j <= UINT_MAX - 1, loop back to .L4 (continue incrementing x and j). When j exceeds UINT_MAX - 1, the inner loop exits.
; Outer Loop Increment
	addq	$1, -32(%rbp)  ; i++
; Outer Loop Condition Check
.L2:
	movsd	-8(%rbp), %xmm0 ; Loads fn into %xmm0.
	ucomisd	.LC1(%rip), %xmm0 ; Compares fn with a constant (.LC1, likely an upper limit). 
	jae	.L5    ; If fn >= upper limit, jump to .L5.
; Integer Conversion and Final Comparison
	movsd	-8(%rbp), %xmm0  ; Loads fn into %xmm0.
	cvttsd2siq	%xmm0, %rax  ; Converts fn to an integer (long long).
	jmp	.L6    ; Jumps to the next part of the function.
; If fn is too large:
.L5:
	movsd	-8(%rbp), %xmm0  ; Reloads fn.
	movsd	.LC1(%rip), %xmm1    ; Loads the upper limit.
	subsd	%xmm1, %xmm0 ; Subtracts the upper limit from fn.
	cvttsd2siq	%xmm0, %rax ; Converts the adjusted value to an integer. 
	movabsq	$-9223372036854775808, %rdx ; Loads a large negative constant.
	xorq	%rdx, %rax    ; Applies a bitwise XOR.
; Final Check and Function Epilogue
.L6:
	cmpq	-32(%rbp), %rax   ; Compares i with the converted fn.
	jae	.L7    ; If i < fn, go back to .L7 (restart the inner loop).
	leave  ; Cleans up the stack frame (mov %rbp, %rsp and pop %rbp).
	.cfi_def_cfa 7, 8
	ret    ; Returns to the caller.
	.cfi_endproc
.LFE0:
	.size	incr_work, .-incr_work
\end{lstlisting}

\printcredits

\section*{Declaration of competing interest}
\fix{The authors declare that they have no known competing financial interests or personal relationships that could have appeared to influence the work reported in this paper.}

\section*{Data availability}
Our data and analysis scripts will be available upon request.

\section*{Declaration of generative AI and AI-assisted technologies in the manuscript preparation process} 
\fix{We used Claude to convert the original LaTeX files for this paper to Elsevier's preferred LaTeX style, without generating any new text.}

\section*{Acknowledgements}
This work was supported by the National Research Foundation of Korea(NRF) grant
funded by the Korean government (MSIT) (RS-2025-16067408).

\bibliographystyle{elsarticle-num}
\bibliography{paper}

\end{document}